\documentclass[pdflatex,sn-mathphys-num]{sn-jnl-arxiv}

\makeatletter
\def\input@path{{tex/}}
\makeatother
\usepackage{amsmath,amssymb,mathtools}
\usepackage{bm}
\usepackage{mathrsfs}   % \mathscr 用
\usepackage{bbm}        % \mathbbm{1} 等
\usepackage{stmaryrd}   % \llbracket, \rrbracket など（必要なら）
\usepackage{enumitem}   % enumerate の調整
\usepackage{xcolor}

\DeclareMathOperator{\Tr}{Tr}

\DeclareMathOperator{\supp}{supp}
\DeclareMathOperator{\idop}{id}   % 作用素としての id
\DeclareMathOperator{\Ad}{Ad}

\newcommand{\N}{\mathbb{N}}

\newcommand{\R}{\mathbb{R}}
\newcommand{\C}{\mathbb{C}}

\newcommand{\cE}{\mathcal{E}}

\newcommand{\cN}{\mathcal{N}}
\newcommand{\cP}{\mathcal{P}}

\newcommand{\1}{\mathbbm{1}}      % 単位作用素

\newcommand{\vphi}{\varphi}

\newcommand{\ket}[1]{\left|#1\right\rangle}
\newcommand{\bra}[1]{\left\langle#1\right|}
\newcommand{\braket}[2]{\left\langle#1\middle|#2\right\rangle}
\newcommand{\ketbra}[2]{%
	\left|#1\vphantom{#2}\right\rangle
	\!\left\langle\vphantom{#1}#2\right|%
}
\newcommand{\proj}[1]{\ketbra{#1}{#1}}

\newcommand{\Ic}{I_{\mathrm{c}}}      % coherent information
\newcommand{\shat}[1]{\smash{\hat{#1}}}

\newcommand{\stilde}[1]{\smash[t]{\widetilde{#1}}}
\newcommand{\sprime}{{\smash{\prime}}}

\makeatletter
\@ifclassloaded{revtex4-1}{}{%
	\@ifclassloaded{revtex4-2}{}{%
		\@ifpackageloaded{geometry}{}{%
			\usepackage[a4paper,margin=25mm]{geometry}%
		}%
	}%
}
\makeatother

\numberwithin{equation}{section}

\usepackage{amsthm}

\theoremstyle{plain}
\newtheorem{theorem}{Theorem}[section]
\newtheorem{lemma}[theorem]{Lemma}
\newtheorem{proposition}[theorem]{Proposition}
\newtheorem{corollary}[theorem]{Corollary}

\theoremstyle{definition}

\newtheorem{example}[theorem]{Example}

\theoremstyle{remark}
\newtheorem{remark}[theorem]{Remark}

\setlist[enumerate,1]{label=\textup{(\arabic*)}, ref=\arabic*}
\setlist[itemize]{leftmargin=*}

\makeatletter
\@ifpackageloaded{natbib}{}{\usepackage{cite}}
\makeatother
\usepackage{hyperref}
\hypersetup{
	unicode=true,
	bookmarksnumbered,
	colorlinks=true,
	linkcolor=blue,
	citecolor=teal,
	urlcolor=magenta
}

\usepackage[nameinlink,capitalise]{cleveref}

\DeclareMathOperator*{\pliminf}{p\text{-}lim\,inf}
\hypersetup{bookmarksdepth=2}
\renewcommand{\footnoterule}{%
	\kern\dimexpr-5.5pt-0.2mm\relax
	\hrule height0.2mm width\columnwidth
	\kern5.5pt
}
\renewcommand{\orcidlogo}{\includegraphics[height=1em]{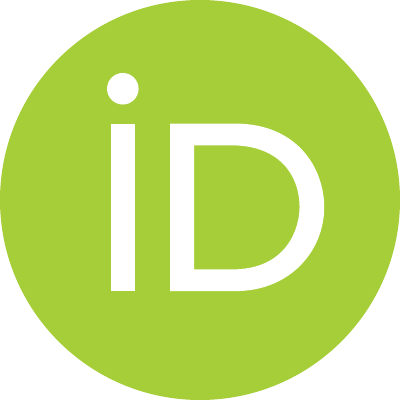}}

\begin{document}

\title{A General Formula for Quantum Capacity of Quantum Channels via Information-Spectrum Methods}

\author*[1,2]{\fnm{Atsushi} \sur{Takimoto}\,\orcid{https://orcid.org/0009-0001-5422-7994}}
\email{takimoto@quest.lab.uec.ac.jp}
\email{atsushi.takimoto@zenmutech.com}
\author[1]{\fnm{Tomohiro} \sur{Ogawa}\,\orcid{https://orcid.org/0000-0003-4659-9218}}
\affil[1]{\orgdiv{Graduate School of Informatics and Engineering},
	\orgname{The University of Electro-Communications},
	\orgaddress{\city{Chofu}, \state{Tokyo}, \country{Japan}}}
\affil[2]{\orgname{ZenmuTech, Inc.},
	\orgaddress{\city{Chuo-ku}, \state{Tokyo}, \country{Japan}}}

\abstract{
	We establish an information-spectrum formula for the quantum capacity of arbitrary sequences of
	quantum channels on separable Hilbert spaces.
	The result allows infinite-dimensional physical systems and applies to channels with memory and
	time-dependent noise without assuming stationarity.
	The formula optimizes an information-spectrum analogue of coherent information, expressed as the
	difference between Bob’s spectral inf-information and Eve’s spectral sup-information.
	These are quantum spectral inf- and sup-divergence rates, respectively, between the corresponding
	classical–quantum joint states and the products of their marginals.
	The optimization ranges over sequences of finite ensembles of mutually orthogonal pure states
	for which Eve's spectral sup-information rate is finite.
	For the achievability proof, we combine
	classical–quantum packing and resolvability with a refinement of Devetak’s construction of entanglement generation codes
	from private classical codes.
	By evaluating the information-spectrum quantities for finite-dimensional stationary memoryless
	channels, we recover the Lloyd–Shor–Devetak capacity formula in terms of regularized coherent
	information.
	We also evaluate these quantities for finite mixtures of stationary memoryless channels and pure
	finite-memory channels.
}


\maketitle

\setcounter{tocdepth}{2}
\tableofcontents

% !TeX root = ../main.tex
\section{Introduction}

\subsection{Background}

The Lloyd--Shor--Devetak theorem characterizes the quantum capacity of a finite-dimensional stationary memoryless channel $\cN$ by its regularized coherent information, obtained by maximizing over input states at each blocklength and taking the limit per channel use~\cite{Lloyd1997,Shor2002,Shor2003,Devetak2005}.
One representation of coherent information relates the receiver to a reference system, while another compares the information available to the receiver and the environment.
We ask whether the receiver--environment representation also leads to a capacity formula beyond the stationary memoryless setting.
Let $R$ be a reference system purifying the input state $\rho$, and let $B$ and $E$ denote the output systems of the receiver (Bob) and the environment (Eve) in a Stinespring representation of $\cN$.
\begin{subequations}
	For the joint state $\omega^{RB}$ of the reference and the receiver, \emph{coherent information} is the negative conditional entropy~\cite{SchumacherNielsen1996},
	\begin{equation}\label{eq:intro-coherent-reference-receiver}
		I_{\mathrm c}(\rho,\cN) = -S(R|B)_\omega.
	\end{equation}
	Alternatively, let $X$ label the pure states in a spectral decomposition of $\rho$.
	Each such state gives a pure joint output on $BE$, so the conditional output entropies cancel in the difference of Bob's and Eve's Holevo informations~\cite{SchumacherWestmoreland1998,Devetak2005},
	\begin{equation}\label{eq:intro-coherent-bob-eve}
		I_{\mathrm c}(\rho,\cN) = I(X;B)-I(X;E).
	\end{equation}
\end{subequations}

Devetak's coding proof explains how this Holevo information difference arises as a rate for entanglement generation~\cite[proof of Theorem~5]{Devetak2005}.
In his private classical code, the encoder assigns several codewords to each message and uses a randomization index to choose one of them uniformly.
Bob decodes both the message and the index at a total rate just below $I(X;B)$.
A randomization rate just above $I(X;E)$ makes Eve's output, averaged over the codewords for each message, close in trace norm to the same state for all messages.
The rate left for the private message can thus approach $I(X;B)-I(X;E)$ whenever the difference is positive.
Devetak established the approximation of Eve's output using the covering argument that Ahlswede and Winter developed to prove a strong converse for identification over classical--quantum channels~\cite{AhlswedeWinter2002,Devetak2005}.
Hayashi explicitly formulated this secrecy argument in terms of classical--quantum channel resolvability~\cite[Sects.~9.4--9.5]{Hayashi2006QuantumInformation}.
Devetak uses a superposition of the codewords for each message and implements Bob's decoding measurement as an isometry. With these steps, he converts the private classical code into a code for entanglement generation at the same rate.

Beyond the stationary memoryless setting considered above, the information per channel use need not concentrate at a single value.
Consider, for example, a finite mixture of memoryless channels in which one branch is chosen for the entire block~\cite{DattaDorlas2007}.
Even for the same independent and identically distributed (i.i.d.) input, different branches can have different typical information rates.
The information-spectrum approach describes this behavior in terms of lower and upper rates.
In the classical setting, the \emph{normalized information density} is the log-likelihood ratio per channel use of the joint input--output distribution to the product of its marginals, evaluated at the observed input and output.
The probability that this quantity exceeds a given threshold tends to one if the threshold is below the spectral inf-information rate.
If the threshold is above the spectral sup-information rate, this probability tends to zero.
Verd\'u and Han~\cite{VerduHan1994} expressed the capacity of a general classical channel as the supremum of the spectral inf-information rate over input distribution sequences.

For general quantum sequences, two spectral divergence rates play the role of quantum relative entropy.
Given a sequence of states $\shat\rho=\{\rho_n\}_n$ and a sequence of positive trace-class operators $\shat\sigma=\{\sigma_n\}_n$, we denote the spectral inf- and sup-divergence rates by $\underline D(\shat\rho\|\shat\sigma)$ and $\overline D(\shat\rho\|\shat\sigma)$, respectively.\footnote{Section~\ref{sec:spectral-preliminaries} gives the formal definitions. The introduction can be read without them.}
For tensor powers of finite-dimensional states $\rho$ and $\sigma$, both rates equal the relative entropy $D(\rho\|\sigma)$ per copy, while for general sequences the two rates may differ.
For a classical input label $X$ and a quantum output $B$, the Holevo information in~\eqref{eq:intro-coherent-bob-eve} can be written as $I(X;B)=D(\omega^{XB}\|\omega^X\otimes\omega^B)$.
In the classical--quantum capacity formula of Hayashi and Nagaoka~\cite{HayashiNagaoka2003}, the spectral inf-information rate is $\underline D(\shat\omega^{XB}\|\shat\omega^X\otimes\shat\omega^B)$, where $\shat\omega^{XB}$ is the sequence of joint states of the classical input $X$ and the quantum output $B$.

Buscemi and Datta~\cite[Theorem~3 and Eq.~(52)]{BuscemiDatta2010} extended the reference--receiver representation~\eqref{eq:intro-coherent-reference-receiver} to obtain a quantum capacity formula for arbitrary sequences $\shat{\cN}=\{\cN_n:A^{\otimes n}\to B^{\otimes n}\}_{n\geq1}$ with fixed finite-dimensional input and output spaces $A$ and $B$.
For a single block, the negative conditional entropy has the variational form
\[
	-S(R|B)_\omega=\min_{\sigma^B}D(\omega^{RB}\Vert\1_R\otimes\sigma^B).
\]
For such a channel sequence $\shat{\cN}$, the spectral inf-divergence rate takes the place of relative entropy, and optimizing over sequences of input subspaces $\shat S=\{S_n\}_n$ gives the capacity
\[
	\begin{aligned}
		\underline I_{\mathrm c}^{\mathrm{BD}}(\shat\omega_{\shat S}^{RB})
		              & := \inf_{\shat\sigma^B}\underline D\bigl(\shat\omega_{\shat S}^{RB}\big\|\shat\1^R\otimes\shat\sigma^B\bigr), \\
		Q(\shat{\cN}) & = \sup_{\shat S}\underline I_{\mathrm c}^{\mathrm{BD}}(\shat\omega_{\shat S}^{RB}).
	\end{aligned}
\]
For each input subspace $S_n$, the channel input is maximally entangled with a reference, yielding the reference--receiver state $\omega_{S_n}^{RB}$.
The infimum is over sequences of output states.

The two representations~\eqref{eq:intro-coherent-reference-receiver} and~\eqref{eq:intro-coherent-bob-eve} of coherent information suggest that the Buscemi--Datta formula might also admit an expression in terms of Bob's and Eve's information rates.
For a fixed sequence of input ensembles, let $\shat\omega^{XB}$ and $\shat\omega^{XE}$ denote the sequences of joint states of the classical input label $X$ with Bob's and Eve's outputs, respectively.
In Devetak's construction, the total rate must be low enough for Bob to decode, while the randomization rate must be high enough to conceal the message from Eve.
This suggests using Bob's spectral inf-information rate for decoding and Eve's spectral sup-information rate for randomization, giving the following difference
\[
	\underbrace{\underline D\bigl(\shat\omega^{XB}\big\|\shat\omega^X\otimes\shat\omega^B\bigr)}_{\underline{\chi}_B}
	-
	\underbrace{\overline D\bigl(\shat\omega^{XE}\big\|\shat\omega^X\otimes\shat\omega^E\bigr)}_{\overline{\chi}_E}.
\]
To compare $\underline{\chi}_B-\overline{\chi}_E$ with $\underline I_{\mathrm c}^{\mathrm{BD}}$, choose an orthonormal basis of each input subspace $S_n$ and assign equal probability to its basis states.
The average input state is then $\Pi_{S_n}/\dim S_n$, the input marginal of the maximally entangled state used in the Buscemi--Datta formula.
For a finite-dimensional stationary memoryless channel and an i.i.d.\ ensemble of this form, both spectral quantities reduce to $I(X;B)-I(X;E)$, as in~\eqref{eq:bd-iid-coherent-equality}.
If this equality held for every sequence of input subspaces and corresponding uniform basis ensembles, one could replace the spectral inf-coherent information in the Buscemi--Datta formula by $\underline{\chi}_B-\overline{\chi}_E$.

However, this identity can fail even for a stationary memoryless channel when the input sequence is not i.i.d.
In Example~\ref{ex:bd-fixed-input-separation}, the odd blocklengths determine Bob's spectral inf-information rate, while the even blocklengths determine Eve's spectral sup-information rate.
For this input sequence, $\underline{\chi}_B-\overline{\chi}_E=0$, whereas the Buscemi--Datta spectral inf-coherent information equals $\log 2$.
We ask whether optimizing $\underline{\chi}_B-\overline{\chi}_E$ over sequences of input ensembles nevertheless yields the quantum capacity of a general channel sequence.

\subsection{Main contributions}

We prove that the optimized Bob--Eve difference equals the quantum capacity of an arbitrary sequence $\shat{\cN}=\{\cN_n\}_n$ of channels on separable Hilbert spaces.
Specifically, Theorem~\ref{thm:general-eg-capacity} gives the entanglement generation capacity as
\[
	Q_{\mathrm{EG}}(\shat{\cN})
	=
	\sup_{\substack{\shat{\cE}:\\
			\overline{\chi}(\shat{\cE},\shat{\cN}^{c})<\infty}}
	\left\{\underline{\chi}(\shat{\cE},\shat{\cN})
	-\overline{\chi}(\shat{\cE},\shat{\cN}^{c})\right\}.
\]
Here $\shat{\cE}$ ranges over sequences of finite ensembles of mutually orthogonal pure states, and $\shat{\cN}^{c}$ denotes a sequence of complementary channels.
Equation~\eqref{eq:information-spectrum-chi} defines $\underline{\chi}$ and $\overline{\chi}$ as the spectral inf-divergence rate for $XB$ and the spectral sup-divergence rate for $XE$, respectively, each measured relative to the product of the corresponding marginals.
Entanglement generation, entanglement transmission, and subspace transmission have the same capacity in this setting (Theorem~\ref{thm:separable-quantum-capacity-equivalence}).
In the finite-dimensional setting of Buscemi and Datta, the two spectral expressions therefore agree after optimization.

The direct proof turns input ensembles into entanglement generation codes by first constructing private classical codes, and the converse extracts suitable input ensembles from successful entanglement generation codes.
Converting a private classical code into an entanglement generation code requires the same code to be both reliable for Bob and secret from Eve, so we apply the packing bound of Hayashi and Nagaoka~\cite{HayashiNagaoka2003} and our resolvability bound to the same random codebook.
For a message rate $r$ and a randomization rate $s$, the conditions $r+s<\underline{\chi}_B$ and $s>\overline{\chi}_E$ yield such a code (Lemmas~\ref{lem:same-codebook-packing-resolvability} and~\ref{lem:ogawa-private-code-sequence}).
We refine the analysis of Devetak's conversion by comparing the channel isometry followed by coherent decoding with an ideal isometry that records the codeword label while preserving the channel output.
This comparison separates the decoding error from the recovery step based on secrecy and gives a one-shot bound in terms of the decoding and secrecy errors (Lemma~\ref{lem:pure-private-code-coherent-lifting}).
Conversely, from any entanglement generation code sequence achieving a rate $r$, we construct orthogonal pure-state ensembles for which $\underline{\chi}_B\ge r$ and $\overline{\chi}_E=0$ (Proposition~\ref{prop:general-eg-converse}).
Consequently, the quantum capacity equals the supremum of Bob's spectral inf-information rate over ensemble sequences with $\overline{\chi}_E=0$ (Corollary~\ref{cor:zero-eve-spectral-capacity}).

To extend the direct coding argument to separable output spaces, we prove a one-shot resolvability bound for classical--quantum channels (Theorem~\ref{thm:infinite-dimensional-resolvability-one-shot}).
The finite-dimensional proof in~\cite{OgawaPreprint} uses inverse square roots in both the truncation and the second-moment estimates.
In infinite dimensions, these operators can be unbounded even on their supports.
We use Douglas's factorization theorem~\cite{Douglas1966} to construct bounded contractions for both estimates.
The resulting bound controls the expected trace-norm distance between the average output of a random codebook and the output state induced by the input distribution.
It follows that the resolvability rate is bounded above by the spectral sup-mutual information rate (Theorem~\ref{thm:infinite-dimensional-resolvability-spectrum}).
Applied to the complementary channel, the same one-shot bound yields the secrecy estimate under the condition $s>\overline{\chi}_E$ above.

\subsection{Paper organization}

Section~\ref{sec:spectral-preliminaries} introduces general channel sequences on separable Hilbert spaces and defines the spectral divergence rates used throughout the paper.
Section~\ref{sec:infinite-dimensional-resolvability} establishes a one-shot bound for classical--quantum channel resolvability and derives an information-spectrum achievability bound.
Section~\ref{sec:general-quantum-capacity} proves the capacity formula for entanglement generation, shows that entanglement transmission and subspace transmission have the same capacity, and compares the optimized formula with that of Buscemi and Datta in their finite-dimensional setting.
Section~\ref{sec:examples} evaluates the formula for memoryless channels, finite mixtures of memoryless channels, and pure finite-memory channels in the model of Kretschmann and Werner~\cite{KretschmannWerner2005}.
In the last example, the environment has uniformly bounded dimension, so Eve's spectral sup-information rate vanishes (Proposition~\ref{prop:pure-memory-spectral-capacity}).
Section~\ref{sec:discussion} discusses two questions about information-spectrum formulas for quantum capacity.
Appendix~\ref{sec:appendix-information-spectrum} establishes properties of spectral divergence rates, including data processing and asymptotic continuity in the first argument.
Appendix~\ref{sec:appendix-coherent-information-comparison} compares three spectral expressions for finite-dimensional memoryless channels, giving a fixed input sequence on which they differ and proving that they agree for i.i.d.\ inputs.
Appendix~\ref{app:purifications-measurements} gives the coherent measurement and recovery isometries used in the proof of Lemma~\ref{lem:pure-private-code-coherent-lifting}.

% !TeX root = ../main.tex
\section{Setting and information-spectrum preliminaries}
\label{sec:spectral-preliminaries}

We fix the notation used throughout the paper and introduce the spectral
divergence rates that enter the general capacity formula.

All physical systems are nonzero separable Hilbert spaces.
We use $\mathscr H,\mathscr K,\mathscr L,\ldots$ for abstract Hilbert spaces.
For quantum systems, the labels $A,B,E,\ldots$ also denote their Hilbert
spaces.
We write $\mathcal{B}(\mathscr H,\mathscr K)$ for the bounded linear
operators from $\mathscr H$ to $\mathscr K$,
$\mathcal{B}(\mathscr H)=\mathcal{B}(\mathscr H,\mathscr H)$, and
$\mathcal T_1(\mathscr H)$ for the trace-class operators.
We write $\mathcal S(\mathscr H)$ for the positive trace-class operators
of trace one; all states used below are normal states represented by such operators.
The trace norm is denoted by $\|\cdot\|_1$.
The adjoint of an operator $T$ is denoted by $T^*$.
The identity operator on $\mathscr H$ is denoted by $\1_{\mathscr H}$,
or simply $\1$ when the space is clear.

A \emph{channel} $\mathcal N:A\to B$ is a completely positive trace-preserving (CPTP) map
$\mathcal N:\mathcal T_1(A)\to\mathcal T_1(B)$.
A \emph{general channel} is an arbitrary sequence $\{\mathcal N_n:A_n\to B_n\}$
of such channels; no tensor-power, stationarity, entropy-finiteness,
or energy assumption is imposed.

A finite family of positive operators $\{\Lambda_j\}_{j=1}^m$ on $\mathscr H$
is a \emph{positive operator-valued measure} (POVM) if $\sum_j\Lambda_j=\1_{\mathscr H}$,
and a \emph{sub-POVM} if $\sum_j\Lambda_j\leq\1_{\mathscr H}$.

\medskip
We now introduce the spectral divergence rates used in the information-spectrum analysis.
We use natural logarithms.
For a bounded self-adjoint operator $X$, let $\{X>0\}$ denote its
spectral projection for $(0,\infty)$, and write $X_+=(|X|+X)/2$.

Let $\shat\rho=\{\rho_n\}$ be a sequence of states and
$\shat\sigma=\{\sigma_n\}$ a sequence of positive trace-class operators
on the same sequence of Hilbert spaces. The operators $\sigma_n$ need not have trace one.
For these sequences,
the \emph{spectral inf-divergence rate} and the \emph{spectral sup-divergence rate} are given, respectively, by
\begin{align}
	\underline D(\shat\rho\|\shat\sigma)
	 & :=\sup\left\{a\in\mathbb R:\lim_{n\to\infty}\Tr\rho_n\{\rho_n-e^{na}\sigma_n>0\}=1\right\},
	\label{eq:spectral-inf-definition}                                                             \\
	\overline D(\shat\rho\|\shat\sigma)
	 & :=\inf\left\{a\in\mathbb R:\lim_{n\to\infty}\Tr\rho_n\{\rho_n-e^{na}\sigma_n>0\}=0\right\}.
	\label{eq:spectral-sup-definition}
\end{align}
We use $\sup\varnothing=-\infty$ and $\inf\varnothing=+\infty$.
If each $\sigma_n$ is a state, both rates belong to $[0,+\infty]$.
No expression $+\infty-(+\infty)$ is assigned a value.

For $a\in\mathbb R$, write $F_n(a):=\Tr\rho_n\{\rho_n-e^{na}\sigma_n>0\}$
for the acceptance probability. We will use the following limits:
\begin{equation}\label{eq:spectral-strict-thresholds}
	F_n(a)\longrightarrow
	\begin{cases}
		1 & \text{if } a<\underline D(\shat\rho\|\shat\sigma),\\
		0 & \text{if } a>\overline D(\shat\rho\|\shat\sigma).
	\end{cases}
\end{equation}
Indeed, for $x<y$, the threshold comparison in
\eqref{eq:spectral-test-threshold-slack} gives
$(1-e^{-n(y-x)})F_n(y)\leq F_n(x)$.
In the first case, choose $y>a$ with $F_n(y)\to1$ by
\eqref{eq:spectral-inf-definition} and set $x=a$.
In the second case, choose $x<a$ with $F_n(x)\to0$ by
\eqref{eq:spectral-sup-definition} and set $y=a$.

Appendix~\ref{sec:appendix-information-spectrum} extends these definitions
by allowing a tolerance $\epsilon\in[0,1]$ for $F_n(a)$. For the spectral inf-divergence
rate, its lower limit must be at least $1-\epsilon$. For the spectral
sup-divergence rate, its upper limit must be at most $\epsilon$.
At $\epsilon=0$ these conditions recover
\eqref{eq:spectral-inf-definition} and \eqref{eq:spectral-sup-definition}.
The appendix proves the equivalence of the definitions using spectral
projections and positive parts, as well as the data-processing inequalities.
For two state sequences with $\|\rho_n-\sigma_n\|_1\to0$, both rates
vanish for every $0\leq\epsilon<1$
(Corollary~\ref{lem:trace-norm-to-spectral-sup-divergence}).

In the converse proof (Proposition~\ref{prop:general-eg-converse}), Bob
reconstructs a classical label with vanishing error probability.
We use the following classical information-spectrum quantities to relate
the information he obtains to the rate of the code.

For real random variables $Z_n$, the \emph{limit inferior in probability} is
$\pliminf_{n\to\infty}Z_n
	:=\sup\{a:\Pr[Z_n<a]\to0\}$.
For finite-valued random variables $X_n,Y_n$ with joint law $p_n$,
the \emph{classical spectral inf-entropy rate} and the \emph{classical spectral inf-information rate} are given, respectively, by
\begin{align*}
	\underline H(\shat X)
	 & :=\pliminf_{n\to\infty}
	\left(-\frac1n\log p_{X_n}(X_n)\right),         \\
	\underline I(\shat X;\shat Y)
	 & :=\pliminf_{n\to\infty}
	\frac1n\log\frac{p_n(X_n,Y_n)}
	{p_{X_n}(X_n)p_{Y_n}(Y_n)}.
\end{align*}
Values at events of probability zero can be assigned arbitrarily.
For diagonal density operators, the second definition agrees with
\eqref{eq:spectral-inf-definition}: the corresponding tail is the
probability that the information density divided by $n$ exceeds the
threshold.  Replacing a strict threshold by a non-strict one does not
change the rate, since one can first shift it by any fixed
$\delta>0$.

% !TeX root = ../main.tex
\section{c-q channel resolvability for general quantum channels}
\label{sec:infinite-dimensional-resolvability}

In the direct coding theorem of Section~\ref{sec:general-quantum-capacity},
we use randomization to make Eve's output state nearly independent of the message.
This section establishes the channel resolvability bound needed for that purpose.

Let $\shat V=\{V^{(n)}:\mathcal X_n\to\mathcal S(\mathscr{H}_n)\}_{n\in\N}$ be a sequence of classical-quantum channels, where every $\mathscr{H}_n$ is separable. Let $\shat P=\{P_n\}_{n\in\N}$ be a sequence of input distributions with finite support at each blocklength.
Write $V_{P_n}^{(n)} := \sum_{x\in\mathcal X_n} P_n(x)V_x^{(n)}$.

For an $L_n$-tuple $\Phi_n=(x_{n,1},\ldots,x_{n,L_n})$ of input symbols, repetitions allowed, set $V_{\Phi_n}^{(n)} := \frac1{L_n} \sum_{\ell=1}^{L_n}V_{x_{n,\ell}}^{(n)}$. A rate $R$ is \emph{resolvability-achievable} for $(\shat P,\shat V)$ if there is a sequence $\{\Phi_n\}$ satisfying
\[
	\limsup_{n\to\infty}\frac1n\log L_n\leq R
	\qquad\text{and}\qquad
	\lim_{n\to\infty}\left\|V_{\Phi_n}^{(n)}-V_{P_n}^{(n)}\right\|_1=0.
\]
The \emph{resolvability rate} $C_R(\shat P,\shat V)$ is the infimum of all such rates.

For $a\in\mathbb R$, define
\begin{equation}
	\label{eq:infinite-dimensional-spectral-tail} \delta_n(a\mid\shat P,\shat V) := \sum_x P_n(x) \Tr\!\left[ V_x^{(n)} \left\{ V_x^{(n)}-e^{na}V_{P_n}^{(n)}>0 \right\} \right].
\end{equation}
Consider the joint state and the product of its marginals,
\[
	\rho_n=\bigoplus_{x\in\supp P_n} P_n(x)V_x^{(n)},\qquad
	\sigma_n=\bigoplus_{x\in\supp P_n} P_n(x)V_{P_n}^{(n)}.
\]
Taking the spectral projection on each block gives
$F_n(a)=\delta_n(a\mid\shat P,\shat V)$ for this pair.
The \emph{spectral sup-mutual information rate} is
\begin{equation}
	\label{eq:infinite-dimensional-spectral-sup-information} \overline I(\shat P,\shat V) := \inf \left\{ a: \lim_{n\to\infty} \delta_n(a\mid\shat P,\shat V)=0 \right\}.
\end{equation}

\begin{theorem}[An information-spectrum upper bound on the resolvability rate]
	\label{thm:infinite-dimensional-resolvability-spectrum}
	For every sequence $(\shat P,\shat V)$ as above,
	\begin{equation}
		\label{eq:infinite-dimensional-resolvability-spectrum} C_R(\shat P,\shat V) \leq \overline I(\shat P,\shat V).
	\end{equation}
\end{theorem}

We draw the codewords independently from the input distribution and bound the expected
trace-norm distance between the empirical and average output states.
Proposition~\ref{prop:douglas-truncation} approximates each output state by a positive
operator dominated by a common operator $B$. The approximation error is controlled by
a spectral tail. A second-moment estimate bounds the fluctuations of the truncated
average by $\sqrt{\Tr B/L}$ for a codebook of size $L$
(Theorem~\ref{thm:infinite-dimensional-resolvability-one-shot}).
For a rate $R>\overline I(\shat P,\shat V)$, we choose
$\overline I(\shat P,\shat V)<a<R$ and set $B=e^{na}V_{P_n}^{(n)}$.
The spectral tail then vanishes, and taking $L_n=\lceil e^{nR}\rceil$ makes the
fluctuation term tend to zero as well.

We extend the finite-dimensional one-shot resolvability bound of~\cite{OgawaPreprint} to separable output spaces.
The finite-dimensional argument
uses inverse square roots in the truncation and second-moment estimates.
In infinite dimensions, these inverses may be unbounded even on their supports, so the resulting expressions require care with operator domains.
We use the following consequence of Douglas's factorization theorem~\cite{Douglas1966} to construct the required bounded factors without using inverse operators.
\begin{lemma}[A consequence of Douglas's factorization theorem]
	\label{lem:douglas-factorization}
	Let $A,B\in \mathcal{B}(\mathscr{H})$ be nonnegative operators satisfying $0\leq A\leq B$. Then there exists a contraction $C\in \mathcal{B}(\mathscr{H})$ such that
	\begin{equation}
		\label{eq:douglas-square-root-factorization} A^{1/2}=CB^{1/2}=B^{1/2}C^* .
	\end{equation}
	Consequently, there exists a positive contraction $0\leq K\leq\1_{\mathscr{H}}$ such that
	\begin{equation}
		\label{eq:douglas-positive-factorization} A=B^{1/2}KB^{1/2}.
	\end{equation}
\end{lemma}

\begin{proof}
	Douglas's factorization theorem~\cite[Theorem~1]{Douglas1966}, applied to $A^{1/2}$ and $B^{1/2}$, gives $A^{1/2}=B^{1/2}D$ with $\|D\|\leq1$, since $A\leq B$.
	Taking adjoints and setting $C:=D^*$ yields \eqref{eq:douglas-square-root-factorization}.
	Hence $A = B^{1/2}C^* C B^{1/2}$. Taking $K:=C^* C$ proves \eqref{eq:douglas-positive-factorization}.
\end{proof}

We first use Douglas's theorem to construct the truncation map without taking an inverse.

\begin{proposition}[Truncation estimate for positive trace-class operators]
	\label{prop:douglas-truncation}
	Let $A,B\in\mathcal{T}_1(\mathscr{H})$ be nonnegative operators and set $\widetilde B:=B+(A-B)_+$.
	There exists a contraction $T_{A,B}\in \mathcal{B}(\mathscr{H})$ satisfying
	\begin{equation}
		\label{eq:douglas-truncation-contraction} T_{A,B}\widetilde B^{1/2}=B^{1/2}.
	\end{equation}
	Fix one such contraction $T_{A,B}$ and define $\mathcal{F}_{A,B}(X) := T_{A,B}XT_{A,B}^*$.
	Then the following bounds hold.
	\begin{enumerate}
		\item \label{eq:douglas-truncation-order} $0\leq\mathcal{F}_{A,B}(A) \leq B$,
		\item \label{eq:douglas-truncation-trace} $\Tr\mathcal{F}_{A,B}(A)   \leq\Tr A$,
		\item \label{eq:douglas-truncation-distance} $\left\| A-\mathcal{F}_{A,B}(A) \right\|_1 \leq 2\sqrt{ \Tr A\, \Tr(A-B)_+ }$.
	\end{enumerate}

\end{proposition}

\begin{proof}
	Since $A = B+(A-B) \leq B+(A-B)_+ = \widetilde B$ and $B\leq\widetilde B$, Lemma~\ref{lem:douglas-factorization} applied to $B\leq\widetilde B$ gives a contraction $T_{A,B}$ satisfying \eqref{eq:douglas-truncation-contraction}.
	For brevity, write $T:=T_{A,B}$. Then $T\widetilde B T^* = T\widetilde B^{1/2} \bigl(T\widetilde B^{1/2}\bigr)^* = B$. Therefore $0\leq TAT^* \leq T\widetilde B T^* = B$, which proves~\eqref{eq:douglas-truncation-order}.

	Since $T$ is a contraction, $T^* T\leq\1_{\mathscr{H}}$. Consequently, $\Tr(TAT^*) = \Tr(A^{1/2}T^* T A^{1/2}) \leq \Tr A$, which proves~\eqref{eq:douglas-truncation-trace}.

	It remains to prove the trace-norm estimate.
	The identity $A-TAT^* = (\1-T)A+TA(\1-T^*)$ and the ideal property of the trace norm give
	\begin{align}
		\left\|A-TAT^*\right\|_1 & \leq \left\|(\1-T)A\right\|_1 + \left\|TA(\1-T^*)\right\|_1 \nonumber       \\
		                         & \leq 2\left\|A(\1-T^*)\right\|_1. \label{eq:douglas-truncation-first-bound}
	\end{align}
	By the Schatten H\"older inequality,
	\begin{align}
		\left\|A(\1-T^*)\right\|_1 & = \left\| A^{1/2}A^{1/2}(\1-T^*) \right\|_1 \nonumber                                  \\
		                           & \leq \sqrt{\Tr A}\, \sqrt{ \Tr A(\1-T^*)(\1-T) }. \label{eq:douglas-truncation-holder}
	\end{align}
	Put $M:=(\1-T^*)(\1-T)\geq0$. Since $A\leq\widetilde B$,
	\begin{align}
		\Tr AM & \leq \Tr\widetilde B M \nonumber                                                    \\
		       & = \left\| (\1-T)\widetilde B^{1/2} \right\|_2^2 \nonumber                           \\
		       & = \left\| \widetilde B^{1/2}-B^{1/2} \right\|_2^2. \label{eq:douglas-truncation-hs}
	\end{align}
	Because $B\leq\widetilde B$, operator monotonicity of the square-root function yields $B^{1/2}\leq\widetilde B^{1/2}$. Hence
	\begin{align}
		\left\| \widetilde B^{1/2}-B^{1/2} \right\|_2^2 & = \Tr\widetilde B+\Tr B - 2\Tr(\widetilde B^{1/2}B^{1/2}) \nonumber \\
		                                                & \leq \Tr\widetilde B-\Tr B \nonumber                                \\
		                                                & = \Tr(A-B)_+. \label{eq:douglas-truncation-square-root-bound}
	\end{align}
	Combining \eqref{eq:douglas-truncation-first-bound}--%
	\eqref{eq:douglas-truncation-square-root-bound} proves~\eqref{eq:douglas-truncation-distance}.
\end{proof}

\begin{remark}
	\label{rem:douglas-no-inverse}
	If $\widetilde B$ has a bounded inverse, \eqref{eq:douglas-truncation-contraction} gives $T_{A,B}=B^{1/2}\widetilde B^{-1/2}$, which recovers the truncation operator used in the finite-dimensional proof.
	In general, Lemma~\ref{lem:douglas-factorization} allows us to choose a contraction satisfying \eqref{eq:douglas-truncation-contraction} without taking an inverse.
\end{remark}

\begin{remark}[Factorization in maximal $f$-divergences]
	\label{rem:douglas-hiai}
	The square-root factorization in Lemma~\ref{lem:douglas-factorization}
	also appears in Hiai's definition of maximal $f$-divergences on
	von Neumann algebras~\cite[Lemma~2.1 and Definition~2.3]{Hiai2018Maximal}.
\end{remark}

We next prove the second-moment estimate without using $B^{-1}$.

\begin{theorem}[Infinite-dimensional non-asymptotic resolvability bound]
	\label{thm:infinite-dimensional-resolvability-one-shot}
	Let $\mathscr{H}$ be a separable Hilbert space, let $\mathcal X$ be a finite set, and let $V:\mathcal X\longrightarrow\mathcal S(\mathscr{H})$, $x\longmapsto V_x$ be a classical-quantum channel.
	Let $Q$ be a probability distribution on $\mathcal X$ and write $V_Q:=\sum_{x\in\mathcal X}Q(x)V_x$. Let $X_1,\ldots,X_L$ be independent random variables with distribution $Q$. Then, for every nonnegative $B\in\mathcal{T}_1(\mathscr{H})$,
	\begin{equation}
		\label{eq:infinite-dimensional-resolvability-one-shot} \mathbb{E} \left\| \frac1L\sum_{\ell=1}^L V_{X_\ell}-V_Q \right\|_1 \leq 4\sqrt{ \sum_x Q(x)\Tr(V_x-B)_+ } + \sqrt{\frac{\Tr B}{L}}.
	\end{equation}
\end{theorem}

\begin{proof}
	For every $x\in\mathcal X$, apply Proposition~\ref{prop:douglas-truncation} with $A=V_x$ and define $V'_x:=\mathcal{F}_{V_x,B}(V_x)$, $V''_x:=V_x-V'_x$. Then
	$0\leq V'_x\leq B$, $\Tr V'_x\leq1$, and
	$\|V''_x\|_1\leq2\sqrt{\Tr(V_x-B)_+}$.
	Put $V'_Q:=\mathbb{E}_Q[V'_X]$, $V''_Q:=\mathbb{E}_Q[V''_X]$. The triangle inequality gives
	\begin{align}
		\mathbb{E} \left\| \frac1L\sum_{\ell=1}^L V_{X_\ell}-V_Q \right\|_1 & \leq \mathbb{E} \left\| \frac1L\sum_{\ell=1}^L V'_{X_\ell}-V'_Q \right\|_1 \nonumber                           \\
		                                                                    & \quad+ \mathbb{E} \left\| \frac1L\sum_{\ell=1}^L V''_{X_\ell}-V''_Q \right\|_1. \label{eq:resolvability-split}
	\end{align}
	For the second term,
	\begin{align}
		\mathbb{E} \left\| \frac1L\sum_{\ell=1}^L V''_{X_\ell}-V''_Q \right\|_1 & \leq 2\mathbb{E}_Q\|V''_X\|_1 \nonumber                                                      \\
		                                                                        & \leq 4\mathbb{E}_Q \sqrt{\Tr(V_X-B)_+} \nonumber                                             \\
		                                                                        & \leq 4\sqrt{ \mathbb{E}_Q\Tr(V_X-B)_+ }. \label{eq:resolvability-remainder-bound}
	\end{align}

	It remains to estimate the first term in \eqref{eq:resolvability-split}.
	The inequality $0\leq V'_x\leq B$ and Lemma~\ref{lem:douglas-factorization} imply that, for each $x$, there exists a positive contraction $0\leq C_x\leq\1_{\mathscr{H}}$ such that
	\begin{equation}
		\label{eq:resolvability-relative-density} V'_x=B^{1/2}C_xB^{1/2}.
	\end{equation}
	This equation replaces the formal finite-dimensional expression $C_x=B^{-1/2}V'_xB^{-1/2}$.

	Set $\overline C:=\mathbb{E}_Q[C_X]$. Then $V'_Q=B^{1/2}\overline C B^{1/2}$.
	Define the centered samples $Z_\ell:=C_{X_\ell}-\overline C$ and their average
	$\bar Z_L:=\frac1L\sum_{\ell=1}^L Z_\ell$.
	Thus $\frac1L\sum_{\ell=1}^L V'_{X_\ell}-V'_Q = B^{1/2}\bar Z_L B^{1/2}$.
	By the Schatten H\"older inequality and Jensen's inequality,
	\begin{align}
		\mathbb{E} \left\|B^{1/2}\bar Z_L B^{1/2}\right\|_1 & \leq \sqrt{\Tr B}\, \sqrt{ \mathbb{E} \Tr\!\left(B^{1/2}\bar Z_L^2 B^{1/2}\right) }. \label{eq:resolvability-second-moment-holder}
	\end{align}
	Since the $Z_\ell$ are independent and $\mathbb{E}Z_\ell=0$, all cross terms vanish and
	\begin{align}
		\mathbb{E} \Tr\!\left(B^{1/2}\bar Z_L^2 B^{1/2}\right) & = \frac1L \mathbb{E}_Q \Tr\!\left[ B^{1/2}(C_X-\overline C)^2B^{1/2} \right] \nonumber                       \\
		                                                 & = \frac1L \left\{ \mathbb{E}_Q\Tr(B^{1/2}C_X^2B^{1/2}) - \Tr(B^{1/2}\overline C^2B^{1/2}) \right\} \nonumber \\
		                                                 & \leq \frac1L \mathbb{E}_Q\Tr(B^{1/2}C_X^2B^{1/2}) \nonumber                                                  \\
		                                                 & \leq \frac1L \mathbb{E}_Q\Tr(B^{1/2}C_XB^{1/2}) \nonumber                                                    \\
		                                                 & = \frac1L\mathbb{E}_Q\Tr V'_X \leq \frac1L. \label{eq:resolvability-second-moment}
	\end{align}
	Here we used $0\leq C_X\leq\1_{\mathscr{H}}$, and hence $C_X^2\leq C_X$. Equations \eqref{eq:resolvability-second-moment-holder} and \eqref{eq:resolvability-second-moment} yield
	\begin{equation}
		\label{eq:resolvability-truncated-bound} \mathbb{E} \left\| \frac1L\sum_{\ell=1}^L V'_{X_\ell}-V'_Q \right\|_1 \leq \sqrt{\frac{\Tr B}{L}}.
	\end{equation}
	Combining \eqref{eq:resolvability-split}, \eqref{eq:resolvability-remainder-bound}, and \eqref{eq:resolvability-truncated-bound} proves~\eqref{eq:infinite-dimensional-resolvability-one-shot}.
\end{proof}

\begin{remark}
	\label{rem:resolvability-support-condition}
	The inequality $0\leq V'_x\leq B$ implies
	$\ker B\subseteq\ker V'_x$, hence
	$\operatorname{supp}V'_x\subseteq\operatorname{supp}B$.
	Douglas's theorem gives a bounded positive contraction $C_x$ on
	$\mathscr H$ satisfying \eqref{eq:resolvability-relative-density},
	without using $B^{-1/2}$, which may be unbounded even on
	$\operatorname{supp}B$.
	Thus neither faithfulness of $B$ nor a lower bound
	$B\geq c\,\1_{\mathscr H}$ with $c>0$ is required.
	No support inclusion is assumed for the original states $V_x$.
\end{remark}

\begin{proof}[Proof of Theorem~\ref{thm:infinite-dimensional-resolvability-spectrum}]
	Let $R>\overline I(\shat P,\shat V)$. Choose $a$ such that $\overline I(\shat P,\shat V)<a<R$ and set $L_n:=\left\lceil e^{nR}\right\rceil$, $B_n:=e^{na}V_{P_n}^{(n)}$. The operator $B_n$ is positive and trace class even when $\mathscr{H}_n$ is infinite-dimensional, with $\Tr B_n=e^{na}$.

	Let $X_{n,1},\ldots,X_{n,L_n}$ be independent random variables with distribution $P_n$. Theorem~\ref{thm:infinite-dimensional-resolvability-one-shot} gives
	\begin{align}
		\mathbb{E} \left\| \frac1{L_n} \sum_{\ell=1}^{L_n}V_{X_{n,\ell}}^{(n)} - V_{P_n}^{(n)} \right\|_1 & \leq 4\sqrt{ \sum_x P_n(x) \Tr\!\left( V_x^{(n)}-e^{na}V_{P_n}^{(n)} \right)_+ } \nonumber
		\\
		                                                                                                  & \quad+ \sqrt{\frac{e^{na}}{L_n}}. \label{eq:infinite-dimensional-resolvability-random-bound}
	\end{align}
	Let $\Pi_{n,x}(a) := \left\{ V_x^{(n)}-e^{na}V_{P_n}^{(n)}>0 \right\}$. Then
	\begin{align}
		\Tr\!\left( V_x^{(n)}-e^{na}V_{P_n}^{(n)} \right)_+ & = \Tr\!\left[ \left( V_x^{(n)}-e^{na}V_{P_n}^{(n)} \right) \Pi_{n,x}(a) \right] \nonumber \\
		                                                    & \leq \Tr\!\left[ V_x^{(n)}\Pi_{n,x}(a) \right].
	\end{align}
	Since $a>\overline I(\shat P,\shat V)$, \eqref{eq:spectral-strict-thresholds} gives
	\[
		\sum_xP_n(x) \Tr\!\left( V_x^{(n)}-e^{na}V_{P_n}^{(n)} \right)_+ \leq \delta_n(a\mid\shat P,\shat V) \longrightarrow0.
	\]
	Moreover, $\sqrt{\frac{e^{na}}{L_n}} \leq e^{-n(R-a)/2} \longrightarrow0$. Thus the expectation on the left-hand side of \eqref{eq:infinite-dimensional-resolvability-random-bound} converges to zero.
	For every $n$ one may therefore choose a deterministic realization $\Phi_n$ whose trace-norm error is no larger than the expectation.
	The resulting sequence satisfies $\left\| V_{\Phi_n}^{(n)}-V_{P_n}^{(n)} \right\|_1 \longrightarrow0$ and $\limsup_{n\to\infty} \frac1n\log L_n \leq R$. Since $R>\overline I(\shat P,\shat V)$ was arbitrary, \eqref{eq:infinite-dimensional-resolvability-spectrum} follows.
\end{proof}

% !TeX root = ../main.tex
\section{Quantum capacity of general quantum channels}
\label{sec:general-quantum-capacity}

We first prove the capacity formula for entanglement generation
(Theorem~\ref{thm:general-eg-capacity}).
We then show that entanglement transmission and subspace transmission
have the same capacity (Theorem~\ref{thm:separable-quantum-capacity-equivalence}).
Finally, Subsection~\ref{subsec:other-general-capacity-formulas}
compares our formula with that of Buscemi and Datta~\cite{BuscemiDatta2010},
distinguishing equality after optimization from comparisons at fixed inputs.

\subsection{Entanglement generation capacity of general quantum channels}
For composite systems, juxtaposition denotes a tensor product, as in $AB=A\otimes B$.
For a unit vector $\ket\phi$, we also write $\phi:=\ket\phi\!\bra\phi$
when the context calls for the corresponding density operator.
This convention also applies to indexed and decorated state symbols.

We review an entanglement generation protocol over a quantum channel.
Let $\shat{\cN} = \{ \cN_n: A_n \to B_n \}_{n \in \N}$ be a general quantum channel.
The aim of this protocol is to generate a bipartite state between Alice and Bob, which is close to a maximally entangled state.
An \emph{entanglement generation code} for the $n$-th block is given by a pair
\[
	\mathcal{C}_n = (\ket{\Psi_n}^{P_n A_n}, D_n: B_n \to Q_n)
\]
of a pure bipartite state $\ket{\Psi_n}^{P_n A_n}$ and a
decoding channel $D_n$, where $P_n$ and $Q_n$ are auxiliary systems of the same finite dimension $K_n\geq1$ for Alice and Bob, respectively.
Its rate is
\[
	\frac{1}{n} \log | \mathcal{C}_n |,
	\qquad | \mathcal{C}_n | := \dim P_n = \dim Q_n.
\]
The output state of the protocol for a given code is
\[
	\Omega_n^{P_nQ_n} := (\idop_{P_n} \otimes (D_n \circ \cN_n))(\proj{\Psi_n}),
\]
where $\idop_{P_n}$ denotes the identity channel on $P_n$.
The error of the code is defined by
\[
	\epsilon(\mathcal{C}_n) := \min_{\Phi} \| \Omega_n^{P_nQ_n} - \Phi^{P_nQ_n} \|_1,
\]
where the minimum is taken over all maximally entangled states on $P_n Q_n$.
A real number $R$ is said to be an \emph{achievable rate for entanglement generation} via $\shat{\cN}$ if there exists a sequence of codes $\{ \mathcal{C}_n \}_{n \in \N}$ satisfying
\[
	\lim_{n \to \infty} \epsilon(\mathcal{C}_n) = 0,
	\qquad
	\liminf_{n \to \infty} \frac{1}{n} \log | \mathcal{C}_n | \ge R.
\]
Finally, the \emph{entanglement generation capacity} of $\shat{\cN}$ is defined by
\[
	Q_{\mathrm{EG}}(\shat{\cN})
	:= \sup\{R\in\mathbb{R}: R \text{ is achievable for entanglement generation via } \shat{\cN}\},
\]
allowing $+\infty$.

In order to state our main result, we introduce an information-spectrum version of coherent information.
An \emph{ensemble} on the system $A$ is a family $\mathcal{E} = \{ (p(x), \rho_{x}^{A}) \}_{x \in \mathcal{X}}$ of pairs labelled by a finite set $\mathcal{X}$, where $p$ is a probability distribution
on $\mathcal{X}$ and $\rho_{x}^{A}$ is a state on $A$ for each $x \in \mathcal{X}$.
An ensemble defines a classical-quantum state
\[
	\omega^{XA} := \sum_{x \in \mathcal{X}} p(x) \proj{x} \otimes \rho_{x}^{A}.
\]
For a quantum channel $\cN:A\to B$, choose a Stinespring isometry
$U:A\to B\otimes E$, with $E$ separable, and define its \emph{complementary channel}
by $\cN^c(\rho):=\Tr_B U\rho U^*$.
Applying $\cN$ and $\cN^c$ to the system $A$ gives the ensembles $\cN(\cE) := \{ (p(x), \cN(\rho_{x}^{A})) \}_{x \in
	\mathcal{X}}$ and $\cN^c(\cE) := \{ (p(x), \cN^c(\rho_{x}^{A})) \}_{x \in \mathcal{X}}$ on $B$ and $E$, respectively.
The corresponding classical-quantum states are $\omega^{XB} := (\idop_X \otimes \cN)(\omega^{XA})$ and $\omega^{XE} := (\idop_X \otimes \cN^c)(\omega^{XA})$.
Suppose that we have a sequence of ensembles $\shat{\cE} = \{ \cE_n \}_{n \in \N}$, where $\cE_n$ is an ensemble on $A_n$.
For the resulting sequences of classical-quantum states
$\shat{\omega}^{XB} = \{ \omega_n^{XB} \}_{n \in \N}$ and $\shat{\omega}^{XE} = \{ \omega_n^{XE} \}_{n \in \N}$,
we define \emph{Bob's spectral inf-information rate} and \emph{Eve's spectral sup-information rate}, respectively, by
\begin{align}\label{eq:information-spectrum-chi}
	\underline{\chi}(\shat{\cE}, \shat{\cN}) = \underline{I}(\shat{X}; \shat{B})_{\hat{\cE}} & := \underline{D}(\shat{\omega}^{XB} \| \shat{\omega}^{X} \otimes \shat{\omega}^{B}), \quad \\
	\overline{\chi}(\shat{\cE}, \shat{\cN}^c) = \overline{I}(\shat{X}; \shat{E})_{\hat{\cE}} & := \overline{D}(\shat{\omega}^{XE} \| \shat{\omega}^{X} \otimes \shat{\omega}^{E}).
\end{align}
Here, $\underline{D}$ and $\overline{D}$ denote the spectral inf- and sup-divergences, respectively; see section~\ref{sec:spectral-preliminaries} for the definitions.
We regard $\underline{\chi}(\shat{\cE}, \shat{\cN})$ and $\overline{\chi}(\shat{\cE}, \shat{\cN}^c)$ as information-spectrum versions of Holevo mutual information of $\shat{\cE}$ with respect to
$\shat{\cN}$ and $\shat{\cN}^c$, respectively.

The following theorem is the main result of this paper. It characterizes the entanglement generation capacity of a general sequence of quantum channels.
Proposition~\ref{prop:general-eg-direct} proves the direct part, and Proposition~\ref{prop:general-eg-converse} proves the converse.

\begin{theorem}[General formula for the entanglement generation capacity]\label{thm:general-eg-capacity}
	Let $\shat{\cN} = \{ \cN_n: A_n \to B_n \}_{n \in \N}$ be a general sequence of channels on separable Hilbert spaces, with the conventions of Section~\ref{sec:spectral-preliminaries}.
	Then we have the following formula for the entanglement generation capacity of $\shat{\cN}$:
	\begin{align*}
		Q_{\mathrm{EG}}(\shat{\cN}) = \sup_{\substack{\shat{\cE}: \\\overline{\chi}(\shat{\cE},\shat{\cN}^c)<\infty}} \left\{ \underline{\chi}(\shat{\cE}, \shat{\cN}) - \overline{\chi}(\shat{\cE}, \shat{\cN}^c) \right\},
	\end{align*}
	where the supremum is taken over all sequences of ensembles $\shat{\cE} = \{ \cE_n \}_{n \in \N}$, where every $\cE_n$ is a finite ensemble on $A_n$ that consists of orthogonal pure states, and the sequence satisfies
	$\overline{\chi}(\shat{\cE},\shat{\cN}^c)<\infty$.
	The equality is in $[0,+\infty]$.
\end{theorem}

\begin{remark}[Finiteness of Eve's spectral sup-information]
	\label{rem:finite-eve-spectral-rate}
	The condition $\overline\chi(\shat{\cE},\shat{\cN}^c)<\infty$ makes the difference well-defined.
	Without this restriction, even finite block spaces allow the undefined
	expression $+\infty-(+\infty)$: take $d_n=\lceil e^{n^2}\rceil$,
	the isometry $|x\rangle\mapsto|x\rangle^{B_n}|x\rangle^{E_n}$ on
	$\mathbb C^{d_n}$, and the uniform orthogonal input ensemble.
	Both spectral information rates equal $+\infty$.
	Given any sequence of entanglement generation codes with vanishing error,
	the proof of Proposition~\ref{prop:general-eg-converse} constructs an ensemble
	sequence for which Eve's spectral sup-information rate is zero.
	Thus the restriction loses no operational rate.
	Singleton ensembles show that the supremum is at least zero.
\end{remark}

\subsubsection{Direct coding theorem}
\label{subsec:general-eg-direct}

Following the wiretap construction in~\cite{OgawaPreprint},
we apply the packing estimate of Hayashi--Nagaoka~\cite[Lemmas~2--3 and Eq.~(22)]{HayashiNagaoka2003}
and the resolvability bound of Theorem~\ref{thm:infinite-dimensional-resolvability-one-shot}
to the same random codebook.
We then remove repeated symbols and convert the resulting private code into an entanglement generation code using Devetak's construction~\cite[Proof of Theorem~5]{Devetak2005}.

We recall the random packing estimate of Hayashi--Nagaoka~\cite[Lemma~3 and Eq.~(22)]{HayashiNagaoka2003}.
Their channel model already allows separable, infinite-dimensional Hilbert spaces~\cite[Section~2]{HayashiNagaoka2003}.
For the reader's convenience, we include a proof based on their operator inequality~\cite[Lemma~2]{HayashiNagaoka2003},
writing out the square-root measurement construction using bounded operators and a strong-operator limit.

\begin{lemma}[Random packing on a separable output space]
	\label{lem:general-cq-random-packing}
	Let $\mathcal X$ be finite, let $W:\mathcal X\to\mathcal S(B)$ be a c-q channel with $B$ separable,
	and let $p$ be a probability distribution with $W_p:=\sum_xp(x)W_x$.
	For $N$ independent samples $X_1,\ldots,X_N$ of law $p$ and $t>0$, there is a sub-POVM
	$\{\Lambda_i\}_{i=1}^N$, depending on $t$ and the entire sampled codebook, such that
	\begin{equation}
		\mathbb E \left[ \frac1N\sum_{i=1}^N(1-\Tr\Lambda_iW_{X_i}) \right]
		\leq2\sum_xp(x)\Tr W_x\{W_x-tW_p\leq0\}
		+\frac{4(N-1)}t.
		\label{eq:general-cq-random-packing}
	\end{equation}
\end{lemma}

\begin{proof}
	Put $\Pi_x:=\{W_x-tW_p>0\}$.
	For a fixed sampled codebook, write $\Pi_i:=\Pi_{X_i}$ and $S:=\sum_i\Pi_i$,
	and let $P_S$ denote the support projection of $S$.
	Since $0\leq\Pi_i\leq S$ and $\Pi_i^{1/2}=\Pi_i$,
	Lemma~\ref{lem:douglas-factorization} gives a contraction $D_i$ such that
	$\Pi_i=S^{1/2}D_i$.
	Put $C_i:=P_SD_i$. Then $C_i$ is a contraction with
	$\operatorname{ran}C_i\subseteq P_SB$, and
	$S^{1/2}C_i=\Pi_i$ since $S^{1/2}P_S=S^{1/2}$.
	Define $\Lambda_i:=C_iC_i^*$.
	Since $\Pi_i$ is a projection,
	$S^{1/2}\Lambda_iS^{1/2}=\Pi_i$, and summation gives
	$S^{1/2}(\sum_i\Lambda_i-P_S)S^{1/2}=0$.
	The operator in parentheses is supported on $P_SB$, and $\operatorname{ran}S^{1/2}$ is dense there.
	Thus $\sum_i\Lambda_i=P_S\leq \1_B$, as required.

	This definition also supplies a bounded regularization of the formal square-root measurement.
	For $\eta>0$,
	\[
		\Lambda_{i,\eta}:=(S+\eta \1_B)^{-1/2}\Pi_i(S+\eta \1_B)^{-1/2}
		=f_\eta(S)\Lambda_if_\eta(S),\qquad
		f_\eta(s):=\sqrt{\frac{s}{s+\eta}}.
	\]
	Since $f_\eta(S)\to P_S$ strongly, $\Lambda_{i,\eta}\to\Lambda_i$ strongly.
	The Hayashi--Nagaoka operator inequality~\cite[Lemma~2]{HayashiNagaoka2003}, with
	$A=\Pi_i$, $T=\sum_{j\ne i}\Pi_j+\eta \1_B$, and parameter $c=1$, gives
	\[
		\1_B-\Lambda_{i,\eta}
		\leq2(\1_B-\Pi_i)+4\sum_{j\ne i}\Pi_j+4\eta \1_B.
	\]
	Taking the strong limit proves the same inequality for $\Lambda_i$ without the last term.
	All operators entering this argument are bounded; no bounded generalized inverse of $S$ is assumed.

	Taking the expectation of its trace against $W_{X_i}$ gives
	\[
		\mathbb E(1-\Tr\Lambda_iW_{X_i})
		\leq2\sum_xp(x)\Tr W_x(\1_B-\Pi_x)
		+4(N-1)\sum_yp(y)\Tr W_p\Pi_y.
	\]
	Independence was used only for $j\ne i$.
	The defining spectral projection satisfies
	$t\Tr W_p\Pi_y\leq\Tr W_y\Pi_y\leq1$.
	Averaging over $i$ proves~\eqref{eq:general-cq-random-packing}.
\end{proof}

\begin{lemma}[Packing and resolvability for the same random codebook]
	\label{lem:same-codebook-packing-resolvability}
	Let $W:\mathcal X\to\mathcal S(B)$ and $V:\mathcal X\to\mathcal S(E)$ be c-q channels,
	where $\mathcal X$ is finite and $B,E$ are separable.
	Let $X_{km}$, $1\leq k\leq K$, $1\leq m\leq M$, be independent samples of law $p$.
	Write $W_p:=\sum_xp(x)W_x$ and $V_p:=\sum_xp(x)V_x$.
	Fix $t>0$. For each sampled codebook, let $\{\Lambda_{km}\}_{k,m}$ be the
	sub-POVM constructed in the proof of Lemma~\ref{lem:general-cq-random-packing}
	with threshold $t$. Then for every $u>0$ we have
	\begin{align}
		\mathbb E\varepsilon_B
		 & \leq2\sum_xp(x)\Tr W_x\{W_x-tW_p\leq0\}+\frac{4(KM-1)}t,
		\label{eq:same-codebook-packing}                                \\
		\mathbb E\delta_E
		 & \leq4\sqrt{\sum_xp(x)\Tr(V_x-uV_p)_+}+\sqrt{\frac uM},
		\label{eq:same-codebook-resolvability}
	\end{align}
	where $\varepsilon_B:=(KM)^{-1}\sum_{k,m}(1-\Tr\Lambda_{km}W_{X_{km}})$ and
	$\delta_E:=K^{-1}\sum_k\|M^{-1}\sum_mV_{X_{km}}-V_p\|_1$.
	In particular, there exists a deterministic codebook, with its associated
	sub-POVM, for which $\varepsilon_B+\delta_E$ is no larger than the sum of
	the right-hand sides of \eqref{eq:same-codebook-packing} and
	\eqref{eq:same-codebook-resolvability}.
\end{lemma}

\begin{proof}
	The first estimate is Lemma~\ref{lem:general-cq-random-packing} with $N=KM$.
	For each $k$, apply Theorem~\ref{thm:infinite-dimensional-resolvability-one-shot} to its $M$ samples
	and to the positive trace-class comparison operator $uV_p$, whose trace is $u$.
	Averaging those $K$ estimates proves the second inequality.
	Both errors are nonnegative functions of the same sampled codebook
	$\mathcal C=(X_{km})$, with the sub-POVM determined by $t$ and $\mathcal C$
	and the comparison state $V_p$ fixed.
	Since the codebook distribution has finite support, there exists a
	realization $\mathcal C_*$ such that
	\[
		\varepsilon_B(\mathcal C_*)+\delta_E(\mathcal C_*)
		\leq\mathbb E[\varepsilon_B+\delta_E]
		=\mathbb E\varepsilon_B+\mathbb E\delta_E.
	\]
	Consequently, each error for this same codebook is bounded by the sum
	of the two displayed upper bounds.  No independence between the two
	errors is needed.
\end{proof}

The next lemma converts the one-shot packing and resolvability estimates of
Lemma~\ref{lem:same-codebook-packing-resolvability} into a sequence of c-q private codes,
from which we construct entanglement generation codes in Lemma~\ref{lem:pure-private-code-coherent-lifting}.

\begin{lemma}[Private-code sequence from c-q wiretap coding]
	\label{lem:ogawa-private-code-sequence}
	Let $W_n:\mathcal X_n\longrightarrow\mathcal S(B_n)$ and $V_n:\mathcal X_n\longrightarrow\mathcal S(E_n)$ be sequences of c-q channels on separable Hilbert spaces, and let $P_n$ be a finitely
	supported distribution on $\mathcal X_n$.
	Define
	\begin{align*}
		\omega_n^{XB} & :=\sum_xP_n(x)\proj x^X\otimes W_{n,x}, & \omega_n^{XE} & :=\sum_xP_n(x)\proj x^X\otimes V_{n,x},
	\end{align*}
	and put $I_B:=\underline D(\shat{\omega}^{XB}\|\shat{\omega}^X\otimes\shat{\omega}^B)$ and $I_E:=\overline D(\shat{\omega}^{XE}\|\shat{\omega}^X\otimes\shat{\omega}^E)$.
	Suppose that $R>0$ and $R_E\geq0$ satisfy
	\begin{equation}
		R+R_E<I_B, \qquad R_E>I_E. \label{eq:ogawa-private-code-rate-split}
	\end{equation}
	Then there are positive integers $K'_n$ and $M'_n$, pairwise distinct symbols
	\begin{equation*}
		x_{n,km}\in\mathcal X_n, \qquad 1\leq k\leq K'_n,\quad 1\leq m\leq M'_n,
	\end{equation*}
	a sub-POVM $\{\Lambda_{n,km}\}_{k,m}$ on $B_n$, and a state $\theta_n\in\mathcal S(E_n)$ such that
	\begin{align}
		\lim_{n\to\infty}\frac1n\log K'_n & =R, \label{eq:ogawa-private-code-message-rate}         \\
		\lim_{n\to\infty}\frac1n\log M'_n & =R_E, \label{eq:ogawa-private-code-randomization-rate}
	\end{align}
	and
	\begin{align}
		\varepsilon_n & :=\frac1{K'_nM'_n}\sum_{k=1}^{K'_n} \sum_{m=1}^{M'_n} \left(1-\Tr\Lambda_{n,km}W_{n,x_{n,km}}\right) \longrightarrow0, \label{eq:ogawa-private-code-error}       \\
		\delta_n      & :=\frac1{K'_n}\sum_{k=1}^{K'_n} \left\| \frac1{M'_n}\sum_{m=1}^{M'_n}V_{n,x_{n,km}} -\theta_n \right\|_1 \longrightarrow0. \label{eq:ogawa-private-code-secrecy}
	\end{align}
\end{lemma}

\begin{proof}
	We first choose the codebook sizes and spectral thresholds with strict slack in the rate constraints.
	By the rate assumptions, choose finite numbers $a,b$ satisfying
	$R+R_E<a<I_B$ and $I_E<b<R_E$.
	Set $K_n:=\lceil e^{nR}\rceil$ and $M_n:=\lceil e^{nR_E}\rceil$.

	These choices make both expected errors tend to zero.
	Apply Lemma~\ref{lem:same-codebook-packing-resolvability} with $t=e^{na}$, $u=e^{nb}$,
	and with the finitely supported law $P_n$.
	By the block-diagonal form of $\omega_n^{XB}$, the first term in
	\eqref{eq:same-codebook-packing} is $2(1-F_n(a))$ for the pair
	$\omega_n^{XB},\omega_n^X\otimes\omega_n^B$.
	It tends to zero by \eqref{eq:spectral-strict-thresholds} since $a<I_B$.
	For Eve,
	\[
		\sum_xP_n(x)\Tr(V_{n,x}-e^{nb}V_{P_n})_+
		\leq\sum_xP_n(x)\Tr V_{n,x}\{V_{n,x}-e^{nb}V_{P_n}>0\}\longrightarrow0,
	\]
	where $V_{P_n}:=\sum_xP_n(x)V_{n,x}$ and the limit follows from
	\eqref{eq:spectral-strict-thresholds} since $b>I_E$.
	Moreover $K_nM_ne^{-na}\to0$ and $e^{nb}/M_n\to0$.

	By the last assertion of Lemma~\ref{lem:same-codebook-packing-resolvability},
	we can choose a deterministic codebook and a sub-POVM for each $n$ such that
	\begin{equation}
		\varepsilon_n^{(0)}
		:=\frac1{K_nM_n}\sum_{k,m}(1-\Tr\Lambda_{n,km}W_{n,x_{n,km}})\longrightarrow0.
		\label{eq:ogawa-private-code-raw-error}
	\end{equation}
	With $\rho_{n,k}^E:=M_n^{-1}\sum_mV_{n,x_{n,km}}$ and the common state
	$\theta_n:=V_{P_n}$, the same codebook satisfies
	\begin{equation}
		\delta_n^{(0)}:=\frac1{K_n}\sum_k\|\rho_{n,k}^E-\theta_n\|_1\longrightarrow0.
		\label{eq:ogawa-private-code-common-state}
	\end{equation}

	\medskip
	A \emph{bin} is the row of the codebook corresponding to a fixed message $k$.
	To obtain distinct input symbols and equal bin sizes, we remove duplicate occurrences,
	discard bins with too many deletions, and trim the surviving bins to a common size.
	We keep the original indices throughout these estimates and relabel the retained entries at the end.

	For each symbol that appears more than once in the entire codebook,
	we retain one occurrence and remove the others.
	If the same symbol $x$ appears $r$ times, its corresponding success probabilities satisfy
	$\sum_{i=1}^r s_i=\Tr W_{n,x}\sum_{i=1}^r\Lambda_i\leq1$ by the sub-POVM property.
	Consequently $\sum_{i=1}^r(1-s_i)\geq r-1$.
	Summing this inequality over all groups of identical symbols shows that the total number $D_n$
	of deletions needed to retain one occurrence of each symbol satisfies
	\begin{equation}
		D_n\leq\varepsilon_n^{(0)}K_nM_n.
		\label{eq:ogawa-private-code-deletions}
	\end{equation}

	We next discard all bins that have too many deletions.
	Let $d_{n,k}$ be the number of deletions of symbols from bin $k$ in the first step and put $\eta_n:=\sqrt{\varepsilon_n^{(0)}}$.
	If $\eta_n>0$, we discard every bin satisfying $d_{n,k}>\eta_nM_n$; if $\eta_n=0$, then $D_n=0$ and no bin is discarded.
	Let $\mathcal K_n\subseteq\{1,\ldots,K_n\}$ be the set of surviving bins.
	Their number $K'_n:=|\mathcal K_n|$ satisfies
	$\alpha_n:= K'_n / K_n \geq1-\eta_n \longrightarrow 1$.
	Indeed, when $\eta_n>0$, the number of discarded bins $b_n:=K_n-K'_n$ satisfies
	$b_n\eta_nM_n\leq D_n\leq\varepsilon_n^{(0)}K_nM_n$, whence $b_n\leq\eta_nK_n$.
	This weak inequality also covers $b_n=D_n=0$.

	We next give every surviving bin the same number of symbols.
	For this construction, take $n$ sufficiently large.
	Spectral divergences between normalized states are nonnegative, so $R_E>I_E\geq0$ implies $M_n\to\infty$.
	We may therefore assume $\eta_n\leq1/2$ and $M_n\geq2$.
	Every surviving bin contains at least $(1-\eta_n)M_n$ distinct symbols.
	Retain an arbitrary subset of common size $M'_n:=\lfloor(1-\eta_n)M_n\rfloor\geq1$ in each surviving bin.
	Then $\beta_n:=M'_n/M_n\geq1-\eta_n-1/M_n\to1$.
	All retained bins have the same size, and all retained symbols are pairwise distinct.
	For the finitely many earlier blocklengths choose any one input symbol and a one-message, one-randomizer code;
	this does not affect any limit in the statement.

	The retained fractions $\alpha_n$ and $\beta_n$ both tend to $1$, so the message
	and randomization rates are preserved:
	\begin{align}
		\lim_{n\to\infty}\frac1n\log K'_n & =R, \label{eq:ogawa-private-code-clean-message-rate}         \\
		\lim_{n\to\infty}\frac1n\log M'_n & =R_E. \label{eq:ogawa-private-code-clean-randomization-rate}
	\end{align}

	\medskip
	We retain the original decoding operators for the surviving entries; they still form a sub-POVM.
	The sum of their error probabilities is no larger than the total raw sum.
	After normalization by the retained codebook size, the decoding error therefore satisfies
	\begin{equation}
		\varepsilon_n \leq\frac{\varepsilon_n^{(0)}}{\alpha_n\beta_n} \longrightarrow0. \label{eq:ogawa-private-code-clean-error}
	\end{equation}

	To control secrecy, we first bound the change of Eve's average state within each surviving bin.
	Let $\rho_{n,k}^{\prime E}$ be the average of the outputs of $V_n$ over the retained
	$M'_n$ symbols in a bin $k\in\mathcal K_n$.
	If $\beta_n<1$, let $\sigma_{n,k}$ be the average over all symbols removed from that bin,
	including the symbols removed to equalize the bin sizes; if $\beta_n=1$, choose any state for $\sigma_{n,k}$.
	In either case $\rho_{n,k}^E=\beta_n\rho_{n,k}^{\prime E}+(1-\beta_n)\sigma_{n,k}$, which implies
	\begin{equation*}
		\|\rho_{n,k}^{\prime E}-\rho_{n,k}^E\|_1 \leq2(1-\beta_n).
	\end{equation*}

	We next bound the mean distance of the original states $\rho_{n,k}^E$
	from $\theta_n$ over the surviving bins. Since all summands are nonnegative, we have
	\begin{align*}
		\frac1{K'_n}\sum_{k\in\mathcal{K}_n} \|\rho_{n,k}^E-\theta_n\|_1 & \leq \frac{1}{K'_n} \sum_{k=1}^{K_n} \|\rho_{n,k}^E-\theta_n\|_1 \leq \frac{K_n}{K'_n} \delta_n^{(0)} = \frac{\delta_n^{(0)}}{\alpha_n} \longrightarrow 0.
	\end{align*}
	Combining these two estimates by the triangle inequality gives
	\begin{equation}
		\delta_n := \frac1{K'_n}\sum_{k\in\mathcal{K}_n} \|\rho_{n,k}^{\prime E}-\theta_n\|_1
		\leq\frac{\delta_n^{(0)}}{\alpha_n} +2(1-\beta_n) \longrightarrow0.
		\label{eq:ogawa-private-code-clean-secrecy}
	\end{equation}

	Finally, relabel the surviving bins by $1,\ldots,K'_n$ and the retained entries
	within each bin by $1,\ldots,M'_n$, together with their decoding operators.
	The resulting codebook has pairwise distinct symbols and satisfies
	\eqref{eq:ogawa-private-code-message-rate}--\eqref{eq:ogawa-private-code-secrecy},
	which proves the lemma.
\end{proof}

We use the \emph{fidelity}
$F(\rho,\sigma):=\|\sqrt\rho\sqrt\sigma\|_1$ and refer to
$F(\rho,\sigma)^2$ as the \emph{squared fidelity}.  In particular,
$F(\rho,\phi)^2=\bra\phi\rho\ket\phi$.

The next lemma gives a one-shot bound on the entanglement generation error in terms of the decoding and secrecy errors of the underlying c-q private code.
We use the Fourier averaging argument of Devetak's Lemma~4~\cite{Devetak2005}
to compare the actual and ideal outputs under an average decoding-error bound.

\begin{lemma}[Entanglement generation from a c-q private code]
	\label{lem:pure-private-code-coherent-lifting}
	Let $A,B,E$ be separable Hilbert spaces and $U:A\to B\otimes E$ an isometry.
	Let $\{\ket{\vphi_{km}}:1\leq k\leq K,1\leq m\leq M\}$ be a mutually orthonormal family of pure states in $A$,
	where $K$ and $M$ are finite positive integers.
	Set
	\begin{align*}
		\omega_{km} & :=\Tr_E\left[ U\vphi_{km}U^* \right],  & \sigma_{km} & :=\Tr_B\left[ U\vphi_{km}U^*\right], \\
		\sigma_k    & :=\frac1{M}\sum_{m=1}^{M} \sigma_{km}.
	\end{align*}
	Suppose that Bob has a sub-POVM $\{\Lambda_{km}\}_{k,m}$ on $B$.
	Fix a state $\theta^E$ and define
	\begin{align}
		\varepsilon & :=\frac{1}{KM}\sum_{k=1}^K\sum_{m=1}^{M} \left(1-\Tr\Lambda_{km}\omega_{km}\right), \label{eq:coherent-lifting-decoding-error} \\
		\delta      & :=\frac{1}{K}	\sum_{k=1}^K \|\sigma_k-\theta\|_1. \label{eq:coherent-lifting-resolvability-error}
	\end{align}
	Let $P$ and $Q$ be $K$-dimensional Hilbert spaces.
	Then there are orthonormal pure states $\{\ket{\varphi_k}\}_{k=1}^K$ of $A$ and a decoding channel $\mathcal D:B\to Q$ such that, for
	\begin{equation}
		\ket{\Psi}^{PA} :=\frac1{\sqrt K}\sum_{k=1}^K\ket{k}^P\ket{\varphi_k}^A,
	\end{equation}
	we have
	\begin{align}
		\left\| (\idop_P\otimes\mathcal D\circ\mathcal N) (\Psi) - \Phi_K^{PQ} \right\|_1
		\leq2\bigl(\sqrt{2\varepsilon}+\sqrt\delta\bigr) , \label{eq:coherent-lifting-final-bound}
	\end{align}
	where $\mathcal N:=\Tr_E\circ\operatorname{Ad}_U$ and $\ket{\Phi_K}:=K^{-1/2}\sum_k\ket{k}^P\ket{k}^Q$.
\end{lemma}

\begin{proof}
	We first realize Bob's measurement coherently, so that the channel and the measurement together are represented by a single isometry.
	Complete the sub-POVM by $\Lambda_\perp:=\1_B-\sum_{k,m}\Lambda_{km}$.
	By Lemma~\ref{lem:finite-outcome-naimark}, the coherent measurement is implemented by the isometry
	\begin{equation*}
		V:=\sum_{k,m}\ket{k,m}^Z\otimes\sqrt{\Lambda_{km}}
		+\ket\perp^Z\otimes\sqrt{\Lambda_\perp}:B\longrightarrow ZB.
	\end{equation*}
	Composing it with the physical channel gives the isometry
	$T:=(V\otimes\1_E)U:A\to ZBE$.

	For comparison, we construct an ideal isometry that attaches the correct label to each output codeword without disturbing it.
	Put $\ket{\vphi_{km}^\sprime}:=U\ket{\vphi_{km}}$.
	These output codewords are mutually orthonormal because $U$ is an isometry.
	Complete the projections $\vphi_{km}^\sprime$ by their orthogonal complement, and let
	$\widetilde V:BE\to ZBE$ be the coherent realization of this projective measurement, using the labels $(k,m)$ and $\perp$.
	Then $\widetilde T:=\widetilde VU:A\to ZBE$ satisfies
	\begin{equation}
		\widetilde T\ket{\vphi_{km}}
		=\ket{k,m}^Z\ket{\vphi_{km}^\sprime}^{BE}.
	\end{equation}
	This ideal isometry is used only for comparison and need not be implementable by an operation on $B$ alone.

	\medskip
	\noindent
	\textbf{Comparison with the ideal output.}
	Bob's decoding success probabilities provide lower bounds on the overlaps between the actual and ideal outputs for individual codewords.
	Put $s_{km}:=\Tr\Lambda_{km}\omega_{km}$.
	The diagonal overlaps satisfy
	\begin{align}
		d_{km}
		 & :=\braket{\stilde T\vphi_{km}}{T\vphi_{km}} \nonumber \\
		 & =\braket{\vphi_{km}^\sprime}
		{(\sqrt{\Lambda_{km}}\otimes\1_E)\vphi_{km}^\sprime}
		\geq s_{km},
	\end{align}
	since $\sqrt{\Lambda_{km}}\geq\Lambda_{km}$.
	In particular, every $d_{km}$ is real and nonnegative.

	We next choose a Fourier phase in each randomization bin so that the resulting superposition retains a large overlap between the actual and ideal outputs.
	Put $\zeta:=e^{2\pi i/M}$ and, for $s\in\{0,\ldots,M-1\}$, define
	\begin{equation*}
		\ket{\varphi_k(s)}
		:=\frac1{\sqrt M}\sum_{m=1}^M\zeta^{sm}\ket{\vphi_{km}}.
	\end{equation*}
	Averaging over the Fourier phases cancels the off-diagonal terms, leaving the diagonal overlaps estimated above.
	Indeed, the character orthogonality relation
	$M^{-1}\sum_{s=0}^{M-1}\zeta^{s(r-m)}=\delta_{mr}$ gives
	\begin{equation}
		\frac1M\sum_{s=0}^{M-1}
		\braket{\stilde T\varphi_k(s)}{T\varphi_k(s)}
		=\frac1M\sum_{m=1}^M d_{km}
		\geq1-\varepsilon_k,
		\label{eq:coherent-lifting-fourier-average}
	\end{equation}
	where $\varepsilon_k:=M^{-1}\sum_{m=1}^M(1-s_{km})$.
	Taking real parts, we may therefore choose an index $s_k$ such that
	\begin{equation}
		\Re\braket{\stilde T\varphi_k(s_k)}{T\varphi_k(s_k)}
		\geq1-\varepsilon_k.
		\label{eq:coherent-lifting-fourier-choice}
	\end{equation}
	This adapts Devetak's Fourier averaging argument to an average decoding-error bound.\footnote{
		The proof of Lemma~4 in~\cite{Devetak2005} uses precisely the Fourier average of the diagonal overlaps.
		In Devetak's formulation an additional common phase is allowed on one of the selected Fourier states to make its overlap real and nonnegative.
		Here the real-part estimate is sufficient, so no additional phase is needed.}
	Fix such an $s_k$ and write $\ket{\varphi_k}:=\ket{\varphi_k(s_k)}$.
	The resulting vectors $\ket{\varphi_k}$ are orthonormal, since they are normalized superpositions of disjoint subsets of the orthonormal family $\{\ket{\vphi_{km}}\}$.

	The selected phases allow us to combine the binwise overlap bounds into a trace-norm estimate for the full entangled state.
	For the state $\Psi$ in the lemma, define the actual output state and the comparison state by
	\begin{equation*}
		\ket{\Gamma}:=(\1_P\otimes T)\ket\Psi,
		\qquad
		\ket{\stilde\Gamma}:=(\1_P\otimes\stilde T)\ket\Psi.
	\end{equation*}
	Orthogonality of the labels in $P$ and \eqref{eq:coherent-lifting-fourier-choice} give
	$\Re\braket{\stilde\Gamma}{\Gamma}
		\geq1-K^{-1}\sum_{k=1}^K\varepsilon_k=1-\varepsilon$.
	Since both states are pure,
	$F(\widetilde\Gamma,\Gamma)
		=|\braket{\stilde\Gamma}{\Gamma}|\geq1-\varepsilon$.
	The pure-state trace-norm formula therefore yields
	\begin{align}
		\|\Gamma-\widetilde\Gamma\|_1
		 & =2\sqrt{1-F(\widetilde\Gamma,\Gamma)^2} \nonumber \\
		 & \leq2\sqrt{2\varepsilon-\varepsilon^2}
		\leq2\sqrt{2\varepsilon}.
		\label{eq:coherent-lifting-actual-to-proxy}
	\end{align}

	\medskip
	\noindent
	\textbf{Recovery from the comparison state.}
	The comparison state has a simple $PE$-marginal whose distance from a product state is exactly the secrecy error.
	Tracing out $ZB$ removes all cross terms because the labels $(k,m)$ in $Z$ are orthogonal.
	The Fourier phases consequently disappear, and the marginal is
	\begin{equation}
		\stilde\Gamma^{PE}
		=\frac1K\sum_{k=1}^K\proj{k}^P\otimes\sigma_k^E,
		\qquad
		\|\stilde\Gamma^{PE}-\tau_K^P\otimes\theta^E\|_1=\delta,
		\label{eq:coherent-lifting-proxy-marginal}
	\end{equation}
	where $\stilde\Gamma^{PE}:=\Tr_{ZB}\widetilde\Gamma$ and $\tau_K=K^{-1}\1_P$.
	The trace norm is exactly $\delta$ because the difference is block diagonal in the orthogonal labels $k$.
	The lower Fuchs--van de Graaf bound now gives
	\begin{equation}
		F(\stilde\Gamma^{PE},\tau_K^P\otimes\theta^E)
		\geq1-\frac\delta2.
		\label{eq:coherent-lifting-marginal-fidelity}
	\end{equation}

	By Uhlmann's theorem, we can lift this marginal fidelity bound to a comparison with a purification of the entangled target by applying an isometry on Bob's systems.
	Fix a purification $\ket{\vartheta}^{RE}$ of $\theta^E$ with $R$ separable.
	Here $\ket{\stilde\Gamma}$ purifies $\stilde\Gamma^{PE}$ on $ZB$, while
	$\ket{\Phi_K}^{PQ}\ket{\vartheta}^{RE}$ purifies $\tau_K^P\otimes\theta^E$ on $QR$.
	We use canonical tensor permutations to regard these purifications as vectors in
	$PE\otimes ZB$ and $PE\otimes QR$, respectively.
	Tensor factors in the expressions below are ordered as indicated by the system labels,
	with the required canonical permutations understood.
	Apply Lemma~\ref{lem:enlarged-ancilla-uhlmann} with $\mathscr H=PE$,
	$\mathscr K=ZB$, and $\mathscr L=QR$.
	It gives a separable ancilla $G$, a unit vector $\ket0^G$, and an isometry
	$S:ZB\to QRG$ such that, for
	\begin{equation*}
		\ket{\stilde\Gamma_S}:=(S\otimes\1_{PE})\ket{\stilde\Gamma},
		\qquad
		\ket\Xi:=\ket{\Phi_K}^{PQ}\ket{\vartheta}^{RE}\ket0^G,
	\end{equation*}
	both regarded as vectors in $PQREG$, we have
	\begin{equation}
		F(\widetilde\Gamma_S,\Xi)
		=F(\stilde\Gamma^{PE},\tau_K^P\otimes\theta^E)
		\geq1-\frac\delta2.
		\label{eq:coherent-lifting-global-uhlmann}
	\end{equation}
	The pure-state trace-norm formula therefore gives
	\begin{align}
		\|\widetilde\Gamma_S-\Xi\|_1
		 & =2\sqrt{1-F(\widetilde\Gamma_S,\Xi)^2} \nonumber \\
		 & \leq2\sqrt{\delta-\frac{\delta^2}{4}}
		\leq2\sqrt\delta.
		\label{eq:coherent-lifting-proxy-to-target}
	\end{align}

	\medskip
	\noindent
	\textbf{Construction of the decoder and final error bound.}
	We now apply the same Bob-side isometry to the actual protocol output and combine the two error bounds.
	Put $\ket{\Gamma_S}:=(S\otimes\1_{PE})\ket\Gamma$, regarded as a vector in $PQREG$.
	The triangle inequality and invariance of the trace norm under isometries give
	\begin{align}
		\|\Gamma_S-\Xi\|_1
		 & \leq\|\Gamma_S-\widetilde\Gamma_S\|_1
		+\|\widetilde\Gamma_S-\Xi\|_1 \nonumber    \\
		 & =\|\Gamma-\widetilde\Gamma\|_1
		+\|\widetilde\Gamma_S-\Xi\|_1 \nonumber    \\
		 & \leq2(\sqrt{2\varepsilon}+\sqrt\delta).
		\label{eq:coherent-lifting-trace-triangle}
	\end{align}
	The decoder consists of the coherent measurement $V$, followed by $S$ and the partial trace over $RG$:
	$\mathcal D:=\Tr_{RG}\circ\operatorname{Ad}_S\circ\operatorname{Ad}_V:B\to Q$.
	Taking the partial trace over $REG$ in \eqref{eq:coherent-lifting-trace-triangle} yields
	$(\idop_P\otimes\mathcal D\circ\mathcal N)(\Psi)$ and $\Phi_K^{PQ}$.
	Contractivity of the trace norm therefore proves \eqref{eq:coherent-lifting-final-bound}.
\end{proof}

\begin{remark}[Comparison with Devetak's conversion of private codes]
	In the proof of Theorem~5 in \cite{Devetak2005}, Devetak constructs the comparison
	state from the correctly decoded component of each codeword and uses the decoding
	error to bound the resulting change in the environment state. We construct the
	comparison state by attaching the correct label to each original channel output.
	Its reference--environment marginal therefore contains exactly the message averages
	that appear in the secrecy condition~\eqref{eq:coherent-lifting-resolvability-error}.
	We can thus apply Uhlmann's theorem once to obtain a single recovery isometry
	for all messages, with a recovery error bound for the comparison state that
	depends only on secrecy.
\end{remark}

\begin{proposition}[Direct part of Theorem~\ref{thm:general-eg-capacity}]
	\label{prop:general-eg-direct}
	For every sequence $\shat{\cE}=\{\cE_n\}_{n\in\N}$ of finite orthogonal pure-state ensembles
	satisfying $\overline\chi(\shat{\cE},\shat{\cN}^c)<\infty$,
	\begin{equation}
		Q_{\mathrm{EG}}(\shat{\cN}) \geq \underline\chi(\shat{\cE},\shat{\cN}) - \overline\chi(\shat{\cE},\shat{\cN}^c). \label{eq:general-eg-direct-fixed-ensemble}
	\end{equation}
\end{proposition}

\begin{proof}
	Write
	\begin{equation*}
		\cE_n=\{(p_n(x),\proj{\psi_{n,x}}):x\in\mathcal X_n\},
	\end{equation*}
	where the $\psi_{n,x}$ are mutually orthogonal.
	Fix complementary channels $\cN_n^c$ and set
	\begin{align*}
		W_{n,x}       & :=\cN_n(\proj{\psi_{n,x}}),             & V_{n,x}       & :=\cN_n^c(\proj{\psi_{n,x}}),           \\
		\omega_n^{XB} & :=\sum_xp_n(x)\proj x^X\otimes W_{n,x}, & \omega_n^{XE} & :=\sum_xp_n(x)\proj x^X\otimes V_{n,x}.
	\end{align*}
	For brevity put
	\begin{equation*}
		I_B:=\underline\chi(\shat{\cE},\shat{\cN}), \qquad I_E:=\overline\chi(\shat{\cE},\shat{\cN}^c).
	\end{equation*}

	If $I_B-I_E\leq0$, the assertion follows from $Q_{\mathrm{EG}}(\shat{\cN})\geq0$.
	We may therefore fix $0<R<I_B-I_E$ and choose a randomization rate $R_E$ such that
	\begin{equation}
		R_E>I_E, \qquad R+R_E<I_B. \label{eq:general-eg-rate-splitting}
	\end{equation}
	Here $0\leq I_E<\infty$ by the hypothesis and nonnegativity of spectral divergences for normalized states,
	so a finite $R_E$ exists for every such finite $R$, also when $I_B=+\infty$.

	In the notation of Section~\ref{sec:infinite-dimensional-resolvability}, take
	$P_n=p_n$ and $V_x^{(n)}=V_{n,x}$.
	The block-diagonal form of $\omega_n^{XE}$ gives
	$\overline I(\shat P,\shat V)=I_E=\overline\chi(\shat{\cE},\shat{\cN}^c)$.
	Thus $R_E>I_E$ is the resolvability rate condition for the complementary-channel outputs.
	Apply Lemma~\ref{lem:ogawa-private-code-sequence} to the induced c-q wiretap channel sequence $(\shat W,\shat V)$ and the distribution sequence $\{p_n\}_{n\in\N}$.
	We obtain pairwise distinct symbols $x_{n,km}$, a sub-POVM $\{\Lambda_{n,km}\}_{k,m}$, a state $\theta_n^E$, and integers $K'_n,M'_n$ satisfying \eqref{eq:ogawa-private-code-message-rate}--%
	\eqref{eq:ogawa-private-code-secrecy}.
	Put
	\begin{equation*}
		\ket{\psi_{n,km}} :=\ket{\psi_{n,x_{n,km}}}.
	\end{equation*}
	These vectors are mutually orthogonal because the retained symbols are pairwise distinct and every ensemble $\cE_n$ consists of orthogonal pure states.

	Choose a Stinespring isometry $U_n:A_n\to B_nE_n$ inducing $\cN_n$ and the fixed complementary channel $\cN_n^c$.
	Lemma~\ref{lem:pure-private-code-coherent-lifting}, applied with $K=K'_n$ and $M=M'_n$, and with the errors $\varepsilon_n$ and $\delta_n$ from \eqref{eq:ogawa-private-code-error} and
	\eqref{eq:ogawa-private-code-secrecy}, gives an entanglement-generation code of Schmidt rank $K'_n$ and error
	\begin{equation*}
		\epsilon_{\mathrm{EG},n} \leq 2\bigl(\sqrt{2\varepsilon_n}+\sqrt{\delta_n}\bigr) \longrightarrow0.
	\end{equation*}
	Since $n^{-1}\log K'_n\to R$, the rate $R$ is achievable.
	Hence every $0<R<I_B-I_E$ is achievable, and \eqref{eq:general-eg-direct-fixed-ensemble} follows.
	Taking the supremum over the stated ensemble sequences with finite Eve spectral sup-information
	proves the direct part of Theorem~\ref{thm:general-eg-capacity}.
\end{proof}

\subsubsection{Converse theorem}
\label{subsec:general-eg-converse}

For the converse, we extract a sequence of orthogonal pure-state ensembles
from any sequence of entanglement generation codes with vanishing error.

\begin{proposition}[Converse part of Theorem~\ref{thm:general-eg-capacity}]
	\label{prop:general-eg-converse}
	Let $\shat{\cN}=\{\cN_n:A_n\to B_n\}_{n\in\N}$ be a general sequence of channels
	on separable Hilbert spaces, with the conventions
	of Section~\ref{sec:spectral-preliminaries}.
	Then
	\begin{equation}
		Q_{\mathrm{EG}}(\shat{\cN})
		\leq
		\sup_{\substack{\shat{\cE}:\\
				\overline{\chi}(\shat{\cE},\shat{\cN}^c)=0}}
		\underline{\chi}(\shat{\cE},\shat{\cN}).
		\label{eq:general-eg-converse-capacity}
	\end{equation}
	The supremum is taken over all sequences $\shat{\cE}=\{\cE_n\}_{n\in\N}$
	of finite orthogonal pure-state ensembles on $A_n$ with
	$\overline{\chi}(\shat{\cE},\shat{\cN}^c)=0$.
	The inequality is understood in $[0,+\infty]$.
\end{proposition}

\begin{proof}
	% Paragraph 1: Fix an arbitrary achievable rate, its code sequence, the error, and the target.
	Let $R$ be any achievable rate for entanglement generation via $\shat{\cN}$,
	and let $\shat{\mathcal C}=\{\mathcal C_n\}_{n\in\N}$ be a sequence of codes
	achieving $R$.
	Write $K_n=|\mathcal C_n|$ and
	$\varepsilon_n=\epsilon(\mathcal C_n)\to0$.
	Choose a maximally entangled state $\Phi_n^{P_nQ_n}$ such that
	$\|\Omega_n^{P_nQ_n}-\Phi_n^{P_nQ_n}\|_1=\varepsilon_n$.
	This minimum is attained because the logical spaces $P_n,Q_n$
	are finite-dimensional.  All estimates below are independent of
	the dimensions of the physical spaces and of the growth of $K_n$.
	We show that Bob's spectral inf-information rate is at least $R$
	and that Eve's spectral sup-information rate is zero.

	% Paragraph 2: Extract a finite orthogonal input ensemble from the Schmidt decomposition.
	We obtain the input ensemble from a Schmidt decomposition
	\begin{equation}
		\ket{\Psi_n}^{P_nA_n}
		=\sum_{x\in\mathcal X_n}\sqrt{p_n(x)}
		\ket{x}^{P_n}\ket{\psi_{n,x}}^{A_n}.
		\label{eq:schmidt-decomposition}
	\end{equation}
	Here $\mathcal X_n\subseteq[K_n]$ indexes the positive Schmidt
	coefficients, and the vectors $\ket{\psi_{n,x}}$ are orthonormal.
	The decomposition is finite because $\dim P_n=K_n$, even when
	$A_n$ is infinite-dimensional.
	Set $\mathcal E_n=\{(p_n(x),\psi_{n,x})\}_{x\in\mathcal X_n}$.

	% Paragraph 3: Realize the classical labels and define the two channel-output c-q states.
	To represent the ensemble labels on $P_n$, complete the vectors
	$\ket{x}^{P_n}$ to an orthonormal basis of $P_n$ and extend $p_n$
	by zero to $[K_n]$.
	Only the classical distribution is extended; no additional input
	vectors in $A_n$ are needed.  In this basis define
	$\omega_n^{PB}=\sum_{x\in\mathcal X_n}p_n(x)\proj{x}\otimes
		\mathcal N_n(\psi_{n,x})$ and
	$\omega_n^{PE}=\sum_{x\in\mathcal X_n}p_n(x)\proj{x}\otimes
		\mathcal N_n^c(\psi_{n,x})$.
	Thus $P_n$ also represents the classical label register.

	% Paragraph 4: Construct Bob's measurement and identify its joint distribution with the input label.
	\medskip
	\noindent
	\textbf{Bob's information.}
	We first turn the decoder into a classical measurement.
	The target determines an orthonormal basis
	$\{\ket{\bar x}^{Q_n}\}_{x=1}^{K_n}$ through
	$\ket{\Phi_n}=K_n^{-1/2}\sum_{x=1}^{K_n}
		\ket{x}^{P_n}\ket{\bar x}^{Q_n}$.
	The Heisenberg dual $D_n^*:\mathcal B(Q_n)\to\mathcal B(B_n)$ is
	defined by $\Tr[\tau D_n^*(X)]=\Tr[D_n(\tau)X]$ for
	$\tau\in\mathcal T_1(B_n)$ and $X\in\mathcal B(Q_n)$.
	Thus measuring $\Lambda_x^{(n)}:=D_n^*(\proj{\bar x})$ on the
	decoder input gives the same outcome probabilities as measuring the
	basis projections on its output. Since $D_n^*$ is positive and unital,
	these effects form a POVM on $B_n$.
	Let $\mathcal M_n:B_n\to Q_n$ be its measurement channel, with
	classical output basis $\{\ket{\bar x}\}$, and put
	$\omega_n^{PQ}=(\idop_{P_n}\otimes\mathcal M_n)(\omega_n^{PB})$.
	This state is diagonal and represents random variables
	$X_n,Y_n\in[K_n]$ with joint distribution
	$p_n(x)\Tr[\Lambda_y^{(n)}\mathcal N_n(\psi_{n,x})]$ for
	$x\in\mathcal X_n$, and zero otherwise.

	% Paragraph 5: Reduce Bob's quantum spectral information to the classical reconstruction problem.
	The measurement gives a classical lower bound on Bob's
	spectral inf-information.
	Proposition~\ref{lem:spectral-tests-dpi}, applied on trace-class
	operators, gives
	\begin{align}
		\underline\chi(\shat{\mathcal E},\shat{\mathcal N})
		 & =\underline D(\shat\omega^{PB}\|
		\shat\omega^P\otimes\shat\omega^B)
		\geq\underline D(\shat\omega^{PQ}\|
		\shat\omega^P\otimes\shat\omega^Q),
		\label{eq:lower-bound-chi}          \\
		\underline D(\shat\omega^{PQ}\|
		\shat\omega^P\otimes\shat\omega^Q)
		 & =\underline I(\shat X;\shat Y).
		\label{eq:reduce-to-classical}
	\end{align}

	% Paragraph 6: Use the ideal target to bound the reconstruction error and deviation from uniformity.
	To control the reconstruction error and the input distribution,
	measure $P_n,Q_n$
	in the two bases above.  Applied to the actual state $\Omega_n$,
	this joint measurement gives the joint law of $(X_n,Y_n)$: the measurement on $P_n$
	removes the off-diagonal Schmidt terms.
	Applied to the ideal state $\Phi_n$, the same joint measurement gives the uniform law
	on the diagonal $\{(x,x):x\in[K_n]\}$.
	Trace-distance contractivity therefore gives both
	\begin{equation}
		\Pr[X_n\ne Y_n]\leq\frac{\varepsilon_n}{2},
		\qquad
		d_n:=\frac12\|p_n-u_{K_n}\|_1
		\leq\frac{\varepsilon_n}{2}.
		\label{eq:converse-classical-error-bounds}
	\end{equation}

	% Paragraph 7: Use reliable reconstruction and convergence to a uniform distribution to obtain a lower bound on Bob's information rate.
	These two vanishing errors determine the classical spectral
	inf-information.
	Propositions~\ref{lem:classical-reconstruction-spectral-information}
	and~\ref{lem:near-uniform-spectral-entropy} now imply
	\begin{align}
		\underline I(\shat X;\shat Y)
		 & =\underline H(\shat X),
		\label{eq:reduce-to-classical-entropy}   \\
		\underline H(\shat X)
		 & =\liminf_{n\to\infty}\frac1n\log K_n.
		\label{eq:classical-spectral-entropy-of-X}
	\end{align}
	Combining these equalities with \eqref{eq:lower-bound-chi}
	proves the lower bound for Bob, also when the
	liminf is $+\infty$.

	% Paragraph 8: Dilate the protocol and bound the deficit in its overlap with the pure target.
	\medskip
	\noindent
	\textbf{Eve's information.}
	We compare the dilated output with a product purification of the
	pure target.  Use the fixed Stinespring isometry
	$U_n:A_n\to B_nE_n$ defining $\mathcal N_n^c$, and choose a
	Stinespring isometry $V_n:B_n\to Q_nF_n$ of $D_n$, with $F_n$
	separable.  Define the unit vector
	$\ket{\Gamma_n}^{P_nQ_nF_nE_n}
		=(\1_{P_n}\otimes V_n\otimes\1_{E_n})
		(\1_{P_n}\otimes U_n)\ket{\Psi_n}$.
	Its $P_nQ_n$-marginal is $\Omega_n$.  Put
	$q_n=\bra{\Phi_n}\Omega_n\ket{\Phi_n}$.
	Testing $\Omega_n-\Phi_n$ with $\1-\Phi_n$ gives
	$1-q_n\leq\varepsilon_n/2$.

	% Paragraph 9: Construct a product purification of the target on the actual environment.
	We construct the comparison state on $P_nQ_nF_nE_n$.
	The needed pure-target case of Uhlmann's theorem
	\cite{Uhlmann1976} has a direct realization on the actual
	environment $F_nE_n$.  If $q_n>0$, take
	\begin{equation}
		\ket{\theta_n}^{F_nE_n}
		=\frac{(\bra{\Phi_n}^{P_nQ_n}\otimes\1_{F_nE_n})
			\ket{\Gamma_n}}{\sqrt{q_n}}.
		\label{eq:converse-environment-vector}
	\end{equation}
	This is a unit vector and
	$\langle\Phi_n\otimes\theta_n|\Gamma_n\rangle=\sqrt{q_n}$.
	If $q_n=0$, take any unit vector in $F_nE_n$; the same overlap
	identity holds.

	% Paragraph 10: Turn the purification overlap into a dimension-independent trace-norm bound.
	The overlap bounds the distance from the dilated output to
	the product purification.  In either case the pure-state trace-norm
	identity (computed on the span of the two vectors) yields
	\begin{equation}
		\eta_n:=
		\|\Gamma_n-\Phi_n\otimes\theta_n\|_1
		=2\sqrt{1-q_n}\leq\sqrt{2\varepsilon_n}.
		\label{eq:converse-pure-proxy-bound}
	\end{equation}
	Here $\Gamma_n,\Phi_n,\theta_n$ denote density operators in
	the trace norm.  The construction uses only a bounded partial
	inner product; it requires neither finite-dimensional physical
	supports nor a unitary extension on fixed environmental spaces.

	% Paragraph 11: Apply the same channel to the actual state and comparison state to obtain the relevant c-q states.
	To transfer this comparison to Eve's c-q state, let
	$\mathcal T_n:P_nQ_nF_nE_n\to P_nE_n$ dephase $P_n$
	in the Schmidt basis and discard $Q_nF_n$.
	This is a channel on trace-class operators, and
	\begin{equation}
		\mathcal T_n(\Gamma_n)=\omega_n^{PE},
		\qquad
		\mathcal T_n(\Phi_n\otimes\theta_n)
		=\tau_n^P\otimes\theta_n^E,
		\quad \tau_n^P=K_n^{-1}\1_{P_n}.
		\label{eq:converse-proxy-marginals}
	\end{equation}
	The first equality uses
	$\Tr_{Q_nF_n}[V_n X V_n^*]=\Tr_{B_n}X$,
	also with the spectator system $E_n$, so that the complementary
	channel is the fixed $\mathcal N_n^c$.

	% Paragraph 12: Replace the comparison-state marginals by the actual marginals and bound the decoupling error.
	We next compare $\omega_n^{PE}$ with the product of its own
	marginals.  Contractivity under $\mathcal T_n$ and partial trace gives
	$\|\omega_n^{PE}-\tau_n^P\otimes\theta_n^E\|_1\leq\eta_n$
	and $\|\omega_n^E-\theta_n^E\|_1\leq\eta_n$.
	Moreover, \eqref{eq:converse-classical-error-bounds} gives
	$\|\omega_n^P-\tau_n^P\|_1\leq\varepsilon_n$.
	Consequently,
	\begin{align}
		\|\omega_n^{PE}-\omega_n^P\otimes\omega_n^E\|_1
		 & \leq
		\|\omega_n^{PE}-\tau_n^P\otimes\theta_n^E\|_1
		+\|\tau_n^P-\omega_n^P\|_1
		+\|\theta_n^E-\omega_n^E\|_1 \notag \\
		 & \leq 2\eta_n+\varepsilon_n
		\leq 2\sqrt{2\varepsilon_n}+\varepsilon_n
		\longrightarrow0.
		\label{eq:converse-decoupling-bound}
	\end{align}
	The tensor-product trace-norm identities here hold for
	trace-class operators, irrespective of the rank or entropy of
	$\theta_n^E$ and $\omega_n^E$.

	% Paragraph 13: Deduce zero Eve spectral sup-information from the decoupling estimate.
	The trace-norm convergence gives the required spectral
	conclusion for Eve.
	Corollary~\ref{lem:trace-norm-to-spectral-sup-divergence}, applied
	directly to the normalized sequences
	$\shat\omega^{PE}$ and $\shat\omega^P\otimes\shat\omega^E$,
	now gives $\overline\chi(\shat{\mathcal E},\shat{\mathcal N}^c)=0$.
	Thus no continuity assertion with a separately perturbed second
	argument of the spectral divergence is needed.

	% Paragraph 14: Bound the achievable rate using only ensembles with zero Eve spectral sup-information.
	The constructed ensembles are finite and consist of orthogonal pure states.
	Since their Eve spectral sup-information is zero, the sequence belongs to
	the restricted class in~\eqref{eq:general-eg-converse-capacity}.
	Combining the two information bounds therefore gives
	\begin{align*}
		R
		 & \leq\liminf_{n\to\infty}\frac1n\log K_n     \\
		 & \leq\underline{\chi}(\shat{\cE},\shat{\cN}) \\
		 & \leq\sup_{\substack{\shat{\cE}':            \\
				\overline{\chi}(\shat{\cE}',\shat{\cN}^c)=0}}
		\underline{\chi}(\shat{\cE}',\shat{\cN}).
	\end{align*}

	% Paragraph 15: Pass from achievable rates to capacity and recover the original converse.
	The right-hand side depends only on the channel sequence.
	Taking the supremum over all achievable rates $R$ proves
	\eqref{eq:general-eg-converse-capacity}, including the case
	$Q_{\mathrm{EG}}(\shat{\cN})=+\infty$.
	Every sequence in the restricted class is admissible in Theorem~\ref{thm:general-eg-capacity}.
	Since Eve's spectral sup-information rate is zero, the objective in that theorem
	reduces to Bob's spectral inf-information rate.
	Thus the restricted upper bound also proves the converse inequality in that theorem.
\end{proof}

\begin{corollary}[Capacity formula with zero Eve spectral sup-information]
	\label{cor:zero-eve-spectral-capacity}
	For a general channel sequence $\shat{\cN}=\{\cN_n:A_n\to B_n\}_{n\in\N}$
	as in Theorem~\ref{thm:general-eg-capacity},
	\begin{equation}
		Q_{\mathrm{EG}}(\shat{\cN})
		=
		\sup_{\substack{\shat{\cE}:\\
				\overline\chi(\shat{\cE},\shat{\cN}^c)=0}}
		\underline\chi(\shat{\cE},\shat{\cN}).
		\label{eq:zero-eve-spectral-capacity}
	\end{equation}
	The supremum is over sequences of finite orthogonal pure-state ensembles on $A_n$
	with zero Eve spectral sup-information.  The equality holds in $[0,+\infty]$.
\end{corollary}

\begin{proof}
	Proposition~\ref{prop:general-eg-converse} gives the upper bound.
	For every sequence in the restricted class, Proposition~\ref{prop:general-eg-direct}
	gives $Q_{\mathrm{EG}}(\shat{\cN})\geq\underline\chi(\shat{\cE},\shat{\cN})$.
	Taking the supremum gives the reverse inequality.
	The restricted class is nonempty, since it contains singleton pure-state ensemble sequences.
\end{proof}

\begin{remark}[Classical wiretap capacity with zero spectral sup-information at Eve]
	\label{rem:zero-eve-hayashi}
	Hayashi's formula for the classical wiretap capacity~\cite[Theorem~5]{Hayashi2006Resolvability}
	takes the supremum of $\underline I(\shat U;\shat Y)-\overline I(\shat U;\shat Z)$
	over sequences of input distributions and stochastic encoders.
	Here $U_n$ is the encoder input, and $Y_n$ and $Z_n$ are Bob's and Eve's
	observations, respectively.
	As in Corollary~\ref{cor:zero-eve-spectral-capacity}, imposing
	$\overline I(\shat U;\shat Z)=0$ leaves the supremum unchanged.
	Indeed, for any code sequence achieving rate $R$, let $U_n$ be uniform
	on the message set at blocklength $n$. Hayashi~\cite[proof of Lemma~5, Eq.~(34) and the preceding inequality]{Hayashi2006Resolvability}
	shows that the induced observations satisfy
	$\underline I(\shat U;\shat Y)\geq R$ and $\overline I(\shat U;\shat Z)=0$.
\end{remark}

\subsection{Entanglement transmission and subspace transmission}
\label{subsec:separable-capacity-equivalence}

The direct construction also identifies the operational quantum transmission
capacity.  Throughout this subsection the physical spaces $A_n,B_n$ may be
separable and infinite-dimensional, whereas every logical space is
$L_n\simeq\mathbb C^{K_n}$ with $1\leq K_n<\infty$.  We use the fidelity convention introduced before
Lemma~\ref{lem:pure-private-code-coherent-lifting}.

An \emph{entanglement transmission code} consists of a CPTP encoder
$\mathrm{Enc}_n:L_n\to A_n$ and a CPTP decoder $\mathcal D_n:B_n\to L_n$.
For the effective logical channel
$\Lambda_n:=\mathcal D_n\circ\mathcal N_n\circ\mathrm{Enc}_n$, its error is
$\eta_n:=1-F_{\mathrm e}(\tau_{K_n},\Lambda_n)$, where the \emph{entanglement fidelity} for the maximally mixed input is
\begin{equation}
	F_{\mathrm e}(\tau_K,\Lambda)
	:=\langle\Phi_K|(\idop\otimes\Lambda)(\proj{\Phi_K})|\Phi_K\rangle,
	\qquad \tau_K=\1_L/K.
	\label{eq:separable-et-fidelity}
\end{equation}
Thus $F_{\mathrm e}(\tau_K,\Lambda)
	=F(\proj{\Phi_K},(\idop\otimes\Lambda)(\proj{\Phi_K}))^2$.
The reference in $\Phi_K$ is a copy of $L$ and is inaccessible to the encoder.
A number $R\geq0$ is an \emph{achievable rate for entanglement transmission} if there is a sequence
of such codes with $\liminf_{n\to\infty}n^{-1}\log K_n\geq R$ and
$\eta_n\to0$. The \emph{entanglement transmission capacity} $Q_{\mathrm{ET}}(\shat{\cN})$ is the supremum of these rates.
An \emph{isometric entanglement transmission code} has
$\mathrm{Enc}_n(X)=V_nXV_n^*$ for an isometry $V_n:L_n\to A_n$.

A \emph{subspace transmission code} consists of an isometry $V_n:L_n\to A_n$
and a CPTP decoder $\mathcal D_n:B_n\to L_n$. The range $V_nL_n$ is the \emph{code subspace}.
For $\Lambda_n:=\mathcal D_n\circ\mathcal N_n\circ\operatorname{Ad}_{V_n}$,
the error is one minus the minimum squared fidelity over pure logical inputs,
\begin{equation}
	\epsilon_{\mathrm{ST},n}
	:=1-\min_{\substack{\psi\in L_n\\\|\psi\|=1}}
	\langle\psi|\Lambda_n(\proj\psi)|\psi\rangle.
	\label{eq:separable-st-error}
\end{equation}
A number $R\geq0$ is an \emph{achievable rate for subspace transmission} if there is a sequence of
such codes with $\liminf_{n\to\infty}n^{-1}\log K_n\geq R$ and
$\epsilon_{\mathrm{ST},n}\to0$. The \emph{subspace transmission capacity}
$Q_{\mathrm{ST}}(\shat{\cN})$ is the supremum of these rates.

All three tasks admit a perfect one-dimensional code, so rate zero is always achievable.

For finite-dimensional memoryless channels, Barnum, Knill, and
Nielsen~\cite[Theorem~1 and Corollary~1 in the arXiv version]{BarnumKnillNielsen2000}
proved that the subspace transmission and entanglement transmission capacities
are equal. Devetak~\cite[Proposition~7 in the arXiv version]{Devetak2005}
showed that both equal the entanglement generation capacity.

\begin{theorem}[A common capacity formula for entanglement generation and quantum transmission]
	\label{thm:separable-quantum-capacity-equivalence}
	Under the hypotheses and conventions of Theorem~\ref{thm:general-eg-capacity},
	\begin{align}
		Q_{\mathrm{ST}}(\shat{\mathcal N})
		 & =Q_{\mathrm{ET}}(\shat{\mathcal N})
		=Q_{\mathrm{EG}}(\shat{\mathcal N})\nonumber                                        \\
		 & =\sup_{\substack{\shat{\mathcal E}\text{ finite orthogonal pure-state ensembles} \\
				\overline\chi(\shat{\mathcal E},\shat{\mathcal N}^{c})<\infty}}
		\left\{\underline\chi(\shat{\mathcal E},\shat{\mathcal N})
		-\overline\chi(\shat{\mathcal E},\shat{\mathcal N}^{c})\right\}.
		\label{eq:separable-common-quantum-capacity}
	\end{align}
	The supremum is over ensemble sequences, with a finite ensemble at each
	block, and all equalities allow the value $+\infty$.
\end{theorem}

\begin{proof}
	For an ST code of dimension $K$, the average squared pure-state fidelity of its
	effective logical channel is at least $1-\epsilon_{\mathrm{ST}}$. The average
	fidelity identity~\cite[Eq.~(3)]{Nielsen2002} therefore gives
	$1-F_{\mathrm e}(\tau_K,\Lambda)\leq(1+K^{-1})\epsilon_{\mathrm{ST}}$
	for the same encoder and decoder. Now consider any ET code with infidelity $\eta$.
	Its encoded input $(\idop_P\otimes\mathrm{Enc})(\proj{\Phi_K})$ is a density
	operator on $P\otimes A$ and admits a finite or countable spectral decomposition.
	The overlap of the decoded output with $\Phi_K$ is affine in the input, so some
	pure component gives overlap at least $1-\eta$ with the same decoder.
	The Fuchs--van de Graaf inequality gives an EG code of dimension $K$ with
	trace-norm error at most $2\sqrt{\eta}$. Hence
	$Q_{\mathrm{ST}}\leq Q_{\mathrm{ET}}\leq Q_{\mathrm{EG}}$.

	Conversely, fix a finite rate $0<R<Q_{\mathrm{EG}}$.
	By Theorem~\ref{thm:general-eg-capacity}, we can choose an admissible ensemble sequence
	whose Bob--Eve difference exceeds $R$.
	For this sequence, use the generation codes constructed at rate $R$ in the proof of
	Proposition~\ref{prop:general-eg-direct}. Denote their Schmidt ranks $K'_n$ by $K_n$,
	so that $n^{-1}\log K_n\to R$.
	Lemma~\ref{lem:pure-private-code-coherent-lifting} gives orthonormal
	codewords $\{\varphi_{n,k}\}_{k=1}^{K_n}$. As in Devetak~\cite[Appendix~D]{Devetak2005},
	the isometry $V_n\ket{k}=\ket{\varphi_{n,k}}$ identifies the generation input
	with $(\1_{P_n}\otimes V_n)\ket{\Phi_{K_n}}$.
	For the corresponding target $\Phi_{K_n}^{P_nQ_n}$,
	\eqref{eq:coherent-lifting-final-bound} gives
	\[
		\Delta_n:=\|\Omega_n^{P_nQ_n}-\Phi_{K_n}^{P_nQ_n}\|_1\longrightarrow0.
	\]
	Testing the decoded output against this target shows that the same decoder
	gives an ET code with infidelity $\eta_n\leq\Delta_n/2$.
	Apply the compression estimate of Kretschmann and Werner~\cite[Proposition~4.5]{KretschmannWerner2004}
	to the finite-dimensional channel $\Lambda_n=\mathcal D_n\circ\mathcal N_n\circ
	\operatorname{Ad}_{V_n}$ with input $\tau_{K_n}$.
	For $K_n\geq2$, the estimate gives an orthogonal projection $P_n$ on $L_n$
	of rank $d_n=\lfloor K_n/2\rfloor$. The output compression channel
	$\mathcal C_n:L_n\to\operatorname{ran}P_n$ is given by
	\[
		\mathcal C_n(X)=P_nXP_n+\Tr[(\1-P_n)X]\,\frac{P_n}{d_n}.
	\]
	The second term restores the trace lost under projection.
	With encoder $V_n|_{\operatorname{ran}P_n}$ and decoder $\mathcal C_n\circ\mathcal D_n$,
	the resulting ST code has worst-case error at most
	$\eta_n/(1-d_n/K_n)\leq2\eta_n$, since $\|\tau_{K_n}\|_\infty=1/K_n$.
	Since $R>0$, we have $K_n\geq2$ for all sufficiently large $n$ and
	$n^{-1}\log d_n\to R$. One-dimensional codes cover any finite
	prefix and achieve rate zero. Thus $Q_{\mathrm{ST}}\geq Q_{\mathrm{EG}}$,
	including when $Q_{\mathrm{EG}}=+\infty$, and Theorem~\ref{thm:general-eg-capacity}
	gives the stated formula.
\end{proof}

By Theorem~\ref{thm:separable-quantum-capacity-equivalence}, we
henceforth denote the common entanglement-generation,
entanglement-transmission, and subspace-transmission capacity by
$Q(\shat{\cN})$.  For a fixed channel $\cN$, we write
$Q(\cN):=Q(\{\cN^{\otimes n}\}_{n\geq1})$.

\subsection{Other general formulas for quantum capacity}\label{subsec:other-general-capacity-formulas}

We compare the difference between Bob's spectral inf-information rate and
Eve's spectral sup-information rate in Theorem~\ref{thm:general-eg-capacity}
with the spectral inf-coherent information of Buscemi and Datta~\cite{BuscemiDatta2010}.
We consider both the optimized values and the spectral quantities at fixed inputs.

Buscemi and Datta use base-two logarithms. We express their formula
using natural logarithms.

The two capacity formulas are motivated by different
representations of ordinary coherent information.
To see this, fix a finite-dimensional channel $\cN$ with Stinespring
isometry $U:A\to B\otimes E$, and a finite orthogonal pure-state ensemble
$\cE=\{(p_x,\proj{\varphi_x})\}_x$ with average input
$\rho^A=\sum_x p_x\proj{\varphi_x}$.
Let $\psi^{RA}$ purify $\rho^A$ and put
$\omega^{RBE}=(\idop_R\otimes\Ad_U)(\psi^{RA})$.
Write $\chi(\cE,\cN)$ for the ordinary Holevo information and
$S(\tau)=-\Tr\tau\log\tau$.
The Holevo-information identity below is proved in
Proposition~\ref{prop:iid-holevo-evaluation}.
Together with $S(\omega^{RB})=S(\omega^E)$, which follows from the
purity of $\omega^{RBE}$, it gives
\begin{equation}\label{eq:bd-ordinary-coherent-representations}
	\begin{aligned}
		I_{\mathrm c}(\rho,\cN)
		 & :=S(\omega^B)-S(\omega^E)
		=\chi(\cE,\cN)-\chi(\cE,\cN^c)          \\
		 & =D(\omega^{RB}\|\1_R\otimes\omega^B)
		=\inf_{\sigma^B\in\mathcal S(B)}
		D(\omega^{RB}\|\1_R\otimes\sigma^B).
	\end{aligned}
\end{equation}
Here $D(\tau\|\eta)=\Tr\tau(\log\tau-\log\eta)$ uses the same
support convention as quantum relative entropy but permits a
nonnormalized positive second argument.
The last equality follows from
$D(\omega^{RB}\|\1_R\otimes\sigma^B)
	=I_{\mathrm c}(\rho,\cN)+D(\omega^B\|\sigma^B)$ and nonnegativity
of the last term.

Thus the formula of the present manuscript replaces the two Holevo
informations by spectral inf-information and spectral sup-information, respectively,
whereas the Buscemi--Datta formula~\cite{BuscemiDatta2010}
replaces the relative-entropy
representation by an optimized spectral inf-divergence.

\subsubsection*{The Buscemi--Datta formula}
Buscemi and Datta~\cite[Theorem~3 and Eq.~(52)]{BuscemiDatta2010}
characterize the quantum capacity of channels with arbitrarily correlated
noise by an optimized spectral inf-coherent information.
To compare their formula with ours, assume that $A_n=A^{\otimes n}$ and
$B_n=B^{\otimes n}$ for fixed finite-dimensional spaces $A$ and $B$.
The channels $\cN_n$ need not be tensor powers.

For each nonzero subspace $S_n\subseteq A_n$, put $K_n=\dim S_n$ and let
$V_n:\C^{K_n}\to A_n$ be an isometry onto $S_n$.
Writing $R_n=\C^{K_n}$, define
$\psi_{S_n}^{R_nA_n}:=(\idop_{R_n}\otimes\Ad_{V_n})(\Phi_{K_n})$
and $\omega_{S_n}^{R_nB_n}:=(\idop_{R_n}\otimes\cN_n)(\psi_{S_n}^{R_nA_n})$,
where $\Phi_{K_n}$ is the maximally entangled state.
Thus the input marginal is the normalized projection $\Pi_{S_n}/K_n$.
In the present notation their \emph{spectral inf-coherent information} is
\begin{equation}\label{eq:bd-spectral-coherent-information}
	\underline I_{\mathrm c}^{\mathrm{BD}}(\shat\omega^{RB})
	:=\inf_{\shat\sigma^{B}}
	\underline D\bigl(\shat\omega^{RB}\|
	\shat\1^{R}\otimes\shat\sigma^{B}\bigr),
	\qquad \sigma_n^B\in\mathcal S(B_n).
\end{equation}
Here $\shat\1^R=\{\1_{R_n}\}_n$, and the infimum is over entire
sequences of normalized states, with no product or consistency condition.
The second argument of $\underline D$ is positive but not normalized.
The rate can now be negative.

In the notation of Buscemi and Datta~\cite[Definition~4 and Eq.~(19)]{BuscemiDatta2010},
$Q_{\min}(\cN_n;\epsilon)$ is the largest
$\log K_n$ among subspace transmission codes with $\epsilon_{\mathrm{ST},n}\leq\epsilon$.
By~\cite[Sect.~VIII, pp.~1456--1457, Eq.~(36)]{BuscemiDatta2010}, their
asymptotic quantum capacity is
\[
	Q^\infty(\shat{\cN})
	=\lim_{\epsilon\downarrow0}\liminf_{n\to\infty}
	\frac{1}{n}Q_{\min}(\cN_n;\epsilon).
\]
Every code sequence with $\epsilon_{\mathrm{ST},n}\to0$ eventually meets
each fixed error tolerance $\epsilon>0$, so $Q_{\mathrm{ST}}(\shat{\cN})\leq Q^\infty(\shat{\cN})$.
Conversely, fix $0<R<Q^\infty(\shat{\cN})$.
Since $Q_{\min}(\cN_n;\epsilon)$ is nondecreasing in $\epsilon$,
$\liminf_{n\to\infty}n^{-1}Q_{\min}(\cN_n;1/k)>R$ for each integer $k\geq2$.
We can therefore choose strictly increasing integers $N_k$ such that
$n^{-1}Q_{\min}(\cN_n;1/k)>R$ for all $n\geq N_k$.
For $N_k\leq n<N_{k+1}$, choose a code
of rate at least $R$ and error at most $1/k$.
This diagonal choice gives a sequence with vanishing error, so
$Q_{\mathrm{ST}}(\shat{\cN})=Q^\infty(\shat{\cN})$.

Theorem~3 of Buscemi and Datta~\cite{BuscemiDatta2010}, together with
Theorem~\ref{thm:separable-quantum-capacity-equivalence}, gives
\begin{equation}\label{eq:bd-optimized-equality}
	\begin{aligned}
		\sup_{\substack{\shat\cE:     \\
				\overline\chi(\shat\cE,\shat\cN^c)<\infty}}
		\bigl\{\underline\chi(\shat\cE,\shat\cN)
		-\overline\chi(\shat\cE,\shat\cN^c)\bigr\}
		 & =Q_{\mathrm{EG}}(\shat\cN)
		=Q_{\mathrm{ET}}(\shat\cN)
		=Q_{\mathrm{ST}}(\shat\cN)    \\
		 & =\sup_{\shat S}
		\underline I_{\mathrm c}^{\mathrm{BD}}
		(\shat\omega_{\shat S}^{RB}).
	\end{aligned}
\end{equation}
The ensemble supremum has exactly the meaning in
Theorem~\ref{thm:general-eg-capacity}, whereas the last supremum runs over
nonzero subspace sequences.  In particular, the two optimizations have
different variables: general probabilities on finite orthogonal pure-state
families on the left, and normalized subspace projections on the right.
Equation~\eqref{eq:bd-optimized-equality} identifies their optimized values
through the operational capacity, rather than through an identity at each
input.

\subsubsection*{Comparison with the actual output marginal}
For a fixed bipartite state sequence, choosing $\sigma_n^B=\omega_n^B$
in~\eqref{eq:bd-spectral-coherent-information} gives
\begin{equation}\label{eq:bd-marginal-bound}
	\underline I_{\mathrm c}^{\mathrm{BD}}(\shat\omega^{RB})
	\leq \underline J_{\mathrm c}(\shat\omega^{RB})
	:=\underline D\bigl(\shat\omega^{RB}\|
	\shat\1^R\otimes\shat\omega^B\bigr).
\end{equation}

In Example~\ref{ex:bd-fixed-input-separation}, the Bob--Eve difference for a
fixed sequence of uniform basis ensembles is strictly smaller than both
$\underline I_{\mathrm c}^{\mathrm{BD}}$ and $\underline J_{\mathrm c}$
for the corresponding normalized subspace inputs.

For a finite-dimensional memoryless channel $\cN$, let $\cE$ be a finite
orthogonal pure-state ensemble with arbitrary probabilities and average
state $\rho$. Let $\psi^{RA}$ be a purification of $\rho$ with $R$
finite-dimensional and set
$\omega^{RB}=(\idop_R\otimes\cN)(\psi^{RA})$.
Proposition~\ref{prop:bd-iid-coherent-equality} shows that the three quantities
all equal $I_{\mathrm c}(\rho,\cN)$ for the i.i.d.\ sequences
$\cN^{\otimes n}$, $\cE^{\otimes n}$, and $(\omega^{RB})^{\otimes n}$.
Remark~\ref{rem:bd-dimension-bounds} gives dimension bounds for arbitrary
subspace input sequences.

% !TeX root = ../main.tex
\section{Examples}\label{sec:examples}

We first derive the regularized coherent-information formula for
finite-dimensional memoryless channels by evaluating the
information-spectrum quantities.
We next evaluate the optimized information-spectrum expression for
finite mixtures of memoryless channels and derive their regularized
capacity formula.
Finally, we evaluate the information spectra and derive the capacity
formula for pure finite-memory channels.

\subsection{Memoryless channels}\label{sec:iid-example}

Throughout this subsection, $A$ and $B$ are finite-dimensional,
$\cN:A\to B$ is a fixed channel, and
$\shat\cN=\{\cN^{\otimes n}\}_{n\geq1}$.
Choose a finite-dimensional Stinespring environment $E$ and an isometry
$U:A\to B\otimes E$, so that the complement at blocklength $n$ is
$(\cN^c)^{\otimes n}$.

The target is the regularized capacity formula
\cite[Theorem~5 and Proposition~7]{Devetak2005}.
\begin{proposition}[Quantum capacity of finite-dimensional memoryless channels]
	\label{prop:iid-regularized-capacity}
	Let $\cN:A\to B$ be a finite-dimensional channel and
	$\shat\cN=\{\cN^{\otimes n}\}_{n\geq1}$. Then
	\begin{equation}
		\label{eq:iid-regularized-capacity}
		Q(\cN)
		=\lim_{k\to\infty}\frac1k
		\max_{\rho\in\mathcal S(A^{\otimes k})}
		I_{\mathrm c}(\rho,\cN^{\otimes k}).
	\end{equation}
\end{proposition}

The case $k=1$ gives a lower bound; a single-letter capacity formula
requires a separate additivity argument.

We derive the regularized coherent-information formula by evaluating
the general information-spectrum capacity formula.
For the lower bound, we repeat a fixed block ensemble independently
and evaluate its spectral rates using the i.i.d.\ limit of the spectral
divergence rates;
the inputs may be entangled within each block.
For the upper bound, we compare Bob's and Eve's spectral rates with
ordinary Holevo informations for arbitrary admissible ensemble
sequences.  At each blocklength, the difference between the two ordinary
Holevo informations equals the coherent information of the average input.
Finally, superadditivity identifies the supremum
over blocklengths with a limit.

We apply the i.i.d.\ limit of the spectral divergence rates established in
Proposition~\ref{lem:iid-spectral-tests}
(Appendix~\ref{sec:appendix-information-spectrum}) to ensembles repeated
in fixed blocks.

\begin{proposition}[Spectral evaluation of repeated block ensembles]
	\label{prop:iid-block-holevo-evaluation}
	\label{prop:iid-holevo-evaluation}
	Fix $k\geq1$ and $\rho_k\in\mathcal S(A^{\otimes k})$.
	Let $\cE^{(k)}=\{(p_x,\proj{\varphi_x})\}_x$ be the ensemble
	obtained from a spectral decomposition of $\rho_k$.
	The vectors $\varphi_x$ may be entangled across the $k$ uses.
	For $n=mk+r$, $0\leq r<k$, repeat this ensemble $m$ times and append
	the singleton pure-state ensemble $\{(1,\phi^{\otimes r})\}$, with
	a fixed pure state $\phi$ on $A$.
	Denote this full sequence of finite orthogonal ensembles by
	$\shat\cE^{[k]}$; its average input is
	$\rho_k^{\otimes m}\otimes\phi^{\otimes r}$.
	The empty tensor product handles $r=0$ and the finitely many $n<k$.

	Then
	\begin{align}
		\underline\chi(\shat\cE^{[k]},\shat\cN)
		 & =\frac1k\chi(\cE^{(k)},\cN^{\otimes k}),\label{eq:iid-block-bob}     \\
		\overline\chi(\shat\cE^{[k]},\shat\cN^c)
		 & =\frac1k\chi(\cE^{(k)},(\cN^c)^{\otimes k}),\label{eq:iid-block-eve} \\
		\underline\chi(\shat\cE^{[k]},\shat\cN)
		-\overline\chi(\shat\cE^{[k]},\shat\cN^c)
		 & =\frac1k I_{\mathrm c}(\rho_k,\cN^{\otimes k}).
		\label{eq:iid-block-coherent}
	\end{align}
	In particular, Eve's spectral sup-information is finite.
	For $k=1$, these identities give the fixed i.i.d.\ input rates
	$\underline\chi=\chi(\cE,\cN)$ and
	$\overline\chi=\chi(\cE,\cN^c)$.
\end{proposition}

\begin{proof}
	For each $Y\in\{B,E\}$, let
	$\tau_{k,Y}=\omega_{(k)}^{XY}$ and
	$\sigma_{k,Y}=\omega_{(k)}^X\otimes\omega_{(k)}^Y$
	be the two states on $XY$ induced by $\cE^{(k)}$ and $U^{\otimes k}$.
	Writing $\rho_{k,x}^Y$ for the conditional output and
	$\bar\rho_k^Y=\sum_xp_x\rho_{k,x}^Y$, we have
	\[
		D(\tau_{k,Y}\|\sigma_{k,Y})
		=S(\bar\rho_k^Y)-\sum_xp_xS(\rho_{k,x}^Y)
		=\chi(\cE^{(k)},\cN_Y^{\otimes k}),
	\]
	where $\cN_B=\cN$ and $\cN_E=\cN^c$.
	Support inclusion follows from
	$\bar\rho_k^Y\geq p_x\rho_{k,x}^Y$ for every positive-weight label.

	Up to a permutation of tensor factors, repetition gives the pair
	$(\tau_{k,Y})^{\otimes m},(\sigma_{k,Y})^{\otimes m}$.
	The appended state contributes the same normalized factor $\eta_r^Y$
	to both arguments of the spectral test.  Since
	$(H\otimes\eta)_+=H_+\otimes\eta$ for self-adjoint $H$ and
	positive $\eta$, the relevant positive-part trace is exactly
	\begin{equation}
		\label{eq:iid-block-positive-part}
		\Tr\bigl((\tau_{k,Y})^{\otimes m}
		-e^{na}(\sigma_{k,Y})^{\otimes m}\bigr)_+.
	\end{equation}
	This identity also holds when the appended output is not faithful.

	For fixed $k$, $na/m\to ka$ as $n\to\infty$.
	If $ka<D(\tau_{k,Y}\|\sigma_{k,Y})$, choose a fixed $b$ such that
	$ka<b<D(\tau_{k,Y}\|\sigma_{k,Y})$.  Eventually $na/m<b$, and monotonicity of the
	positive-part trace in its scalar threshold bounds
	\eqref{eq:iid-block-positive-part} from below by
	$\Tr((\tau_{k,Y})^{\otimes m}-e^{mb}(\sigma_{k,Y})^{\otimes m})_+$,
	which tends to one by Proposition~\ref{lem:iid-spectral-tests}.
	If $ka>D(\tau_{k,Y}\|\sigma_{k,Y})$, choose a fixed $b$ such that
	$D(\tau_{k,Y}\|\sigma_{k,Y})<b<ka$; the same reasoning gives an upper bound tending to zero.
	Proposition~\ref{lem:equivalent-spectral-tests} transfers these conclusions
	to the divergence rates defined with spectral projections.
	This proves \eqref{eq:iid-block-bob} and \eqref{eq:iid-block-eve},
	with rates normalized per original channel use.

	Each $U^{\otimes k}\ket{\varphi_x}$ is pure, so
	$S(\rho_{k,x}^B)=S(\rho_{k,x}^E)$.
	Subtracting the two Holevo informations therefore gives
	$I_{\mathrm c}(\rho_k,\cN^{\otimes k})$, proving
	\eqref{eq:iid-block-coherent}.
\end{proof}

For the upper bound, we use the general comparisons with ordinary
relative entropy and Holevo information established in
Appendix~\ref{sec:appendix-information-spectrum}.

\begin{proof}[Proof of Proposition~\ref{prop:iid-regularized-capacity}]
	Put $C_k:=\max_{\rho\in\mathcal S(A^{\otimes k})}
		I_{\mathrm c}(\rho,\cN^{\otimes k})$.
	The maximum exists by finite-dimensional continuity and compactness.
	Product inputs give $C_{k+\ell}\geq C_k+C_\ell$, while
	$0\leq C_k\leq k\log\dim A$ by pure inputs and the entropy bound
	$I_{\mathrm c}(\rho_k,\cN^{\otimes k})\leq S(\rho_k)$.
	Hence Fekete's lemma gives
	$\lim_{k\to\infty}C_k/k=\sup_{k\geq1}C_k/k<\infty$.

	Proposition~\ref{prop:iid-block-holevo-evaluation} and
	Theorem~\ref{thm:general-eg-capacity} give the lower bound for each
	fixed $k$, and then for their supremum.

	For the upper bound, fix any sequence $\shat\cE$ of finite
	orthogonal pure-state ensembles admitted by
	Theorem~\ref{thm:general-eg-capacity}, in particular with finite Eve
	spectral sup-information.
	Let $\rho_n$ be the average input of $\cE_n$ and write
	$\chi_{B,n}=\chi(\cE_n,\cN^{\otimes n})$ and
	$\chi_{E,n}=\chi(\cE_n,(\cN^c)^{\otimes n})$.
	Input orthogonality gives
	$|\mathcal X_n|\leq(\dim A)^n$; no orthogonality of the outputs
	is required.  Proposition~\ref{lem:iid-inf-relative-entropy-bound}
	applied to Bob's cq state and its product of marginals, and
	Proposition~\ref{lem:iid-cq-sup-relative-entropy-bound} applied to Eve,
	give
	\[
		\underline\chi(\shat\cE,\shat\cN)
		\leq\liminf_n\frac{\chi_{B,n}}n,\qquad
		\limsup_n\frac{\chi_{E,n}}n
		\leq\overline\chi(\shat\cE,\shat\cN^c).
	\]
	Both normalized ordinary Holevo informations lie in
	$[0,\log\dim A]$.  Thus all subtractions below are well defined,
	and the conditional-output entropy cancellation for pure inputs yields
	\begin{align*}
		 & \underline\chi(\shat\cE,\shat\cN)
		-\overline\chi(\shat\cE,\shat\cN^c)                             \\
		 & \quad\leq\liminf_n\frac{\chi_{B,n}}n
		-\limsup_n\frac{\chi_{E,n}}n                                    \\
		 & \quad\leq\liminf_n\frac{\chi_{B,n}-\chi_{E,n}}n              \\
		 & \quad=\liminf_n\frac1n I_{\mathrm c}(\rho_n,\cN^{\otimes n})
		\leq\lim_{n\to\infty}\frac{C_n}{n}.
	\end{align*}
	Taking the supremum over the ensemble sequences in
	Theorem~\ref{thm:general-eg-capacity} proves the upper bound in
	\eqref{eq:iid-regularized-capacity}.

\end{proof}

\subsection{Finite mixtures of memoryless quantum channels}
\label{subsec:finite-mixture-example}

Let $\mathcal N_1,\ldots,\mathcal N_r:A\to B$ be channels on common
finite-dimensional systems. Fix $\lambda_i>0$ with
$\sum_i\lambda_i=1$, independently of $n$. The corresponding
\emph{finite mixture of memoryless channels} is the sequence
$\shat{\mathcal M}:=\{\mathcal M_n\}_{n\geq1}$ with block channels
\begin{equation}\label{eq:finite-mixture-channel}
	\mathcal M_n:=\sum_{i=1}^r\lambda_i\mathcal N_i^{\otimes n}.
\end{equation}
For each fixed blocklength $n$, a branch $i$ is chosen with probability
$\lambda_i$, independently of the input, and the channel
$\mathcal N_i^{\otimes n}$ is applied to the entire input block.
The chosen branch is unknown to both sender and receiver.
Bob receives no branch flag.
Choosing the branch independently at each channel use gives
$(\sum_i\lambda_i\mathcal N_i)^{\otimes n}$, which generally differs from $\mathcal M_n$.
For this averaged-channel model, see
\cite{DattaDorlas2007,BjelakovicBocheNotzel2008}.

We construct a Stinespring isometry for $\mathcal M_n$ to obtain an
explicit expression for its complementary channel.
For each $i$, choose a finite-dimensional Stinespring environment $E_i$
and an isometry $V_i:A\to B\otimes E_i$ for $\mathcal N_i$.
Set $E_n^{\mathrm{mix}}:=\bigoplus_{i=1}^r E_i^{\otimes n}$ and use the
canonical identification
$\bigoplus_i(B^{\otimes n}\otimes E_i^{\otimes n})
	\simeq B^{\otimes n}\otimes E_n^{\mathrm{mix}}$ to define
\begin{equation}\label{eq:finite-mixture-isometry}
	W_n:A^{\otimes n}\longrightarrow B^{\otimes n}\otimes E_n^{\mathrm{mix}},
	\qquad
	W_n\ket{\psi}:=\bigoplus_i\sqrt{\lambda_i}\,
	V_i^{\otimes n}\ket{\psi},
\end{equation}
with tensor factors reordered to group Bob's and the environment's systems.
Orthogonality of the branch summands gives
$W_n^*W_n=\sum_i\lambda_i(V_i^{\otimes n})^*V_i^{\otimes n}=\1$.
Moreover, tracing out $E_n^{\mathrm{mix}}$ removes the off-diagonal branch blocks, so
\[
	\Tr_{E_n^{\mathrm{mix}}}W_n\rho W_n^*
	=\sum_i\lambda_i\mathcal N_i^{\otimes n}(\rho)
	=\mathcal M_n(\rho).
\]
Thus $W_n$ is a Stinespring isometry for $\mathcal M_n$.
We therefore choose its complementary channel to be
$\mathcal M_n^c(\rho):=\Tr_{B^{\otimes n}}W_n\rho W_n^*$.
In this notation, the $ij$ block of the full complementary output is
\begin{equation}\label{eq:finite-mixture-full-complement}
	[\mathcal M_n^c(\rho)]_{ij}
	=\sqrt{\lambda_i\lambda_j}\,
	\Tr_{B^{\otimes n}}
	\bigl[V_i^{\otimes n}\rho(V_j^{\otimes n})^*\bigr].
\end{equation}
We use this full complement to evaluate Eve's spectral information.

\begin{proposition}[Quantum capacity of finite mixtures of memoryless channels]
	\label{cor:finite-mixture-capacity}
	For the channel sequence \eqref{eq:finite-mixture-channel},
	\begin{equation}\label{eq:finite-mixture-capacity}
		Q(\shat{\mathcal M})
		=\lim_{k\to\infty}\frac1k
		\max_{\rho\in\mathcal S(A^{\otimes k})}
		\min_i \Ic(\rho,\mathcal N_i^{\otimes k}).
	\end{equation}
\end{proposition}

This recovers the capacity formula of Bjelakovi\'{c}, Boche, and
N\"{o}tzel~\cite[Corollary~IV.7]{BjelakovicBocheNotzel2008}.

We derive \eqref{eq:finite-mixture-capacity} by evaluating the optimized
difference of spectral information rates in Theorem~\ref{thm:general-eg-capacity}.
For each fixed input ensemble sequence,
Proposition~\ref{prop:finite-mixture-fixed-ensemble} shows that Bob's
spectral inf-information is the minimum of the corresponding branch
rates, whereas Eve's spectral sup-information is the maximum.
These extrema need not be attained on a common branch.
Consequently, repeating a fixed block ensemble as in
Section~\ref{sec:iid-example} need not attain the minimum branch
coherent information per channel use.

To overcome this difficulty, we construct a single ensemble sequence
for which Eve's spectral sup-information vanishes on every branch.
For a block input state with positive coherent information on every branch,
Proposition~\ref{prop:finite-mixture-spectra} uses the finite-block
estimates of Lemma~\ref{lem:mixture-haar-basis} to construct such a
sequence from a type subspace.
Bob's spectral inf-information on each branch is at least the
corresponding coherent information per channel use.
Proposition~\ref{prop:finite-mixture-optimized-spectra} optimizes
this lower bound and proves a matching upper bound by comparing
the spectral rates with the branch Holevo informations for
arbitrary admissible ensemble sequences.

\begin{proposition}[Spectral information rates of finite mixtures]
	\label{prop:finite-mixture-fixed-ensemble}
	Let $\shat\cE$ be any sequence of input ensembles.
	For each $i$, write $\shat\cN_i:=\{\cN_i^{\otimes n}\}_{n\geq1}$
	and $\shat\cN_i^c:=\{(\cN_i^c)^{\otimes n}\}_{n\geq1}$, and put
	\[
		\underline\chi_{B,i}:=\underline\chi(\shat\cE,\shat\cN_i),
		\qquad
		\overline\chi_{E,i}:=\overline\chi(\shat\cE,\shat\cN_i^c).
	\]
	Then the mixture \eqref{eq:finite-mixture-channel} satisfies
	\begin{equation}\label{eq:finite-mixture-fixed-ensemble}
		\underline\chi(\shat\cE,\shat{\mathcal M})=\min_i\underline\chi_{B,i},
		\qquad
		\overline\chi(\shat\cE,\shat{\mathcal M}^c)=\max_i\overline\chi_{E,i}.
	\end{equation}
\end{proposition}

\begin{proof}
	Bob's cq state is the mixture of the branch cq states with weights
	$\lambda_i$. Since all branches have the same input-label marginal
	$\omega_n^X$, the first identity follows from
	Lemma~\ref{lem:finite-mixture-spectral-information}.

	For Eve, the off-diagonal blocks in
	\eqref{eq:finite-mixture-full-complement} may be nonzero.
	We first show that pinching in the branch summands preserves Eve's
	spectral sup-information rate. Let $R_n:=\omega_n^{XE}$ be the cq
	state for $\mathcal M_n^c$ and put $S_n:=\omega_n^X\otimes\omega_n^E$.
	Let $P_j$ be the projection onto $E_j^{\otimes n}$ and
	define an unitary $U_n:=\sum_{j=1}^r\zeta^jP_j$, where $\zeta=e^{2\pi\mathrm{i}/r}$.
	Since $r^{-1}\sum_{\ell=0}^{r-1}\zeta^{\ell(i-j)}=\delta_{ij}$,
	we obtain the standard representation of pinching as a unitary
	average~\cite[Eq.~(2.59)]{Tomamichel2016FiniteResources}:
	\[
		\cP_n(T):=\sum_{j=1}^r P_jTP_j
		=\frac1r\sum_{\ell=0}^{r-1}U_n^\ell T U_n^{-\ell}.
	\]
	For $0\leq\ell<r$, define
	\begin{align*}
		R_n^{(\ell)}
		&:=(\1_{X_n}\otimes U_n^\ell)R_n(\1_{X_n}\otimes U_n^{-\ell}),\\
		S_n^{(\ell)}
		&:=(\1_{X_n}\otimes U_n^\ell)S_n(\1_{X_n}\otimes U_n^{-\ell})
		=\omega_n^X\otimes U_n^\ell\omega_n^E U_n^{-\ell}.
	\end{align*}
	Their uniform averages are the pinched states
	\[
		\widetilde R_n:=\frac1r\sum_{\ell=0}^{r-1}R_n^{(\ell)}
		=(\idop_{X_n}\otimes\cP_n)(R_n),
		\qquad
		\widetilde S_n:=\frac1r\sum_{\ell=0}^{r-1}S_n^{(\ell)}
		=(\idop_{X_n}\otimes\cP_n)(S_n).
	\]
	Each $R_n^{(\ell)}$ has marginal $\omega_n^X$, and $S_n^{(\ell)}$
	is the product of its marginals.
	Lemma~\ref{lem:finite-mixture-spectral-information} and unitary
	invariance give
	\[
		\overline D(\shat{\widetilde R}\|\shat{\widetilde S})
		=\max_{0\leq\ell<r}
		\overline D(\shat R^{(\ell)}\|\shat S^{(\ell)})
		=\overline D(\shat R\|\shat S).
	\]

	Let $R_{i,n}$ be Eve's cq state on branch $i$ and $S_{i,n}$ the
	product of its marginals. Pinching retains exactly the diagonal
	blocks of $R_n$ with respect to the branch decomposition. Thus
	\[
		\widetilde R_n
		=\sum_{i=1}^r(\1_{X_n}\otimes P_i)R_n(\1_{X_n}\otimes P_i)
		=\bigoplus_{i=1}^r[R_n]_{ii}.
	\]
	By \eqref{eq:finite-mixture-full-complement},
	$[\mathcal M_n^c(\rho)]_{ii}=\lambda_i(\cN_i^c)^{\otimes n}(\rho)$.
	Applying this identity to each member of
	$\cE_n=\{(p_n(x),\rho_{n,x})\}_x$ gives
	\[
		[R_n]_{ii}
		=\sum_x p_n(x)\proj{x}\otimes[\mathcal M_n^c(\rho_{n,x})]_{ii}
		=\lambda_i R_{i,n}.
	\]
	Since $\widetilde S_n=\omega_n^X\otimes\Tr_{X_n}\widetilde R_n$, we obtain
	\[
		\widetilde R_n=\bigoplus_{i=1}^r\lambda_i R_{i,n},
		\qquad
		\widetilde S_n=\bigoplus_{i=1}^r\lambda_i S_{i,n}.
	\]
	Hence for every $a\in\mathbb R$,
	\[
		\Tr(\widetilde R_n-e^{na}\widetilde S_n)_+
		=\sum_{i=1}^r\lambda_i\Tr(R_{i,n}-e^{na}S_{i,n})_+.
	\]
	Since the weights are fixed and strictly positive, the left-hand
	side tends to zero exactly when every branch term does.
	Proposition~\ref{lem:equivalent-spectral-tests} therefore gives
	$\overline D(\shat R\|\shat S)=\max_i\overline\chi_{E,i}$.
\end{proof}

Combining Proposition~\ref{prop:finite-mixture-fixed-ensemble} with the
argument of Section~\ref{sec:iid-example} does not immediately yield
the lower bound in the capacity formula~\eqref{eq:finite-mixture-capacity}.
Fix $k\geq1$ and $\rho\in\mathcal S(A^{\otimes k})$, and let
$\cE^{(k)}$ be the ensemble obtained from a spectral decomposition of $\rho$.
Repeating this ensemble need not attain the minimum branch coherent
information per channel use. To see this, write
$\chi_{B,i,k}:=\chi(\cE^{(k)},\mathcal N_i^{\otimes k})$ and
$\chi_{E,i,k}:=\chi(\cE^{(k)},(\mathcal N_i^c)^{\otimes k})$.
For the repeated ensemble sequence $\shat\cE^{[k]}$, we obtain
\[
  \begin{aligned}
    &\underline\chi(\shat\cE^{[k]},\shat{\mathcal M})
      -\overline\chi(\shat\cE^{[k]},\shat{\mathcal M}^c)\\
    &\quad =\min_i\underline\chi_{B,i}-\max_i\overline\chi_{E,i}
      &&\text{(Proposition~\ref{prop:finite-mixture-fixed-ensemble})}\\
    &\quad =\frac1k\bigl(\min_i\chi_{B,i,k}-\max_i\chi_{E,i,k}\bigr)
      &&\text{(Proposition~\ref{prop:iid-block-holevo-evaluation} on each branch)}\\
    &\quad \leq\frac1k\min_i(\chi_{B,i,k}-\chi_{E,i,k})\\
    &\quad =\frac1k\min_i\Ic(\rho,\mathcal N_i^{\otimes k}).
  \end{aligned}
\]
The inequality is strict if no branch simultaneously minimizes $\chi_{B,i,k}$
and maximizes $\chi_{E,i,k}$.

We therefore construct a single ensemble sequence that gives Bob the
desired rate and Eve zero spectral sup-information on every branch.
The following lemma applies to arbitrary finite-dimensional isometries
and requires no memoryless or mixture structure.
It bounds Bob's error probabilities for any orthonormal basis of the
input subspace. This leaves us free to choose a basis
by Haar averaging to make Eve's leakage small on all branches.
In their one-shot decoupling argument,
Hayden et al.~\cite[proof of Theorem~II]{HaydenHorodeckiWinterYard2008}
use Haar second moments to bound correlations between a quantum reference
and the environment. We use the same technique to bound correlations
between the classical label of a basis vector and Eve's output.

\begin{lemma}[Finite-block bounds on Bob's tests and Eve's leakage]
\label{lem:mixture-haar-basis}
Let $V:G\to B\otimes E$ be an isometry between finite-dimensional systems,
let $L=\dim G\geq1$, and put $\pi_G=\1_G/L$.
For projections $P$ on $B$ and $F$ on $E$, set
$C=(P\otimes F)V$ and $d=\operatorname{rank}F$.
Let $\Omega^{BE}=C\pi_G C^*$ be the subnormalized average output
after projection, with marginals $\Omega^B=\Tr_E\Omega^{BE}$ and
$\Omega^E=\Tr_B\Omega^{BE}$, and put $\eta=1-\Tr\Omega^{BE}$.
For a uniform orthonormal-basis ensemble $\Psi=(\ket{\psi_x})_{x=1}^L$ of $G$,
write $\omega_x^B,\omega_x^E$ for the marginals of $V\ket{\psi_x}$ and
$\bar\omega^B,\bar\omega^E$ for their averages.
In particular, $\bar\omega^B=\Tr_E V\pi_G V^*$.
Let $\alpha\geq0$ satisfy $P\bar\omega^B P\leq\alpha P$.
For every $\Psi$ there are projections $Q_x$ on $B$ such that
\begin{equation}\label{eq:mixture-bob-test}
  \frac1L\sum_x\Tr\omega_x^B Q_x\geq1-\eta,\qquad
  \Tr\bar\omega^B Q_x\leq d\alpha\quad(1\leq x\leq L).
\end{equation}
For a Haar-distributed basis, the leakage
$\ell(\Psi)=L^{-1}\sum_x\|\omega_x^E-\bar\omega^E\|_1$ satisfies
\begin{equation}\label{eq:mixture-haar-basis}
  \mathbb E_\Psi\ell(\Psi)
  \leq 4\sqrt{\eta}+\sqrt{d\,\Tr[(\Omega^B)^2]}
  \leq 4\sqrt{\eta}+\sqrt{d\alpha}.
\end{equation}
For a finite family of such isometries with common input $G$, one basis
satisfies \eqref{eq:mixture-bob-test} on every branch and
$\sum_i\ell_i(\Psi)\leq\sum_i(4\sqrt{\eta_i}+\sqrt{d_i\alpha_i})$.
\end{lemma}

\begin{proof}
Take $Q_x$ to be the support projection of $\Tr_E C\proj{\psi_x}C^*$.
Then $Q_x\leq P$, its rank is at most $d$ by the Schmidt decomposition,
and $(Q_x\otimes F)V\ket{\psi_x}=C\ket{\psi_x}$. Hence
$\Tr\omega_x^B Q_x\geq\|C\ket{\psi_x}\|^2$ and
$\Tr\bar\omega^B Q_x=\Tr[Q_x(P\bar\omega^B P)]\leq d\alpha$.
Averaging the first inequality over $x$ gives the first bound in
\eqref{eq:mixture-bob-test}.

For Eve, first consider the truncated outputs $\Omega_\psi^E=\Tr_B C\proj{\psi}C^*$.
With $\mathbb F_Y$ the swap on $Y^{\otimes2}$ and like systems grouped together,
the swap identity gives
\[
  \Tr[(\Omega_\psi^E)^2]
  =\Tr\bigl[(C\proj{\psi}C^*)^{\otimes2}
    (\1_{B^{\otimes2}}\otimes\mathbb F_E)\bigr].
\]
Each basis vector $\ket{\psi}$ is Haar-distributed, so
$\mathbb E\proj{\psi}^{\otimes2}=(\1+\mathbb F_G)/(L(L+1))$.
Since $C^{\otimes2}\mathbb F_G
=(\mathbb F_B\otimes\mathbb F_E)C^{\otimes2}$ and $CC^*=L\Omega^{BE}$, we obtain
\begin{align*}
  \mathbb E\Tr[(\Omega_\psi^E)^2]
  &=\frac{L}{L+1}\Tr\bigl[(\Omega^{BE})^{\otimes2}
    (\1\otimes\mathbb F_E+\mathbb F_B\otimes\1)\bigr]\\
  &=\frac{L}{L+1}\bigl(\Tr[(\Omega^E)^2]+\Tr[(\Omega^B)^2]\bigr).
\end{align*}
Using $\mathbb E\Omega_\psi^E=\Omega^E$, we conclude that
\begin{align*}
  \mathbb E\|\Omega_\psi^E-\Omega^E\|_2^2
  &=\mathbb E\Tr[(\Omega_\psi^E)^2]-\Tr[(\Omega^E)^2]\\
  &=\frac{L\Tr[(\Omega^B)^2]-\Tr[(\Omega^E)^2]}{L+1}
    \leq\Tr[(\Omega^B)^2].
\end{align*}
Both $\Omega_\psi^E$ and $\Omega^E$ are supported on $\operatorname{ran}F$,
so Cauchy--Schwarz bounds the mean trace norm by $\sqrt{d\,\Tr[(\Omega^B)^2]}$.
Projecting $E$ before tracing it out gives $\Omega^B\leq P\bar\omega^B P\leq\alpha P$,
so $\Tr[(\Omega^B)^2]\leq\alpha\Tr\Omega^B\leq\alpha$.

Replacing $C\ket{\psi_x}$ by $V\ket{\psi_x}$ changes the joint rank-one operator by
at most $2\|(V-C)\ket{\psi_x}\|$ in trace norm. Since the mean of
$\|(V-C)\ket{\psi_x}\|^2$ is $\eta$, partial trace and the triangle inequality
give a cost of at most $2\sqrt\eta$ for the conditional outputs on average
and $2\sqrt\eta$ for their mean.

For a finite family of isometries with common input $G$, choose the same
Haar-distributed basis $\Psi$ for all branches. By linearity of expectation
and \eqref{eq:mixture-haar-basis},
\[
  \mathbb E_\Psi\sum_i\ell_i(\Psi)
  \leq\sum_i\bigl(4\sqrt{\eta_i}+\sqrt{d_i\alpha_i}\bigr).
\]
Hence there exists a basis for which the sum of the leakages is at most
the right-hand side. Since every uniform basis ensemble has the same
average input $\pi_G$, the parameters $\eta_i,d_i,\alpha_i$ are independent
of the basis. Thus \eqref{eq:mixture-bob-test} holds on every branch for
the chosen basis, with tests that may depend on the branch and the basis.
\end{proof}

If $\eta$ and $d\alpha$ vanish on each branch, so does Eve's leakage
for the common basis. For Bob, the exponential decay of $d\alpha$
in \eqref{eq:mixture-bob-test} gives a lower bound on his spectral rate.

\begin{proposition}[Lower bound via a common ensemble sequence]
	\label{prop:finite-mixture-spectra}
	Fix $k\geq1$ and $\rho\in\mathcal S(A^{\otimes k})$, and put
	$c_i:=\Ic(\rho,\mathcal N_i^{\otimes k})$.
	If $\min_i c_i>0$, there is a sequence $\shat\cE$ of finite
	orthogonal pure-state ensembles such that
	\begin{equation}\label{eq:finite-mixture-spectral-lower}
		\underline\chi_{B,i}\geq c_i/k,\qquad
		\overline\chi_{E,i}=0\qquad(1\leq i\leq r).
	\end{equation}
	Consequently, $\underline\chi(\shat\cE,\shat{\mathcal M})
	\geq k^{-1}\min_i c_i$ and $\overline\chi(\shat\cE,\shat{\mathcal M}^c)=0$.
\end{proposition}

\begin{proof}
	Keep $k,\rho$ fixed and write
	$\sigma_i^B:=\mathcal N_i^{\otimes k}(\rho)$,
	$\sigma_i^E:=(\mathcal N_i^c)^{\otimes k}(\rho)$, and
	$h_i^Y:=S(\sigma_i^Y)$ for $Y=B,E$.
	For $m$ copies of the block, we aim for $\eta_{i,m}\to0$ and
	$d_{i,m}\alpha_{i,m}\leq e^{-mc_i+o(m)}$ in
	Lemma~\ref{lem:mixture-haar-basis}. The exponent $c_i=h_i^B-h_i^E$
	comes from pairing Eve's rank bound with Bob's eigenvalue bound
	on the same branch.

	% A single type gives an exactly flat input with polynomial domination.
	\medskip
	\noindent
	\textbf{A common input subspace.}
	Fix an eigenbasis of $\rho$ on its support of dimension $s$.
	Group the $m$-fold product basis by occupation counts $(n_1,\ldots,n_s)$.
	There are at most $(m+1)^s$ types. Choose one of maximal probability $q_m$.
	Let $G_m$ be its subspace, $L_m:=\dim G_m$, and $\mu_m:=\pi_{G_m}$.
	Since $\rho^{\otimes m}$ has a single eigenvalue on $G_m$,
	\begin{equation}\label{eq:mixture-type-domination}
		q_m\geq(m+1)^{-s},
		\qquad
		\mu_m\leq b_m\rho^{\otimes m},
		\qquad b_m:=(m+1)^s.
	\end{equation}
	This lets us transfer i.i.d.\ output bounds to the average $\mu_m$
	of any uniform basis ensemble on $G_m$.

	% Branch-specific output and environment truncations keep the entropy pairs.
	\medskip
	\noindent
	\textbf{Estimates on each branch.}
	Set $\delta_m=m^{-1/4}$.
	For each $i$ and $Y=B,E$, let $P_{i,m}^Y$ be the spectral projection
	of $(\sigma_i^Y)^{\otimes m}$ onto the eigenspaces with positive
	eigenvalues $\lambda$ satisfying
	\[
		\left|-\frac{1}{m}\log\lambda-h_i^Y\right|\leq\delta_m.
	\]
	This is the entropy-typical projection of Hayden et al.
	\cite{HaydenHorodeckiWinterYard2008}
	with a shrinking tolerance.

	To estimate the probability outside the typical subspace, let $(p_j)_j$
	be the positive eigenvalues of $\sigma_i^Y$, counted with multiplicity.
	Let $Z=-\log p_J$, where $\Pr[J=j]=p_j$. Then $Z$ is bounded and
	$\mathbb E[Z]=h_i^Y$. For independent copies $Z_1,\ldots,Z_m$ of $Z$,
	the definition of $P_{i,m}^Y$ gives
	\[
		\Tr(\sigma_i^Y)^{\otimes m}(\1-P_{i,m}^Y)
		=\Pr\left[\left|\frac1m\sum_{\ell=1}^m Z_\ell-h_i^Y\right|>\delta_m\right].
	\]
	Since $m\delta_m^2=\sqrt m$, Hoeffding's inequality yields
	\begin{equation}\label{eq:mixture-typical-tail}
		\Tr(\sigma_i^Y)^{\otimes m}(\1-P_{i,m}^Y)\leq C e^{-\gamma\sqrt m}.
	\end{equation}
	As there are only finitely many branches, we can choose $C,\gamma>0$
	uniformly over all branches and both output systems.

	Every eigenvalue $\lambda$ of $(\sigma_i^Y)^{\otimes m}$ on the typical
	subspace satisfies
	\[
		e^{-m(h_i^Y+\delta_m)}\leq\lambda\leq e^{-m(h_i^Y-\delta_m)}.
	\]
	The lower bound for Eve and the upper bound for Bob give
	\[
		\operatorname{rank}P_{i,m}^E\leq e^{m(h_i^E+\delta_m)},\qquad
		P_{i,m}^B(\sigma_i^B)^{\otimes m}P_{i,m}^B
		\leq e^{-m(h_i^B-\delta_m)}P_{i,m}^B.
	\]

	Let $\bar\omega_{i,m}^B$ and $\bar\omega_{i,m}^E$ be the output marginals on
	$B^{\otimes km}$ and $E_i^{\otimes km}$, respectively, for input $\mu_m$
	on branch $i$. Applying $\mathcal N_i^{\otimes km}$ and
	$(\mathcal N_i^c)^{\otimes km}$ to the operator inequality in
	\eqref{eq:mixture-type-domination} gives
	\[
		\bar\omega_{i,m}^B\leq b_m(\sigma_i^B)^{\otimes m},\qquad
		\bar\omega_{i,m}^E\leq b_m(\sigma_i^E)^{\otimes m}.
	\]

	On $G_m$, set $C_{i,m}:=(P_{i,m}^B\otimes P_{i,m}^E)V_i^{\otimes km}$
	and $\eta_{i,m}:=1-\Tr C_{i,m}\mu_m C_{i,m}^*$.
	The union bound for the commuting projections $P_{i,m}^B\otimes\1$
	and $\1\otimes P_{i,m}^E$ gives
	\[
		\eta_{i,m}\leq
		\Tr\bar\omega_{i,m}^B(\1-P_{i,m}^B)
		+\Tr\bar\omega_{i,m}^E(\1-P_{i,m}^E).
	\]
	Using the respective marginal bounds and then applying
	\eqref{eq:mixture-typical-tail} to both terms, we obtain
	\begin{equation}\label{eq:mixture-truncation-bounds}
		\eta_{i,m}\leq 2b_m C e^{-\gamma\sqrt m}\longrightarrow0.
	\end{equation}

	On Bob's typical subspace, the bound on $\bar\omega_{i,m}^B$ and the
	eigenvalue bound for $(\sigma_i^B)^{\otimes m}$ give
	\[
		P_{i,m}^B\bar\omega_{i,m}^B P_{i,m}^B
		\leq b_m P_{i,m}^B(\sigma_i^B)^{\otimes m}P_{i,m}^B
		\leq \alpha_{i,m}P_{i,m}^B,\qquad
		\alpha_{i,m}:=b_m e^{-m(h_i^B-\delta_m)}.
	\]
	Since $c_i=h_i^B-h_i^E>0$, the rank bound for
	$d_{i,m}:=\operatorname{rank}P_{i,m}^E$ gives
	\begin{equation}\label{eq:mixture-small-haar-parameter}
		d_{i,m}\alpha_{i,m}
		\leq e^{m(h_i^E+\delta_m)}\,b_m e^{-m(h_i^B-\delta_m)}
		=b_m e^{-m(c_i-2\delta_m)}\longrightarrow0.
	\end{equation}

	\medskip
	\noindent
	\textbf{A common basis and its spectral rates.}
	For each $m$, apply Lemma~\ref{lem:mixture-haar-basis} to the
	isometries $V_i^{\otimes km}$ restricted to $G_m$. Choose a basis
	$\Psi_m$ of $G_m$ such that
	\[
		\sum_i\ell_i(\Psi_m)
		\leq\sum_i\bigl(4\sqrt{\eta_{i,m}}+\sqrt{d_{i,m}\alpha_{i,m}}\bigr)
		\longrightarrow0.
	\]
	For $n=km+t$ with $m\geq1$ and $0\leq t<k$, use the uniform
	ensemble on $\Psi_m$ and append the same fixed pure input on the
	last $t$ uses to every basis vector. Use a singleton ensemble for $n<k$.

	Fix a branch $i$. The last $t$ uses add a factor independent of $x$
	to each output. By block diagonality in $X$, the trace norm of
	the difference between Eve's cq state and the product of its marginals
	equals $\ell_i(\Psi_m)\to0$.
	Corollary~\ref{lem:trace-norm-to-spectral-sup-divergence}
	gives $\overline\chi_{E,i}=0$.

	For Bob, let $R_{i,n}$ be the joint state of $X$ and $B^{\otimes n}$
	and $S_{i,n}$ the product of its marginals. The test may depend on
	$i$ since we are evaluating the spectral rate on this branch.
	With $Q_{i,m,x}$ from \eqref{eq:mixture-bob-test}, set
	\[
		T_{i,n}:=\sum_{x=1}^{L_m}\proj{x}\otimes Q_{i,m,x}
		\otimes\1_{B^{\otimes t}}.
	\]
	Since the labels are uniform, \eqref{eq:mixture-bob-test} gives
	\[
		\Tr R_{i,n}T_{i,n}\geq1-\eta_{i,m},\qquad
		\Tr S_{i,n}T_{i,n}\leq d_{i,m}\alpha_{i,m}.
	\]
	By Lemma~\ref{lem:positive-part-variational}, for every $a<c_i/k$,
	\[
		1\geq\Tr(R_{i,n}-e^{na}S_{i,n})_+
		\geq1-\eta_{i,m}-e^{na}d_{i,m}\alpha_{i,m}\longrightarrow1.
	\]
	Indeed, \eqref{eq:mixture-small-haar-parameter} gives
	$e^{na}d_{i,m}\alpha_{i,m}\leq b_m e^{na-m(c_i-2\delta_m)}\to0$
	since $n/m\to k$, $\delta_m\to0$, and $b_m$ grows polynomially.
	Proposition~\ref{lem:equivalent-spectral-tests} thus gives
	$\underline\chi_{B,i}\geq c_i/k$.

	Applying Proposition~\ref{prop:finite-mixture-fixed-ensemble} to
	\eqref{eq:finite-mixture-spectral-lower} gives the two bounds for the mixture.
\end{proof}

We now optimize the lower bound. For the upper bound, we use the
separate extrema in \eqref{eq:finite-mixture-fixed-ensemble}. They make
the spectral difference for the mixture no larger than that of any branch.

\begin{proposition}[Optimized difference of spectral information rates for finite mixtures]
	\label{prop:finite-mixture-optimized-spectra}
	Put
	\[
		a_k:=\max_{\rho\in\mathcal S(A^{\otimes k})}
		\min_i \Ic(\rho,\mathcal N_i^{\otimes k}).
	\]
	Then
	\begin{equation}\label{eq:finite-mixture-spectral-evaluation}
		\sup_{\substack{\shat\cE:\\
				\overline\chi(\shat\cE,\shat{\mathcal M}^c)<\infty}}
		\left\{\underline\chi(\shat\cE,\shat{\mathcal M})
		-\overline\chi(\shat\cE,\shat{\mathcal M}^c)\right\}
		=\lim_{k\to\infty}\frac{a_k}{k}
		=\sup_{k\geq1}\frac{a_k}{k}.
	\end{equation}
	The supremum on the left is over sequences of finite orthogonal
	pure-state ensembles.
\end{proposition}

\begin{proof}
	The maximum defining $a_k$ exists by finite-dimensional
	continuity and compactness.
	Pure inputs give $a_k\geq0$, and $a_k\leq k\log\dim A$.
	Product inputs and additivity of coherent information on products
	give $a_{k+\ell}\geq a_k+a_\ell$.
	Fekete's lemma gives $\lim_{k\to\infty}a_k/k=\sup_{k\geq1}a_k/k$.

	For the lower bound, fix $k$. If $a_k>0$,
	Proposition~\ref{prop:finite-mixture-spectra} applied to a maximizing
	input gives a spectral difference of at least $a_k/k$.
	If $a_k=0$, singleton ensembles suffice. Take the supremum over $k$.

	For the upper bound, fix an arbitrary admissible $\shat\cE$ and
	write $\underline\chi_B:=\underline\chi(\shat\cE,\shat{\mathcal M})$ and
	$\overline\chi_E:=\overline\chi(\shat\cE,\shat{\mathcal M}^c)<\infty$.
	For each branch $i$, put $\chi_{B,i,n}:=\chi(\cE_n,\mathcal N_i^{\otimes n})$
	and $\chi_{E,i,n}:=\chi(\cE_n,(\mathcal N_i^c)^{\otimes n})$.
	Orthogonality gives $|\mathcal X_n|\leq(\dim A)^n$, so we can combine
	\eqref{eq:finite-mixture-fixed-ensemble} with
	Propositions~\ref{lem:iid-inf-relative-entropy-bound}
	and~\ref{lem:iid-cq-sup-relative-entropy-bound} to obtain
	\[
		\underline\chi_B\leq\underline\chi_{B,i}\leq\liminf_n\frac{\chi_{B,i,n}}n,\qquad
		\limsup_n\frac{\chi_{E,i,n}}n\leq\overline\chi_{E,i}\leq\overline\chi_E.
	\]
	In particular, $\underline\chi_B$ is finite since $\chi_{B,i,n}\leq n\log\dim A$.

	Fix $\varepsilon>0$. Since there are only finitely many branches,
	$\chi_{B,i,n}/n\geq\underline\chi_B-\varepsilon$ and
	$\chi_{E,i,n}/n\leq\overline\chi_E+\varepsilon$
	hold simultaneously for all $i$ at all sufficiently large $n$.
	The average input $\rho_n$ of $\cE_n$ is common to all branches.
	By purity of the ensemble states, \eqref{eq:bd-ordinary-coherent-representations}
	gives $\chi_{B,i,n}-\chi_{E,i,n}=\Ic(\rho_n,\mathcal N_i^{\otimes n})$.
	Taking the minimum over $i$ at this same $\rho_n$ gives
	\[
		\underline\chi_B-\overline\chi_E-2\varepsilon
		\leq\frac1n\min_i \Ic(\rho_n,\mathcal N_i^{\otimes n})
		\leq\frac{a_n}{n}.
	\]
	Taking the limit, then $\varepsilon\downarrow0$ and the
	supremum over $\shat\cE$, proves the upper bound.
\end{proof}

\begin{proof}[Proof of Proposition~\ref{cor:finite-mixture-capacity}]
	The left-hand side of \eqref{eq:finite-mixture-spectral-evaluation}
	equals $Q(\shat{\mathcal M})$ by Theorem~\ref{thm:general-eg-capacity}.
\end{proof}

\begin{remark}[Order of optimization for finite mixtures]
	\label{rem:finite-mixture-optimization-order}
	In \eqref{eq:finite-mixture-capacity}, the input $\rho$ must be common to all
	branches. To see why the order of optimization matters, take
	$A=A_1\otimes A_2$ with $A_1\simeq A_2\simeq B\simeq\mathbb C^d$, $d\geq2$,
	and consider the two branches $\mathcal N_1=\Tr_{A_2}$ and
	$\mathcal N_2=\Tr_{A_1}$. Since they are complementary, for every $k\geq1$
	and every input $\rho$ on $A^{\otimes k}$,
	\[
		\Ic(\rho,\mathcal N_1^{\otimes k})
		=S(\rho^{A_1^{\otimes k}})-S(\rho^{A_2^{\otimes k}})
		=-\Ic(\rho,\mathcal N_2^{\otimes k}).
	\]
	The minimum is nonpositive and vanishes for pure inputs. Each branch attains
	its maximum $k\log d$ when the retained system is maximally mixed and the
	discarded system is pure. Thus
	\[
		\max_\rho\min_i\Ic(\rho,\mathcal N_i^{\otimes k})
		=0<k\log d
		=\min_i\max_\rho\Ic(\rho,\mathcal N_i^{\otimes k}).
	\]
	By \eqref{eq:finite-mixture-capacity} and \eqref{eq:iid-regularized-capacity},
	$Q(\shat{\mathcal M})=0<\log d=\min_i Q(\mathcal N_i)$.
\end{remark}

\subsection{Pure finite-memory quantum channels}\label{sec:finite-memory-example}

We derive the quantum capacity of pure finite-memory channels by evaluating
the information spectra of uniform basis ensembles.

Let $A$, $B$, and $M$ be the finite-dimensional input, output, and memory
systems, respectively, with dimensions $d_A$, $d_B$, and $d_M$.
A \emph{pure memory channel} is specified by an isometry
\[
	V:M\otimes A\longrightarrow B\otimes M.
\]
Each use of $V$ produces one output and passes the updated memory to the
next use. Let $V^{(n)}$ denote the isometry obtained after $n$ uses,
with tensor factors ordered chronologically.

Kretschmann and Werner~\cite[Definition~1]{KretschmannWerner2005}
distinguish four settings according to who controls the initial memory
and who receives the final memory. We consider their $Q_{EE,\mu}$ setting,
in which Eve fixes the initial memory state $\mu\in\mathcal S(M)$ and
receives the final memory $M_n$. Bob receives only $B^{\otimes n}$,
so his block channel is
\begin{equation}\label{eq:memory-block-channel}
	\cN_n^\mu(\rho) :=\Tr_{M_n}\!\left[V^{(n)}(\mu\otimes\rho)V^{(n)*}\right], \qquad \rho\in\mathcal S(A^{\otimes n}).
\end{equation}
Thus
\[
	\shat{\cN}^{\,\mu} :=\{\cN_n^\mu:A^{\otimes n}\to B^{\otimes n}\}_{n\in\N}
\]
is a general channel sequence.
In general, $\cN_{n+m}^\mu\ne\cN_n^\mu\otimes\cN_m^\mu$, because the memory at the end of the first block is the initial memory of the second one.

We use the complementary-channel convention in which Eve receives every system not received by Bob.
More precisely, choose a purification $\ket{\mu}^{RM_0}$ with $\dim R\leq d_M$
and use the isometry defined by
\[
	W_n\ket{\phi}^{A^{\otimes n}} :=(\1_R\otimes V^{(n)}) \bigl(\ket{\mu}^{RM_0}\otimes\ket{\phi}^{A^{\otimes n}}\bigr) \in B^{\otimes n}\otimes R\otimes M_n,
\]
where the output factors have been reordered only for notational convenience.
We set $E_n:=R M_n$ and
\begin{equation}\label{eq:memory-complement}
	\cN_n^{\mu,c}(\rho):=\Tr_{B^{\otimes n}}[W_n\rho W_n^*].
\end{equation}
For each $n$, every complementary realization is an isometric embedding of a minimal one.
A channel reverses the embedding by applying its inverse on its range
and sending states supported on the orthogonal complement to a fixed state.
Applying Proposition~\ref{lem:spectral-tests-dpi} in both directions to the
joint state and the product of its marginals shows that Eve's spectral
information rates are independent of the complementary realization.

\begin{proposition}[Quantum capacity of pure finite-memory channels]
	\label{prop:pure-memory-capacity}
	For the channel sequence $\shat{\cN}^{\,\mu}$ in
	\eqref{eq:memory-block-channel},
	\begin{equation}\label{eq:pure-memory-capacity}
		Q(\shat{\cN}^{\,\mu})
		=\log d_A=\min\{\log d_A,\log d_B\}.
	\end{equation}
\end{proposition}

The capacity in \eqref{eq:pure-memory-capacity} agrees with
\cite[Theorem~1]{KretschmannWerner2005}.

We first establish the spectral evaluation needed to prove
Proposition~\ref{prop:pure-memory-capacity}.
The environment $E_n=RM_n$ has uniformly bounded dimension.
We use this to evaluate the spectra of uniform basis ensembles.
We also write $\overline\chi(\shat\cE,\shat{\cN}^{\,\mu})$ for
\emph{Bob's spectral sup-information rate}, defined by replacing
$\underline D$ with $\overline D$ in \eqref{eq:information-spectrum-chi}.

\begin{proposition}[Spectral information rates of uniform basis ensembles for pure finite-memory channels]
	\label{prop:pure-memory-spectral-capacity}
	For the channel sequence $\shat{\cN}^{\,\mu}$ in
	\eqref{eq:memory-block-channel}, choose any orthonormal basis
	$\{\ket{x}\}_{x=1}^{L_n}$ of $A^{\otimes n}$, where $L_n=d_A^n$,
	and set
	\begin{equation}\label{eq:pure-memory-basis-ensemble}
		\cE_n:=\left\{\left(\frac1{L_n},\proj{x}\right)\right\}_{x=1}^{L_n}.
	\end{equation}
	Then $\shat\cE=\{\cE_n\}$ satisfies
	\begin{align}
		\underline\chi(\shat\cE,\shat{\cN}^{\,\mu})
		 & =\overline\chi(\shat\cE,\shat{\cN}^{\,\mu})
		=\log d_A,\label{eq:bob-spectral-rate}         \\
		\overline\chi(\shat\cE,\shat{\cN}^{\,\mu,c})
		 & =0.\label{eq:eve-information-zero}
	\end{align}
\end{proposition}

\begin{proof}
	Put $D:=d_M^2$, so that $\dim E_n\leq D$ for every $n$.
	For $Y=B,E$, write $\rho_{n,x}^Y$ for the conditional output,
	$\bar\rho_n^Y=L_n^{-1}\sum_x\rho_{n,x}^Y$, and
	\[
		R_{Y,n}:=\frac1{L_n}\sum_x\proj{x}\otimes\rho_{n,x}^Y,
		\qquad S_{Y,n}:=\frac1{L_n}\sum_x\proj{x}\otimes\bar\rho_n^Y.
	\]
	Each $W_n\ket{x}$ is pure, hence
	$\operatorname{rank}\rho_{n,x}^B\leq D$.
	The average input is $\1_{A^{\otimes n}}/L_n$ and
	$W_nW_n^*\leq\1_{B^{\otimes n}\otimes E_n}$, so
	\[
		\bar\rho_n^B
		=\frac1{L_n}\Tr_{E_n}(W_nW_n^*)
		\leq\frac{D}{L_n}\1_{B^{\otimes n}}.
	\]

	Let $P_{n,x}$ be the support projection of $\rho_{n,x}^B$ and
	$F_n:=\sum_x\proj{x}\otimes P_{n,x}$.
	Then $\Tr R_{B,n}F_n=1$ and
	$\Tr S_{B,n}F_n\leq D^2/L_n$.
	By Lemma~\ref{lem:positive-part-variational}, for $a<\log d_A$,
	\[
		1\geq\Tr(R_{B,n}-e^{na}S_{B,n})_+
		\geq1-\frac{D^2e^{na}}{L_n}
		=1-D^2e^{-n(\log d_A-a)}\longrightarrow1.
	\]
	On the other hand,
	$\rho_{n,x}^B\leq L_n\bar\rho_n^B$ gives
	$R_{B,n}\leq L_nS_{B,n}$, so the positive-part trace is zero
	for $a>\log d_A$.
	Proposition~\ref{lem:equivalent-spectral-tests} proves
	\eqref{eq:bob-spectral-rate}.

	For Eve, we have
	$D(R_{E,n}\|S_{E,n})=I(X_n:E_n)\leq\log D$.
	Fix $a>0$, and set
	$T_n=\{R_{E,n}-e^{na}S_{E,n}>0\}$,
	$p_n=\Tr R_{E,n}T_n$, and $q_n=\Tr S_{E,n}T_n$.
	Then $q_n\leq e^{-na}p_n\leq e^{-na}$.
	If $q_n=0$, then $p_n=0$ since $D(R_{E,n}\|S_{E,n})<\infty$.
	For $q_n>0$, data processing under the binary measurement
	$\{T_n,\1-T_n\}$ gives
	\[
		\log D\geq D(R_{E,n}\|S_{E,n})
		\geq p_n\log\frac1{q_n}-\log2
		\geq na\,p_n-\log2.
	\]
	In both cases, $p_n\leq(\log D+\log2)/(na)\to0$.
	Nonnegativity of the spectral divergence rates then gives
	\eqref{eq:eve-information-zero}.

\end{proof}

\begin{proof}[Proof of Proposition~\ref{prop:pure-memory-capacity}]
	Proposition~\ref{prop:pure-memory-spectral-capacity} and
	Theorem~\ref{thm:general-eg-capacity} give
	$Q(\shat{\cN}^{\,\mu})\geq\log d_A$.

	For the reverse inequality, consider any admissible ensemble
	sequence $\shat{\mathcal F}$ in that theorem.
	Orthogonality gives $|\mathcal X_n|\leq d_A^n$, hence
	$\chi(\mathcal F_n,\cN_n^\mu)\leq H(X_n)\leq n\log d_A$.
	Proposition~\ref{lem:iid-inf-relative-entropy-bound} implies
	$\underline\chi(\shat{\mathcal F},\shat{\cN}^{\,\mu})\leq\log d_A$,
	while Eve's spectral sup-information is nonnegative.
	Taking the supremum in the general formula proves the upper
	bound.  Finally, the isometry
	$V:M\otimes A\to B\otimes M$ implies $d_A\leq d_B$,
	proving \eqref{eq:pure-memory-capacity}.
\end{proof}

\section{Discussion}\label{sec:discussion}

We have shown that the quantum capacity of an arbitrary sequence of
channels on separable Hilbert spaces equals the supremum, over admissible
input ensemble sequences, of the difference between Bob's spectral
inf-information rate and Eve's spectral sup-information rate.
In the finite-dimensional setting of Buscemi and Datta~\cite{BuscemiDatta2010},
the optimized Bob--Eve difference and their optimized spectral
inf-coherent information agree because both characterize the quantum capacity.
These results suggest two directions for further work on information-spectrum
formulas for the quantum capacity of general channel sequences.

The first is to seek a direct proof of the equality of optimized values
in~\eqref{eq:bd-optimized-equality} without invoking either capacity formula.
Our formula optimizes over sequences of ensembles of mutually orthogonal
pure states, whereas the Buscemi--Datta formula optimizes over sequences
of input subspaces.
Example~\ref{ex:bd-fixed-input-separation} shows that the two spectral
quantities can differ even when each ensemble is uniform on an
orthonormal basis of the corresponding subspace. A direct proof would
therefore need to explain how the two optimizations yield the same value.

The second direction is to extend the capacity formula based on Bob's
actual output marginal to channels on separable Hilbert spaces.
For an arbitrary sequence of finite-dimensional channels, the capacity
equals the supremum of $\underline J_{\mathrm c}(\shat\omega^{RB})$
in~\eqref{eq:bd-marginal-bound} over pure input state sequences
$\phi_n^{R_nA_n}$ with finite-dimensional reference systems, where
$\omega_n^{R_nB_n}=(\idop_{R_n}\otimes\cN_n)(\phi_n^{R_nA_n})$.
The achievability bound follows by applying the one-shot bounds of
Can and Wilde~\cite[Corollary~4.1]{CanWilde2026} or Cheng~\cite[Theorem~3.3,
Eq.~(29)]{Cheng2026} to each block. The converse follows by testing the
decoded output of a successful code against its maximally entangled target.
We omit the derivation here. Extending this argument to separable physical
systems requires an achievability bound for possibly infinite-dimensional
channel outputs.

\section*{Acknowledgments}
Atsushi Takimoto acknowledges support from ZenmuTech, Inc.
in the form of tuition assistance and research leave for his doctoral studies, including the research presented in this paper.
The authors are solely responsible for the content of this paper, which does not reflect the views of ZenmuTech, Inc.
Tomohiro Ogawa is supported by the Japan Science and Technology Agency (JST)
through the ERATO “Super Quantum Entanglement” project (Grant Number JPMJER2402), Japan.

\section*{Data availability}
No datasets were generated or analysed in this research.

\section*{Statements and Declarations}

\subsection*{Competing interests}
Atsushi Takimoto is employed by ZenmuTech, Inc.
The authors declare no other competing interests relevant to this article.

\subsection*{Use of AI tools}
Atsushi Takimoto used OpenAI’s GPT-6 Astra model in ChatGPT to search the literature,
edit the English text, and discuss mathematical arguments.
In particular, Takimoto discussed the proof of Lemma~\ref{lem:pure-private-code-coherent-lifting} with ChatGPT.
The idea for refining the conversion from private classical codes to entanglement generation codes originated with the authors,
and the proof took its final form through these discussions.
The authors take full responsibility for the overall structure of the manuscript,
the correctness of the proofs and results, and the accuracy of the citations.

\appendix
% !TeX root = ../main.tex
\section{General properties of information-spectrum quantities}
\label{sec:appendix-information-spectrum}

This appendix defines spectral divergence rates for $0\leq\epsilon\leq1$
and proves the properties used in the main text. The underlying Hilbert spaces are
separable and may depend on $n$. Unless stated otherwise, $\rho_n$ is a
normalized state and $\sigma_n$ is a positive trace-class operator, not
necessarily normalized. This includes the reference operators
$\1_{R_n}\otimes\sigma_n^B$ when $R_n$ is finite-dimensional.
All logarithms are natural.

\subsection{Definitions and equivalent spectral tests}

For $a\in\mathbb R$, put
\[
	F_n(a):=\Tr\rho_n\{\rho_n-e^{na}\sigma_n>0\},\qquad
	G_n(a):=\Tr(\rho_n-e^{na}\sigma_n)_+.
\]
For $0\leq\epsilon\leq1$, the \emph{spectral divergence rates with tolerance $\epsilon$} are
\begin{align}
	\underline D(\epsilon\mid\shat\rho\|\shat\sigma)
	 & :=\sup\{a\in\mathbb R:\liminf_n F_n(a)\geq1-\epsilon\},
	\label{eq:epsilon-spectral-inf-definition}                 \\
	\overline D(\epsilon\mid\shat\rho\|\shat\sigma)
	 & :=\inf\{a\in\mathbb R:\limsup_n F_n(a)\leq\epsilon\}.
	\label{eq:epsilon-spectral-sup-definition}
\end{align}
We use $\sup\varnothing=-\infty$ and $\inf\varnothing=+\infty$.
At $\epsilon=0$ we recover
\eqref{eq:spectral-inf-definition}--\eqref{eq:spectral-sup-definition}
and omit $\epsilon$ from the notation.
At $\epsilon=1$, the two definitions give $+\infty$ and $-\infty$,
respectively. Statements giving nontrivial bounds below therefore use
$0\leq\epsilon<1$.

\begin{lemma}[Variational formula for the trace of the positive part]
	\label{lem:positive-part-variational}
	For self-adjoint $X\in\mathcal T_1(\mathscr H)$,
	\begin{equation}
		\label{eq:positive-part-variational}
		\Tr X_+=\sup_{0\leq T\leq\1}\Tr TX=\Tr\{X>0\}X.
	\end{equation}
\end{lemma}

\begin{proof}
	Write $X=X_+-X_-$ with orthogonal positive parts. Every effect $T$
	satisfies $\Tr TX\leq\Tr TX_+\leq\Tr X_+$, and $T=\{X>0\}$
	attains equality.
\end{proof}

\begin{proposition}[Equivalent spectral tests]
	\label{lem:equivalent-spectral-tests}
	For every $a\in\mathbb R$ and $\delta>0$,
	\begin{equation}
		\label{eq:spectral-test-threshold-slack}
		(1-e^{-n\delta})F_n(a+\delta)\leq G_n(a)\leq F_n(a).
	\end{equation}
	Consequently, replacing $F_n(a)$ by $G_n(a)$ in
	\eqref{eq:epsilon-spectral-inf-definition}--\eqref{eq:epsilon-spectral-sup-definition}
	leaves both rates unchanged for every $0\leq\epsilon\leq1$.
	If both arguments are normalized and $0\leq\epsilon<1$, both rates
	are nonnegative. In particular,
	$0\leq\underline D(\shat\rho\|\shat\sigma)
		\leq\overline D(\shat\rho\|\shat\sigma)\leq+\infty$.
\end{proposition}

\begin{proof}
	Set $T=\{\rho_n-e^{n(a+\delta)}\sigma_n>0\}$. Then
	$\Tr\sigma_nT\leq e^{-n(a+\delta)}\Tr\rho_nT$.
	Substituting $T$ into \eqref{eq:positive-part-variational} gives the
	lower bound in \eqref{eq:spectral-test-threshold-slack}.
	The upper bound follows by dropping the nonnegative $\sigma_n$ term
	in $G_n(a)=\Tr(\rho_n-e^{na}\sigma_n)\{\rho_n-e^{na}\sigma_n>0\}$.

	The function $G_n$ is nonincreasing by its variational expression.
	For the spectral inf-divergence, $G_n(a)\leq F_n(a)$ gives one inequality between
	the defining suprema, while
	$G_n(a-\delta)\geq(1-e^{-n\delta})F_n(a)$ gives the reverse inequality
	after taking lower limits and allowing any $\delta>0$.
	For the spectral sup-divergence, use $G_n(a)\leq F_n(a)$ and
	$F_n(a+\delta)\leq G_n(a)/(1-e^{-n\delta})$, take upper limits,
	and then let $\delta\downarrow0$.
	This comparison of admissible thresholds also covers infinite rates
	and does not assume that the spectral projections are ordered.

	For normalized arguments, $0\leq G_n(a)\leq1$ and
	$G_n(a)\geq1-e^{na}$ by choosing $T=\1$ in the variational formula.
	Thus every $a<0$ is admissible for the spectral inf-divergence, and no
	$a<0$ is admissible for the spectral sup-divergence if $\epsilon<1$.
	The ordering of the rates at $\epsilon=0$ follows from monotonicity of $G_n$: a threshold
	where its limit is one cannot lie above a threshold where its limit
	is zero. No such ordering at the same $\epsilon$ is asserted in general.
\end{proof}

\subsection{Data processing inequality and asymptotic continuity}

We use the variational formula for the trace of the positive part to prove
the data processing inequality for spectral divergence rates and their
asymptotic continuity in the first argument.

\begin{proposition}[Data processing inequality for spectral divergence rates]
	\label{lem:spectral-tests-dpi}
	For every channel sequence $\shat\Lambda=\{\Lambda_n\}$ between
	separable systems and every $0\leq\epsilon\leq1$,
	\begin{align}
		\underline D(\epsilon\mid\shat\Lambda(\shat\rho)\|
		\shat\Lambda(\shat\sigma))
		 & \leq\underline D(\epsilon\mid\shat\rho\|\shat\sigma),
		\label{eq:spectral-inf-dpi}                              \\
		\overline D(\epsilon\mid\shat\Lambda(\shat\rho)\|
		\shat\Lambda(\shat\sigma))
		 & \leq\overline D(\epsilon\mid\shat\rho\|\shat\sigma).
		\label{eq:spectral-sup-dpi}
	\end{align}
\end{proposition}

\begin{proof}
	The Heisenberg dual $\Lambda_n^*$ is normal, completely positive,
	and unital, so it sends effects to effects. Lemma~\ref{lem:positive-part-variational}
	yields, for each $n,a$,
	\[
		\Tr(\Lambda_n(\rho_n)-e^{na}\Lambda_n(\sigma_n))_+
		=\sup_{0\leq T\leq\1}\Tr\Lambda_n^*(T)(\rho_n-e^{na}\sigma_n)
		\leq G_n(a).
	\]
	Taking lower limits shows that every threshold satisfying the condition
	in the definition of the output spectral inf-divergence also satisfies
	the corresponding condition for the input spectral inf-divergence.
	For the spectral sup-divergence, taking upper limits shows that every
	threshold admissible for the input is admissible for the output.
	Proposition~\ref{lem:equivalent-spectral-tests}
	identifies these positive-part definitions with the stated rates.
\end{proof}

\begin{proposition}[First-argument asymptotic continuity]
	\label{prop:spectral-first-argument-continuity}
	Let $\rho_n,\rho'_n$ be normalized states on the same system, with
	$\|\rho_n-\rho'_n\|_1\to0$. For any common sequence of positive
	trace-class reference operators $\sigma_n$ and any $0\leq\epsilon\leq1$,
	\begin{align*}
		\underline D(\epsilon\mid\shat\rho\|\shat\sigma)
		 & =\underline D(\epsilon\mid\shat\rho'\|\shat\sigma), \\
		\overline D(\epsilon\mid\shat\rho\|\shat\sigma)
		 & =\overline D(\epsilon\mid\shat\rho'\|\shat\sigma).
	\end{align*}
	More explicitly, for every $n,a$,
	\begin{equation}
		\left|\Tr(\rho_n-e^{na}\sigma_n)_+
		-\Tr(\rho'_n-e^{na}\sigma_n)_+\right|
		\leq\tfrac12\|\rho_n-\rho'_n\|_1.
		\label{eq:spectral-first-argument-tail-bound}
	\end{equation}
\end{proposition}

\begin{proof}
	Since $\Tr(\rho_n-\rho'_n)=0$, its positive and negative parts both
	have trace $\frac12\|\rho_n-\rho'_n\|_1$.
	Thus $|\Tr T(\rho_n-\rho'_n)|\leq\frac12\|\rho_n-\rho'_n\|_1$
	for every effect $T$. Comparing the two variational suprema proves
	\eqref{eq:spectral-first-argument-tail-bound}.
	At each fixed threshold, the two sequences therefore have the same
	lower limit and the same upper limit.
	Proposition~\ref{lem:equivalent-spectral-tests} proves the assertions.
\end{proof}

\begin{corollary}[Trace closeness and spectral divergence]
	\label{lem:trace-norm-to-spectral-sup-divergence}
	If $d_n:=\frac12\|\rho_n-\sigma_n\|_1\to0$ for normalized state
	sequences, then, for every $0\leq\epsilon<1$,
	$\underline D(\epsilon\mid\shat\rho\|\shat\sigma)
		=\overline D(\epsilon\mid\shat\rho\|\shat\sigma)=0$.
	Moreover,
	\begin{equation}
		\label{eq:trace-close-spectral-bounds}
		\begin{aligned}
			F_n(a) & \leq\frac{d_n}{1-e^{-na}} &  & (a>0), \\
			F_n(a) & \geq1-e^{na}              &  & (a<0).
		\end{aligned}
	\end{equation}
\end{corollary}

\begin{proof}
	Apply Proposition~\ref{prop:spectral-first-argument-continuity} with
	$\rho'_n=\sigma_n$. For this identical pair,
	$G_n(a)=(1-e^{na})_+$, so both rates are zero for $\epsilon<1$.
	To obtain the quantitative bound, set
	$T=\{\rho_n-e^{na}\sigma_n>0\}$ for $a>0$.
	Then $\Tr\sigma_nT\leq e^{-na}\Tr\rho_nT$, whence
	\[
		d_n\geq\Tr T(\rho_n-\sigma_n)
		\geq(1-e^{-na})F_n(a).
	\]
	For $a<0$, the variational formula and
	Proposition~\ref{lem:equivalent-spectral-tests} give
	$F_n(a)\geq G_n(a)\geq1-e^{na}$.
\end{proof}

\begin{remark}[Relation to finite-dimensional spectral results]
	\label{rem:spectral-properties-literature}
	\label{rem:trace-closeness-literature}
	The finite-dimensional counterparts of the variational formula,
	equivalent tests, the data processing inequality, and first-argument continuity appear
	in \cite[Lemmas~2, 4, and~5, and Proposition~4]{JiaoWakakuwaOgawa2017}.
	The spectral statements there already cover general $\epsilon$.
	On separable Hilbert spaces, the arguments above establish these results
	for positive trace-class reference operators that need not be normalized.
	They use trace-class operators and bounded
	effects without a finite-dimensional support assumption.
	In first-argument continuity, the reference \emph{sequence} is common
	to both pairs; its elements need not be independent of $n$.

	Corollary~\ref{lem:trace-norm-to-spectral-sup-divergence} does not require
	relative entropy to be small and is
	not a converse to Pinsker's inequality. For example,
	$\rho_n=\operatorname{diag}(1-n^{-1},n^{-1})$ and
	$\sigma_n=\operatorname{diag}(1,0)$ satisfy $d_n\to0$, although
	$D(\rho_n\|\sigma_n)=+\infty$ for every $n\geq2$.
	The continuity proposition changes only the first argument; it does
	not assert continuity under arbitrary perturbations of the reference.
\end{remark}

\subsection{Reconstruction of classical labels and maximally mixed states}

For a sequence of real random variables $Z_n$, write
\[
	\pliminf_{\epsilon} Z_n
	:=\sup\{a:\limsup_n\Pr[Z_n<a]\leq\epsilon\}.
\]
For finite-valued $X_n,Y_n$, the \emph{classical spectral inf-entropy and inf-information rates with tolerance $\epsilon$},
$\underline H(\epsilon\mid\shat X)$ and
$\underline I(\epsilon\mid\shat X;\shat Y)$, are obtained by applying this
operation to their normalized self-information and information density,
respectively. At $\epsilon=0$ these agree with the definitions in
Section~\ref{sec:spectral-preliminaries}.
For diagonal states the information definition agrees with
\eqref{eq:epsilon-spectral-inf-definition}; changing a strict threshold
to a non-strict one does not change a rate, by any fixed threshold shift.

In the proof of Proposition~\ref{prop:general-eg-converse}, $X_n$ is the classical label that Bob seeks to reconstruct,
and his measurement outcome $Y_n$ serves as his estimate of $X_n$.

\begin{proposition}[Reliable reconstruction and spectral inf-information]
	\label{lem:classical-reconstruction-spectral-information}
	For each $n$, let $X_n$ and $Y_n$ take values in the same finite set
	$\mathcal X_n$. Suppose that $\Pr[X_n\ne Y_n]\to0$.
	Then, for every $0\leq\epsilon<1$,
	$\underline I(\epsilon\mid\shat X;\shat Y)
		=\underline H(\epsilon\mid\shat X)$.
\end{proposition}

\begin{proof}
	Let $z_n=-n^{-1}\log p_{X_n}(X_n)$ and
	$h_n=-n^{-1}\log p_{X_n|Y_n}(X_n|Y_n)$.
	The normalized information density is $i_n=z_n-h_n$.
	Values on null events are immaterial.
	Since $h_n\geq0$, we have $i_n\leq z_n$ and hence
	$\Pr[z_n<a]\leq\Pr[i_n<a]$ for every $a\in\R$.
	By definition, $\underline I(\epsilon\mid\shat X;\shat Y)
	\leq\underline H(\epsilon\mid\shat X)$.

	To prove the reverse inequality, we first show that $h_n$ converges
	to zero in probability. Fix $\gamma>0$.
	On the event $X_n=Y_n=y$, the condition $h_n>\gamma$ is equivalent
	to $p_{X_n|Y_n}(y|y)<e^{-n\gamma}$. Thus
	\[
		\Pr[h_n>\gamma,\,X_n=Y_n]
		=\sum_{y:\,p_{X_n|Y_n}(y|y)<e^{-n\gamma}}
		p_{Y_n}(y)p_{X_n|Y_n}(y|y)
		\leq\sum_y p_{Y_n}(y)e^{-n\gamma}=e^{-n\gamma}.
	\]
	Including the contribution from $X_n\ne Y_n$ gives
	$\Pr[h_n>\gamma]\leq\Pr[X_n\ne Y_n]+e^{-n\gamma}\to0$.

	Fix $a<\underline H(\epsilon\mid\shat X)$ and choose $\gamma>0$
	such that $a+\gamma<\underline H(\epsilon\mid\shat X)$.
	If $i_n<a$ and $h_n\leq\gamma$, then $z_n=i_n+h_n<a+\gamma$.
	Therefore,
	\[
		\Pr[i_n<a]\leq\Pr[z_n<a+\gamma]+\Pr[h_n>\gamma].
	\]
	The first term has upper limit at most $\epsilon$ by the definition
	of the spectral inf-entropy, and the second tends to zero.
	Hence $\limsup_n\Pr[i_n<a]\leq\epsilon$.
	Since this holds for every such $a$, we obtain
	$\underline I(\epsilon\mid\shat X;\shat Y)
	\geq\underline H(\epsilon\mid\shat X)$, even when the latter is $+\infty$.
\end{proof}

For a sequence of states on finite-dimensional spaces, the
\emph{quantum spectral inf-entropy and sup-entropy rates} at tolerance $\epsilon$ are
$\underline H(\epsilon\mid\shat\rho)
	:=-\overline D(\epsilon\mid\shat\rho\|\shat\1)$ and
$\overline H(\epsilon\mid\shat\rho)
	:=-\underline D(\epsilon\mid\shat\rho\|\shat\1)$.
Here $\1_n$ is trace class for each $n$, although its trace may grow.
For diagonal states the lower entropy agrees with the classical definition.

\begin{proposition}[Spectral entropy of states approaching maximally mixed states]
	\label{lem:near-uniform-spectral-entropy}
	Let $\rho_n$ be states on $K_n$-dimensional spaces, $K_n<\infty$,
	and suppose $\frac12\|\rho_n-\1_n/K_n\|_1\to0$.
	For every $0\leq\epsilon<1$,
	\begin{align}
		\underline H(\epsilon\mid\shat\rho)
		 & =\liminf_n\frac1n\log K_n,
		\label{eq:near-uniform-quantum-inf-entropy} \\
		\overline H(\epsilon\mid\shat\rho)
		 & =\limsup_n\frac1n\log K_n.
		\label{eq:near-uniform-quantum-sup-entropy}
	\end{align}
	In particular, if $p_n$ on $[K_n]$ approaches the uniform distribution
	in total variation, then
	\begin{equation}
		\label{eq:near-uniform-spectral-entropy}
		\underline H(\shat X)=\liminf_n\frac1n\log K_n,
		\qquad X_n\sim p_n.
	\end{equation}
\end{proposition}

\begin{proof}
	Proposition~\ref{prop:spectral-first-argument-continuity}, with the
	common reference $\1_n$, reduces both assertions to
	$u_n=\1_n/K_n$. Put $r_n=n^{-1}\log K_n$.
	Since $u_n-e^{na}\1_n=(e^{-nr_n}-e^{na})\1_n$,
	the spectral test gives $F_n(a)=\boldsymbol{1}_{\{r_n<-a\}}$.
	Since $\epsilon<1$, the condition $\limsup_n F_n(a)\leq\epsilon$
	means that $r_n\geq-a$ eventually. Its threshold infimum is
	$-\liminf_n r_n$. Likewise,
	$\liminf_n F_n(a)\geq1-\epsilon$ means that $r_n<-a$ eventually,
	whose threshold supremum is $-\limsup_n r_n$.
	This proves both equalities, including infinite rates.
	Taking $\rho_n=\operatorname{diag}p_n$ proves the classical specialization.
\end{proof}

\subsection{Comparing spectral divergence rates with relative entropy and Holevo information}

To compute the quantum capacities of specific channel models, we evaluate
the spectral divergence rates for i.i.d.\ states and bound them for more general state sequences.

In Proposition~\ref{prop:iid-block-holevo-evaluation}, we use the following i.i.d.\
limit to evaluate Bob's and Eve's spectral information rates for repeated block
ensembles. Their difference gives the lower bound on memoryless channel capacity.

\begin{proposition}[I.i.d.\ spectral tests {\cite[Theorem~2]{NagaokaHayashi2007}}]
	\label{lem:iid-spectral-tests}
	Let $\tau,\sigma$ be finite-dimensional states with
	$\supp\tau\subseteq\supp\sigma$, and put $d=D(\tau\|\sigma)$.
	The positive-part trace
	$\Tr(\tau^{\otimes n}-e^{na}\sigma^{\otimes n})_+$
	tends to one if $a<d$ and to zero if $a>d$.
	Consequently, for every $0\leq\epsilon<1$,
	\begin{equation}
		\label{eq:iid-spectral-divergence}
		\underline D(\epsilon\mid\{\tau^{\otimes n}\}\|\{\sigma^{\otimes n}\})
		=\overline D(\epsilon\mid\{\tau^{\otimes n}\}\|\{\sigma^{\otimes n}\})
		=D(\tau\|\sigma).
	\end{equation}
\end{proposition}

\begin{proof}
	Let $T_n(a)=\{\tau^{\otimes n}-e^{na}\sigma^{\otimes n}>0\}$.
	By \cite[Theorem~2, Eq.~(34)]{NagaokaHayashi2007},
	$F_n(a)=\Tr\tau^{\otimes n}T_n(a)$ tends to one if $a<d$
	and to zero if $a>d$.

	For $a<d$, choose $\delta>0$ such that $a+\delta<d$.
	By \eqref{eq:spectral-test-threshold-slack} in
	Proposition~\ref{lem:equivalent-spectral-tests}, the positive-part
	trace $G_n(a)$ satisfies
	$1\geq G_n(a)\geq(1-e^{-n\delta})F_n(a+\delta)\to1$.
	For $a>d$, the same bound gives $0\leq G_n(a)\leq F_n(a)\to0$.
	Using $G_n$ in the definitions of the spectral divergence rates
	now gives \eqref{eq:iid-spectral-divergence} for every $0\leq\epsilon<1$.
	No limit at $a=d$ is needed.
\end{proof}

For memoryless channels and their finite mixtures, we use the following bound
to estimate Bob's spectral inf-information from above for arbitrary admissible
ensemble sequences (Propositions~\ref{prop:iid-regularized-capacity}
and~\ref{prop:finite-mixture-optimized-spectra}). It also gives the capacity
upper bound for pure finite-memory channels in Proposition~\ref{prop:pure-memory-capacity}.

\begin{proposition}[Spectral inf-divergence and relative entropy]
	\label{lem:iid-inf-relative-entropy-bound}
	For normalized state sequences $\shat R,\shat S$ on
	finite-dimensional spaces and $0\leq\epsilon<1$,
	\begin{equation}
		(1-\epsilon)\underline D(\epsilon\mid\shat R\|\shat S)
		\leq\liminf_n\frac1nD(R_n\|S_n).
		\label{eq:epsilon-inf-relative-entropy-bound}
	\end{equation}
	In particular, $\underline D(\shat R\|\shat S)
		\leq\liminf_n n^{-1}D(R_n\|S_n)$.
\end{proposition}

\begin{proof}
	If the spectral inf-divergence is zero, the assertion follows from nonnegativity
	of relative entropy. Otherwise choose any finite
	$0<a<\underline D(\epsilon\mid\shat R\|\shat S)$ and put
	$T_n=\{R_n-e^{na}S_n>0\}$, $p_n=\Tr R_nT_n$, $q_n=\Tr S_nT_n$.
	The equivalent positive-part definition and
	$G_n(a)\leq F_n(a)$ imply $\liminf_n p_n\geq1-\epsilon$.
	Also $q_n\leq e^{-na}p_n\leq e^{-na}$.

	Relative-entropy data processing under the binary measurement
	and the bound $q_n\leq e^{-na}$ give
	\[
		D(R_n\|S_n)\geq D((p_n,1-p_n)\|(q_n,1-q_n))
		\geq na p_n-h(p_n),
	\]
	where $h$ is binary entropy. The inequality holds in the extended
	sense when $q_n=0<p_n$.
	Since $h(p_n)\leq\log 2$, dividing by $n$ and taking lower
	limits gives
	\[
		\liminf_n\frac1n D(R_n\|S_n)
		\geq a\liminf_n p_n
		\geq (1-\epsilon)a.
	\]
	Letting $a$ increase to the spectral inf-divergence proves the assertion,
	also when that divergence is infinite.
\end{proof}

\begin{remark}[Relation to Nagaoka and Hayashi]
	\label{rem:inf-divergence-nagaoka-hayashi}
	For $\epsilon=0$, inequality~\eqref{eq:epsilon-inf-relative-entropy-bound}
	reduces to the comparison in \cite[Remark~3]{NagaokaHayashi2007}.
\end{remark}

In Propositions~\ref{prop:iid-regularized-capacity} and~\ref{prop:finite-mixture-optimized-spectra},
we use the following comparison to bound Eve's spectral sup-information from below
in terms of her Holevo information rate. These applications use $\epsilon=0$.
At nonzero $\epsilon$, the bound includes a correction for the growth of the classical alphabet.

\begin{proposition}[Holevo information and spectral sup-information]
	\label{lem:iid-cq-sup-relative-entropy-bound}
	Let $R_n=\omega_n^{X_nE_n}$ be cq states on finite-dimensional
	spaces and $S_n=\omega_n^{X_n}\otimes\omega_n^{E_n}$.
	Suppose the classical alphabet growth rate is finite:
	\[
		L:=\limsup_n\frac1n\log|\mathcal X_n|<\infty.
	\]
	For every $0\leq\epsilon<1$,
	\begin{equation}
		\limsup_n\frac1n I(X_n:E_n)_{R_n}
		\leq\overline D(\epsilon\mid\shat R\|\shat S)+c(\epsilon)L,
		\quad c(\epsilon):=\min\{1,6\sqrt{\epsilon}\}.
		\label{eq:epsilon-cq-sup-relative-entropy-bound}
	\end{equation}
	In particular,
	\begin{equation}
		\label{eq:iid-cq-sup-relative-entropy-bound}
		\limsup_n\frac1n I(X_n:E_n)_{R_n}
		\leq\overline D(\shat R\|\shat S).
	\end{equation}
\end{proposition}

\begin{proof}
	Write $D_\epsilon=\overline D(\epsilon\mid\shat R\|\shat S)$.
	If $D_\epsilon=+\infty$, there is nothing to prove.
	For normalized pairs $D_\epsilon\geq0$.
	If $\epsilon\geq1/36$, the bound
	$I(X_n:E_n)\leq\log|\mathcal X_n|$ proves
	\eqref{eq:epsilon-cq-sup-relative-entropy-bound}, since $c(\epsilon)=1$.
	Hence assume $0\leq\epsilon<1/36$ and fix $a>D_\epsilon$.
	By Proposition~\ref{lem:equivalent-spectral-tests},
	$\delta_n:=\Tr(R_n-e^{na}S_n)_+$ satisfies
	$\limsup_n\delta_n\leq\epsilon$.
	Apply Proposition~\ref{prop:douglas-truncation} to obtain $R'_n$ with
	\[
		0\leq R'_n\leq e^{na}S_n,\quad \Tr R'_n\leq1,\quad
		\|R_n-R'_n\|_1\leq b_n:=2\sqrt{\delta_n}.
	\]
	Dephase $R'_n$ in the classical basis of $X_n$. This channel fixes
	$R_n,S_n$ and preserves all three bounds by positivity and
	trace-norm contractivity. Retain the notation $R'_n$.

	Put $t_n=\Tr R'_n$. Then $0\leq1-t_n\leq b_n$ and
	$\limsup_n b_n\leq2\sqrt{\epsilon}<1/3$.
	For all sufficiently large $n$, $t_n$ is bounded away from zero and
	$\widetilde R_n=R'_n/t_n$ is a normalized cq state satisfying
	\begin{equation}
		\widetilde R_n\leq\frac{e^{na}}{t_n}S_n,\qquad
		\eta_n:=\tfrac12\|R_n-\widetilde R_n\|_1
		\leq\tfrac12(b_n+1-t_n)\leq b_n.
		\label{eq:iid-normalized-truncation}
	\end{equation}
	Operator monotonicity of the logarithm on the supports, with
	regularization if needed, yields
	$D(\widetilde R_n\|S_n)\leq na-\log t_n$.
	The relative-entropy decomposition using the original marginals gives
	\begin{align*}
		D(\widetilde R_n\|S_n)
		={} & I(X_n:E_n)_{\widetilde R_n}
		+D(\widetilde R_n^{X_n}\|\omega_n^{X_n})        \\
		    & +D(\widetilde R_n^{E_n}\|\omega_n^{E_n}).
	\end{align*}
	All terms are finite by the order bound and its marginal versions.
	Thus $I(X_n:E_n)_{\widetilde R_n}\leq na-\log t_n$.

	Write $d_n=|\mathcal X_n|$ and
	$g(t)=h(t)+(1+t)h(t/(1+t))$.
	The entropy and conditional-entropy continuity bounds
	\cite[Lemmas~1 and~2]{Winter2016Continuity}, applied to
	$I(X_n:E_n)=S(X_n)-S(X_n|E_n)$, give
	\[
		|I(X_n:E_n)_{R_n}-I(X_n:E_n)_{\widetilde R_n}|
		\leq3\eta_n\log d_n+g(\eta_n).
	\]
	The dimension factor involves only $X_n$.
	Consequently, for all sufficiently large $n$,
	\begin{equation}
		\frac1n I(X_n:E_n)_{R_n}
		\leq a-\frac{\log t_n}{n}
		+3\eta_n\frac{\log d_n}{n}+\frac{g(\eta_n)}n.
		\label{eq:cq-spectral-comparison-quantitative}
	\end{equation}
	The trace term and the bounded binary-entropy term vanish after
	division by $n$. Taking upper limits, using
	$\limsup_n\eta_n\leq2\sqrt{\epsilon}$, gives the upper bound
	$a+6\sqrt{\epsilon}L$. Let $a\downarrow D_\epsilon$.
	At $\epsilon=0$ this proves \eqref{eq:iid-cq-sup-relative-entropy-bound}.
\end{proof}

\begin{remark}[Why a correction term is needed when $\epsilon>0$]
	Fix $0<p<1$ and $r>0$. Let $X_n=E_n$ be a classical copy with
	$\Pr[X_n=0]=1-p$ and $\Pr[X_n=j]=p/M_n$ for
	$1\leq j\leq M_n$, where $M_n=\lceil e^{nr}\rceil$.
	The information density per $n$ tends to zero on the first event
	and to $r$ on the remaining events.
	For each fixed threshold $a\in(0,r)$, the upper-tail probability is $p$
	for all sufficiently large $n$. For the associated cq state $R_n$
	and product of marginals $S_n$, this gives
	$\overline D(p\mid\shat R\|\shat S)=0$.
	Nevertheless $n^{-1}I(X_n:E_n)\to pr>0$.
	Thus \eqref{eq:iid-cq-sup-relative-entropy-bound} cannot be extended
	to nonzero $\epsilon$ merely by inserting $\epsilon$ in the spectral rate.
\end{remark}

\subsection{Finite mixtures with a common input marginal}

In the proof of Proposition~\ref{prop:finite-mixture-fixed-ensemble},
we use the following lemma to express
Bob's spectral inf-information and Eve's spectral sup-information for a finite
mixture of memoryless channels as the minimum and maximum, respectively, of the
corresponding branch rates for each fixed input ensemble sequence.

\begin{lemma}[Spectral information of a finite mixture]
	\label{lem:finite-mixture-spectral-information}
	For each $n$, let $R_{1,n},\ldots,R_{r,n}$ be states on a
	finite-dimensional system $X_nY_n$ with a common $X_n$ marginal
	$\tau_n$. Write $\rho_{i,n}$ for their respective $Y_n$ marginals and
	$S_{i,n}:=\tau_n\otimes\rho_{i,n}$. Let $\lambda_1,\ldots,\lambda_r>0$
	be independent of $n$ with $\sum_i\lambda_i=1$, and put
	$R_n:=\sum_i\lambda_iR_{i,n}$ and $S_n:=\sum_i\lambda_iS_{i,n}$.
	Then the zero-tolerance spectral rates satisfy
	\begin{align*}
		\underline D(\shat R\|\shat S)
		&=\min_i\underline D(\shat R_i\|\shat S_i),\\
		\overline D(\shat R\|\shat S)
		&=\max_i\overline D(\shat R_i\|\shat S_i).
	\end{align*}
\end{lemma}

\begin{proof}
	Write $G_n(a):=\Tr(R_n-e^{na}S_n)_+$ and
	$G_{i,n}(a):=\Tr(R_{i,n}-e^{na}S_{i,n})_+$.
	The variational formula gives $G_n(a)\leq\sum_i\lambda_iG_{i,n}(a)$.
	For the reverse comparison, fix $a<b$. We first transfer each
	branch test at $b$ to the common reference $S_n$, then combine the
	transferred tests into one effect at $a$.

	Fix $n$ and suppress it in the states. Write $\rho=\sum_i\lambda_i\rho_i$,
	so that $S=\tau\otimes\rho$. On $Y_n$ put
	$A_i=\rho_i+\rho/n$ and $K_i=\sqrt{\rho_i}\,A_i^{-1/2}$, with the
	inverse set to zero on $\ker A_i$. Since $\rho_i\leq A_i$ and
	$\rho\leq n A_i$, we have $K_i^*K_i\leq\1$ and
	$K_i\rho K_i^*\leq n\rho_i$. To bound the disturbance, observe that
	\[
		\|(\1-K_i)\sqrt{\rho_i}\|_2^2
		\leq\|(\1-K_i)\sqrt{A_i}\|_2^2
		=\|\sqrt{A_i}-\sqrt{\rho_i}\|_2^2
		\leq\Tr(A_i-\rho_i)=1/n.
	\]
	The last inequality follows by expanding the square and using
	$\sqrt{A_i}\geq\sqrt{\rho_i}$. Applying $K_i$ on $Y_n$ moves a
	purification vector of $R_i$ by at most $1/\sqrt n$. The trace norm
	between the two associated rank-one operators is at most twice this
	distance, since both vectors have norm at most one. Partial trace thus
	gives $\|R_i-L_iR_iL_i^*\|_1\leq2/\sqrt n$, where
	$L_i=\1_{X_n}\otimes K_i$.

	Let $T_i=\{R_i-e^{nb}S_i>0\}$ and $F_i=L_i^*T_iL_i$.
	Then $0\leq F_i\leq\1$. Since $\Tr R_i T_i\geq G_{i,n}(b)$ and
	$\Tr S_iT_i\leq e^{-nb}$, the preceding bounds give
	\[
		\Tr R_iF_i\geq G_{i,n}(b)-2/\sqrt n,\qquad
		\Tr S F_i\leq n e^{-nb}.
	\]
	To combine the effects, put $J=\sum_i F_i$, $t=1/n$, and
	$F=J(J+t\1)^{-1}$. The function $u\mapsto u/(u+t)$ is operator
	monotone by inverse order. Since $J\geq F_i$ and $F_i\leq\1$,
	we have $F\geq F_i/(1+t)$ for each $i$. Also $0\leq F\leq\1$ and
	$F\leq J/t$. Evaluating $\Tr(R-e^{na}S)F$ gives
	\[
		G_n(a)\geq
		\frac{\sum_i\lambda_iG_{i,n}(b)-2/\sqrt n}{1+1/n}
		-r n^2 e^{-n(b-a)}.
	\]

	If all $G_{i,n}(b)$ tend to one, this lower bound gives
	$G_n(a)\to1$ for every $a<b$. Conversely, $G_n(a)\to1$ forces
	every $G_{i,n}(a)\to1$ by the upper bound and the fixed positive
	weights. These implications give the minimum formula by
	Proposition~\ref{lem:equivalent-spectral-tests}.
	For the upper rate, the upper bound gives $G_n(a)\to0$ whenever
	every $G_{i,n}(a)\to0$. If $b$ lies below the largest branch
	upper rate, some $G_{i,n}(b)$ has positive upper limit. The lower
	bound then gives $\limsup_n G_n(a)>0$ for every $a<b$. This proves
	the maximum formula.
\end{proof}

% !TeX root = ../main.tex
\section{Comparisons of coherent information-spectrum quantities}
\label{sec:appendix-coherent-information-comparison}

We compare the three spectral expressions of
Subsection~\ref{subsec:other-general-capacity-formulas} at fixed inputs
to finite-dimensional memoryless channels.

\subsection{Strict separation at a fixed input sequence}
\label{subsec:appendix-fixed-input-comparisons}

For the following sequence of normalized subspace inputs, the difference
between Bob's spectral inf-information and Eve's spectral sup-information
is zero, while $\underline I_{\mathrm c}^{\mathrm{BD}}$ and
$\underline J_{\mathrm c}$ both equal $\log 2$.

\begin{example}[Strict separation at a fixed input sequence]
	\label{ex:bd-fixed-input-separation}
	Let $\cN=\idop_Q\otimes\Delta_C$ on two qubits, where $\Delta_C$ is
	complete dephasing in the computational basis, and set
	$\cN_n=\cN^{\otimes n}$.
	Choose the Stinespring isometry
	$|q,c\rangle\mapsto |q,c\rangle_B\otimes|c\rangle_E$.
	Put $d_n=2^n$, and let $T_n\subseteq C^{\otimes n}$ be spanned by
	$|0^n\rangle$ for odd $n$ and equal to $C^{\otimes n}$ for even $n$.
	Thus $c_n:=\dim T_n$ equals $1$ for odd $n$ and $2^n$ for even $n$.
	Take $\cE_n$ uniform on the computational basis of
	$S_n=Q^{\otimes n}\otimes T_n$.
	This single choice determines both an orthogonal ensemble and a
	normalized subspace input.

	Bob distinguishes all $d_nc_n$ labels, while Eve distinguishes only
	the $c_n$ labels on $C$.
	The respective cq likelihood ratios on their supports are $d_nc_n$
	and $c_n$.  Hence
	\begin{equation}\label{eq:bd-example-holevo}
		\underline\chi(\shat\cE,\shat\cN)
		=\liminf_n\frac{\log(d_nc_n)}n=\log 2,\qquad
		\overline\chi(\shat\cE,\shat\cN^c)
		=\limsup_n\frac{\log c_n}n=\log 2.
	\end{equation}
	Their difference is zero.
	We purify the normalized projection onto $S_n$ using the computational basis.
	Applying $\cN_n$ to the input system $A_n$ gives
	\begin{equation}\label{eq:bd-example-state}
		\omega_n^{RB}
		=\Phi_{d_n}^{R_QB_Q}\otimes
		\frac1{c_n}\sum_{j=1}^{c_n}
		|jj\rangle\langle jj|^{R_CB_C}.
	\end{equation}
	Here $R_C$ has dimension $c_n$, and the displayed basis of $B_C$ spans
	$T_n$.  Let $P_n$ be the support projection of this state.
	Then $\omega_n^{RB}=P_n/c_n$ and
	$\omega_n^B=\1_{B_Q}/d_n\otimes\Pi_{T_n}/c_n$.
	The likelihood ratio relative to $\1_{R_n}\otimes\omega_n^B$
	is $d_n$ on $P_n$, so
	$\underline J_{\mathrm c}(\shat\omega^{RB})=\log 2$.
	Moreover, every normalized $\sigma_n^B$ satisfies
	$\Tr[P_n(\1_{R_n}\otimes\sigma_n^B)]
		=d_n^{-1}\Tr[(\1_{B_Q}\otimes\Pi_{T_n})\sigma_n^B]\leq d_n^{-1}$.
	Using $P_n$ as a test yields
	\[
		\Tr\bigl(\omega_n^{RB}-e^{na}
		\1_{R_n}\otimes\sigma_n^B\bigr)_+
		\geq 1-e^{n(a-\log 2)}.
	\]
	For $a<\log 2$ this tends to one uniformly in $\sigma_n^B$.
	Together with~\eqref{eq:bd-marginal-bound}, it follows that
	\begin{equation}\label{eq:bd-example-strict}
		\underline\chi(\shat\cE,\shat\cN)
		-\overline\chi(\shat\cE,\shat\cN^c)
		=0
		<\log 2
		=\underline I_{\mathrm c}^{\mathrm{BD}}(\shat\omega^{RB})
		=\underline J_{\mathrm c}(\shat\omega^{RB}).
	\end{equation}
\end{example}

For every finite block in this example, the ordinary Holevo-information
difference and the ordinary coherent information both equal $n\log 2$.
The strict separation arises because the spectral infimum for Bob and
the spectral supremum for Eve select different subsequences.
Thus the familiar finite-block entropy identity does not justify an
identity between these information-spectrum rates.

The counterexample already uses a memoryless channel; its input sequence
is not i.i.d.  Fixing $T_n=\operatorname{span}\{|0^n\rangle\}$ for every
$n$ instead makes the difference between Bob's spectral inf-information
and Eve's spectral sup-information equal to $\log 2$, illustrating how
input optimization can remove the displayed gap.
The example disproves equality at a fixed input, while
\eqref{eq:bd-optimized-equality} establishes equality after optimization.

\subsection{Equality for i.i.d.\ channels and inputs}
\label{subsec:appendix-iid-comparison}

In Example~\ref{ex:bd-fixed-input-separation}, the input ensemble varies
with the parity of the blocklength. We now show that all three spectral
expressions equal the coherent information when we repeat the same channel
and input ensemble independently at each use.

\begin{proposition}[Spectral expressions for coherent information at a fixed i.i.d.\ input]
	\label{prop:bd-iid-coherent-equality}
	Let $\cN:A\to B$ be a finite-dimensional channel and let $\cE$ be a
	finite orthogonal pure-state ensemble with average state $\rho$.
	Let $\omega^{RB}=(\idop_R\otimes\cN)(\psi^{RA})$ for a purification
	$\psi^{RA}$ of $\rho$ on a finite-dimensional reference $R$.
	For $\cN_n=\cN^{\otimes n}$, $\cE_n=\cE^{\otimes n}$, and
	$\omega_n^{RB}=(\omega^{RB})^{\otimes n}$, we have
	\begin{equation}\label{eq:bd-iid-coherent-equality}
		\underline\chi(\shat\cE,\shat\cN)
		-\overline\chi(\shat\cE,\shat\cN^c)
		=I_{\mathrm c}(\rho,\cN)
		=\underline I_{\mathrm c}^{\mathrm{BD}}(\shat\omega^{RB})
		=\underline J_{\mathrm c}(\shat\omega^{RB}).
	\end{equation}
\end{proposition}

\begin{proof}
	Proposition~\ref{prop:iid-block-holevo-evaluation} with $k=1$ gives the
	first equality. To evaluate the marginal expression, put $d_R=\dim R$
	and $\pi_R=\1_R/d_R$. By Proposition~\ref{lem:iid-spectral-tests},
	the spectral inf-divergence rate for the tensor powers of $\omega^{RB}$
	and $\pi_R\otimes\omega^B$ equals
	$D(\omega^{RB}\|\pi_R\otimes\omega^B)=I_{\mathrm c}(\rho,\cN)+\log d_R$.
	Multiplying the second argument at blocklength $n$ by $d_R^n$ subtracts
	$\log d_R$ from the rate. Thus $\underline J_{\mathrm c}=I_{\mathrm c}(\rho,\cN)$.

	It remains to bound the infimum over all auxiliary state sequences from below.
	Fix $a<b<I_{\mathrm c}(\rho,\cN)$. The composite Stein lemma
	of Hayashi and Tomamichel~\cite[Corollary~18]{HayashiTomamichel2016},
	applied with fixed marginal $\pi_R$, gives tests $0\leq T_n\leq\1$ with
	$\Tr\omega_n^{RB}T_n\to1$ and
	\[
		\sup_{\sigma_n\in\mathcal S(B^{\otimes n})}
		\Tr[(\pi_R^{\otimes n}\otimes\sigma_n)T_n]
		\leq e^{-n(b+\log d_R)}.
	\]
	Indeed, the critical exponent for this normalized alternative is
	$D(\omega^{RB}\|\pi_R\otimes\omega^B)$.
	For every $\sigma_n$, the variational formula therefore gives
	\[
		\Tr\bigl(\omega_n^{RB}-e^{na}\1_{R^{\otimes n}}\otimes\sigma_n\bigr)_+
		\geq \Tr\omega_n^{RB}T_n-e^{-n(b-a)}\longrightarrow1 .
	\]
	By Proposition~\ref{lem:equivalent-spectral-tests}, the spectral
	inf-divergence is at least $a$ for every sequence $\shat\sigma^B$.
	Letting $a$ increase to $I_{\mathrm c}(\rho,\cN)$ gives the required
	lower bound. Choosing $\sigma_n=(\omega^B)^{\otimes n}$ gives the
	matching upper bound by~\eqref{eq:bd-marginal-bound}.
\end{proof}

The proposition allows arbitrary ensemble probabilities. When
$\rho=\Pi_S/\dim S$, the product input is the normalized projection onto
$S^{\otimes n}$ used in the Buscemi--Datta capacity formula.
The equality concerns one fixed input sequence. Input optimization for
memoryless channel capacity still allows correlations across channel uses.

\begin{remark}[Bounds on spectral coherent information in terms of subspace dimension]
	\label{rem:bd-dimension-bounds}
	For an arbitrary sequence of subspace inputs as in
	Subsection~\ref{subsec:other-general-capacity-formulas}, put
	$K_n=\dim S_n$, $r_-=\liminf_n n^{-1}\log K_n$, and
	$r_+=\limsup_n n^{-1}\log K_n$. Then
	\begin{equation}\label{eq:bd-dimension-bounds}
		-r_+\leq \underline I_{\mathrm c}^{\mathrm{BD}}
		(\shat\omega_{\shat S}^{RB})
		\leq \underline J_{\mathrm c}(\shat\omega_{\shat S}^{RB})
		\leq r_-.
	\end{equation}
	Indeed, for every $\sigma_n^B$ the positive-part trace is at least
	$1-e^{na}K_n$, which tends to one if $a<-r_+$.
	For the upper bound, pinching in a basis of $R_n$ gives
	$\omega_n^{RB}\leq K_n\1_{R_n}\otimes\omega_n^B$.
	For $a>r_-$ the positive part with the marginal second argument therefore
	vanishes along an infinite subsequence.
\end{remark}

\section{Coherent measurements and purifications}
\label{app:purifications-measurements}

This appendix gives the two isometries used to construct Bob's decoder in
Lemma~\ref{lem:pure-private-code-coherent-lifting}.

The first isometry records Bob's measurement outcome in a quantum register.
For a sub-POVM, we first include the failure effect $\1_{\mathscr H}-\sum_j\Lambda_j$.

\begin{lemma}[Finite-outcome Naimark dilation]
	\label{lem:finite-outcome-naimark}
	Let $\{\Lambda_j\}_{j=1}^m$ be a finite POVM on $\mathscr{H}$.
	The map $V:\mathscr{H}\to\mathbb C^m\otimes \mathscr{H}$ defined by
	$Vx=\sum_j|j\rangle\otimes\sqrt{\Lambda_j}x$ is an isometry.
	For the projections $P_j=|j\rangle\langle j|\otimes \1_{\mathscr{H}}$,
	$V^* P_jV=\Lambda_j$.
	In particular, the measurement has a coherent isometric realization
	on an arbitrary separable $\mathscr{H}$.
\end{lemma}

\begin{proof}
	Orthogonality of the outcome labels gives $V^*V=\sum_j\Lambda_j=\1_{\mathscr H}$
	and $V^*P_jV=(\sqrt{\Lambda_j})^*\sqrt{\Lambda_j}=\Lambda_j$.
	This is the finite-outcome construction of Naimark's dilation
	\cite[Theorem~1.64]{Wolf2023notes}.
\end{proof}

The second isometry acts on Bob's systems to attain the fidelity between the
marginals of two fixed purifications. We use the convention
$F(\rho,\sigma)=\|\sqrt{\rho}\sqrt{\sigma}\|_1$.

\begin{lemma}[Uhlmann's theorem with an enlarged purifying system]
	\label{lem:enlarged-ancilla-uhlmann}
	Let $\mathscr{H},\mathscr{K},\mathscr{L}$ be separable Hilbert spaces and let $\psi\in \mathscr{H}\otimes \mathscr{K}$ and $\phi\in \mathscr{H}\otimes \mathscr{L}$
	be unit vectors with $\mathscr{H}$-marginals $\rho$ and $\sigma$, respectively.
	There exist a separable Hilbert space $\mathscr{G}$, a unit vector $\ket0\in \mathscr{G}$, and an isometry
	$S:\mathscr{K}\to \mathscr{L}\otimes \mathscr{G}$ such that
	\begin{equation}
		\langle\phi\otimes0|(\1_{\mathscr{H}}\otimes S)\psi\rangle
		=F(\rho,\sigma).
		\label{eq:enlarged-ancilla-uhlmann}
	\end{equation}
	In particular, the two fixed purifications need not have purifying supports with matching orthogonal complements.
\end{lemma}

\begin{proof}
	Embed the purifying spaces in $\mathscr K\oplus\mathscr L$.
	By the fixed-purification form of Uhlmann's theorem
	\cite[Lemma~1, Eq.~(6) in the arXiv version]{ShirokovKSW2019short},
	the maximum overlap is attained by a contraction on this direct sum.
	The cited fidelity is $F^2$ in our convention.
	Taking the block from $\mathscr K$ to $\mathscr L$ and choosing its phase gives a contraction
	$C:\mathscr K\to\mathscr L$ with $\langle\phi|(\1_{\mathscr H}\otimes C)\psi\rangle=F(\rho,\sigma)$.

	Let $\mathscr G=\ell^2(\mathbb N)$ and fix a unit vector $\ket0\in\mathscr G$.
	Since $\mathscr K$ is separable and $\mathscr L$ is nonzero, there is an isometry
	$J:\mathscr K\to\mathscr L\otimes\{\ket0\}^{\perp}$.
	Define $Sx=Cx\otimes\ket0+J(\1-C^*C)^{1/2}x$.
	The two terms are orthogonal, so $S^*S=C^*C+(\1-C^*C)=\1_{\mathscr K}$.
	As $(\1_{\mathscr L}\otimes\bra0)S=C$, the overlap in
	\eqref{eq:enlarged-ancilla-uhlmann} equals $F(\rho,\sigma)$.
\end{proof}

\bibliography{references}

%% BioMed_Central_Bib_Style_v1.01

\begin{thebibliography}{32}
% BibTex style file: bmc-mathphys.bst (version 2.1), 2014-07-24
\ifx \bisbn   \undefined \def \bisbn  #1{ISBN #1}\fi
\ifx \binits  \undefined \def \binits#1{#1}\fi
\ifx \bauthor  \undefined \def \bauthor#1{#1}\fi
\ifx \batitle  \undefined \def \batitle#1{#1}\fi
\ifx \bjtitle  \undefined \def \bjtitle#1{#1}\fi
\ifx \bvolume  \undefined \def \bvolume#1{\textbf{#1}}\fi
\ifx \byear  \undefined \def \byear#1{#1}\fi
\ifx \bissue  \undefined \def \bissue#1{#1}\fi
\ifx \bfpage  \undefined \def \bfpage#1{#1}\fi
\ifx \blpage  \undefined \def \blpage #1{#1}\fi
\ifx \burl  \undefined \def \burl#1{\textsf{#1}}\fi
\ifx \doiurl  \undefined \def \doiurl#1{\url{https://doi.org/#1}}\fi
\ifx \betal  \undefined \def \betal{\textit{et al.}}\fi
\ifx \binstitute  \undefined \def \binstitute#1{#1}\fi
\ifx \binstitutionaled  \undefined \def \binstitutionaled#1{#1}\fi
\ifx \bctitle  \undefined \def \bctitle#1{#1}\fi
\ifx \beditor  \undefined \def \beditor#1{#1}\fi
\ifx \bpublisher  \undefined \def \bpublisher#1{#1}\fi
\ifx \bbtitle  \undefined \def \bbtitle#1{#1}\fi
\ifx \bedition  \undefined \def \bedition#1{#1}\fi
\ifx \bseriesno  \undefined \def \bseriesno#1{#1}\fi
\ifx \blocation  \undefined \def \blocation#1{#1}\fi
\ifx \bsertitle  \undefined \def \bsertitle#1{#1}\fi
\ifx \bsnm \undefined \def \bsnm#1{#1}\fi
\ifx \bsuffix \undefined \def \bsuffix#1{#1}\fi
\ifx \bparticle \undefined \def \bparticle#1{#1}\fi
\ifx \barticle \undefined \def \barticle#1{#1}\fi
\bibcommenthead
\ifx \bconfdate \undefined \def \bconfdate #1{#1}\fi
\ifx \botherref \undefined \def \botherref #1{#1}\fi
\ifx \url \undefined \def \url#1{\textsf{#1}}\fi
\ifx \bchapter \undefined \def \bchapter#1{#1}\fi
\ifx \bbook \undefined \def \bbook#1{#1}\fi
\ifx \bcomment \undefined \def \bcomment#1{#1}\fi
\ifx \oauthor \undefined \def \oauthor#1{#1}\fi
\ifx \citeauthoryear \undefined \def \citeauthoryear#1{#1}\fi
\ifx \endbibitem  \undefined \def \endbibitem {}\fi
\ifx \bconflocation  \undefined \def \bconflocation#1{#1}\fi
\ifx \arxivurl  \undefined \def \arxivurl#1{\textsf{#1}}\fi
\csname PreBibitemsHook\endcsname

%%% 1
\bibitem[\protect\citeauthoryear{Lloyd}{1997}]{Lloyd1997}
\begin{barticle}
\bauthor{\bsnm{Lloyd}, \binits{S.}}:
\batitle{Capacity of the noisy quantum channel}.
\bjtitle{Phys. Rev. A}
\bvolume{55}(\bissue{3}),
\bfpage{1613}--\blpage{1622}
(\byear{1997})
\doiurl{10.1103/PhysRevA.55.1613}
\end{barticle}
\endbibitem

%%% 2
\bibitem[\protect\citeauthoryear{Shor}{2002}]{Shor2002}
\begin{botherref}
\oauthor{\bsnm{Shor}, \binits{P.W.}}:
The quantum channel capacity and coherent information.
Lecture notes, {MSRI} Workshop on Quantum Computation
(2002).
\url{https://legacy.slmath.org/workshops/203/schedules/1181}
\end{botherref}
\endbibitem

%%% 3
\bibitem[\protect\citeauthoryear{Shor}{2003}]{Shor2003}
\begin{barticle}
\bauthor{\bsnm{Shor}, \binits{P.W.}}:
\batitle{Capacities of quantum channels and how to find them}.
\bjtitle{Math. Program.}
\bvolume{97},
\bfpage{311}--\blpage{335}
(\byear{2003})
\doiurl{10.1007/s10107-003-0446-y}
\end{barticle}
\endbibitem

%%% 4
\bibitem[\protect\citeauthoryear{Devetak}{2005}]{Devetak2005}
\begin{barticle}
\bauthor{\bsnm{Devetak}, \binits{I.}}:
\batitle{The private classical capacity and quantum capacity of a quantum
  channel}.
\bjtitle{IEEE Trans. Inf. Theory}
\bvolume{51}(\bissue{1}),
\bfpage{44}--\blpage{55}
(\byear{2005})
\doiurl{10.1109/TIT.2004.839515}
{\href{https://arxiv.org/abs/quant-ph/0304127v6}{{arXiv:quant-ph/0304127v6}}}
\end{barticle}
\endbibitem

%%% 5
\bibitem[\protect\citeauthoryear{Schumacher and
  Nielsen}{1996}]{SchumacherNielsen1996}
\begin{barticle}
\bauthor{\bsnm{Schumacher}, \binits{B.}},
\bauthor{\bsnm{Nielsen}, \binits{M.A.}}:
\batitle{Quantum data processing and error correction}.
\bjtitle{Phys. Rev. A}
\bvolume{54}(\bissue{4}),
\bfpage{2629}--\blpage{2635}
(\byear{1996})
\doiurl{10.1103/PhysRevA.54.2629}
\end{barticle}
\endbibitem

%%% 6
\bibitem[\protect\citeauthoryear{Schumacher and
  Westmoreland}{1998}]{SchumacherWestmoreland1998}
\begin{barticle}
\bauthor{\bsnm{Schumacher}, \binits{B.}},
\bauthor{\bsnm{Westmoreland}, \binits{M.D.}}:
\batitle{Quantum privacy and quantum coherence}.
\bjtitle{Phys. Rev. Lett.}
\bvolume{80},
\bfpage{5695}--\blpage{5697}
(\byear{1998})
\doiurl{10.1103/PhysRevLett.80.5695}
\end{barticle}
\endbibitem

%%% 7
\bibitem[\protect\citeauthoryear{Ahlswede and
  Winter}{2002}]{AhlswedeWinter2002}
\begin{barticle}
\bauthor{\bsnm{Ahlswede}, \binits{R.}},
\bauthor{\bsnm{Winter}, \binits{A.}}:
\batitle{Strong converse for identification via quantum channels}.
\bjtitle{IEEE Trans. Inf. Theory}
\bvolume{48}(\bissue{3}),
\bfpage{569}--\blpage{579}
(\byear{2002})
\doiurl{10.1109/18.985947}
\end{barticle}
\endbibitem

%%% 8
\bibitem[\protect\citeauthoryear{Hayashi}{2006}]{Hayashi2006QuantumInformation}
\begin{bbook}
\bauthor{\bsnm{Hayashi}, \binits{M.}}:
\bbtitle{Quantum Information: An Introduction}.
\bpublisher{Springer},
\blocation{Berlin, Heidelberg}
(\byear{2006}).
\doiurl{10.1007/3-540-30266-2}
\end{bbook}
\endbibitem

%%% 9
\bibitem[\protect\citeauthoryear{Datta and Dorlas}{2007}]{DattaDorlas2007}
\begin{barticle}
\bauthor{\bsnm{Datta}, \binits{N.}},
\bauthor{\bsnm{Dorlas}, \binits{T.C.}}:
\batitle{The coding theorem for a class of quantum channels with long-term
  memory}.
\bjtitle{J. Phys. A Math. Theor.}
\bvolume{40}(\bissue{28}),
\bfpage{8147}--\blpage{8164}
(\byear{2007})
\doiurl{10.1088/1751-8113/40/28/S20}
\end{barticle}
\endbibitem

%%% 10
\bibitem[\protect\citeauthoryear{Verd{\'u} and Han}{1994}]{VerduHan1994}
\begin{barticle}
\bauthor{\bsnm{Verd{\'u}}, \binits{S.}},
\bauthor{\bsnm{Han}, \binits{T.S.}}:
\batitle{A general formula for channel capacity}.
\bjtitle{IEEE Trans. Inf. Theory}
\bvolume{40}(\bissue{4}),
\bfpage{1147}--\blpage{1157}
(\byear{1994})
\doiurl{10.1109/18.335960}
\end{barticle}
\endbibitem

%%% 11
\bibitem[\protect\citeauthoryear{Hayashi and
  Nagaoka}{2003}]{HayashiNagaoka2003}
\begin{barticle}
\bauthor{\bsnm{Hayashi}, \binits{M.}},
\bauthor{\bsnm{Nagaoka}, \binits{H.}}:
\batitle{General formulas for capacity of classical-quantum channels}.
\bjtitle{IEEE Trans. Inf. Theory}
\bvolume{49}(\bissue{7}),
\bfpage{1753}--\blpage{1768}
(\byear{2003})
\doiurl{10.1109/TIT.2003.813556}
\end{barticle}
\endbibitem

%%% 12
\bibitem[\protect\citeauthoryear{Buscemi and Datta}{2010}]{BuscemiDatta2010}
\begin{barticle}
\bauthor{\bsnm{Buscemi}, \binits{F.}},
\bauthor{\bsnm{Datta}, \binits{N.}}:
\batitle{The quantum capacity of channels with arbitrarily correlated noise}.
\bjtitle{IEEE Trans. Inf. Theory}
\bvolume{56}(\bissue{3}),
\bfpage{1447}--\blpage{1460}
(\byear{2010})
\doiurl{10.1109/TIT.2009.2039166}
\end{barticle}
\endbibitem

%%% 13
\bibitem[\protect\citeauthoryear{Ogawa}{2026}]{OgawaPreprint}
\begin{botherref}
\oauthor{\bsnm{Ogawa}, \binits{T.}}:
On general formulas for {c-q} channel resolvability, private capacity, and
  {q-q} capacity.
Preprint.
\href{https://arxiv.org/abs/2612.47463v1}{arXiv:2612.47463v1}
(2026)
\end{botherref}
\endbibitem

%%% 14
\bibitem[\protect\citeauthoryear{Douglas}{1966}]{Douglas1966}
\begin{barticle}
\bauthor{\bsnm{Douglas}, \binits{R.G.}}:
\batitle{On majorization, factorization, and range inclusion of operators on
  {Hilbert} space}.
\bjtitle{Proc. Am. Math. Soc.}
\bvolume{17}(\bissue{2}),
\bfpage{413}--\blpage{415}
(\byear{1966})
\doiurl{10.1090/S0002-9939-1966-0203464-1}
\end{barticle}
\endbibitem

%%% 15
\bibitem[\protect\citeauthoryear{Kretschmann and
  Werner}{2005}]{KretschmannWerner2005}
\begin{barticle}
\bauthor{\bsnm{Kretschmann}, \binits{D.}},
\bauthor{\bsnm{Werner}, \binits{R.F.}}:
\batitle{Quantum channels with memory}.
\bjtitle{Phys. Rev. A}
\bvolume{72}(\bissue{6}),
\bfpage{062323}
(\byear{2005})
\doiurl{10.1103/PhysRevA.72.062323}
\end{barticle}
\endbibitem

%%% 16
\bibitem[\protect\citeauthoryear{Hiai}{2019}]{Hiai2018Maximal}
\begin{barticle}
\bauthor{\bsnm{Hiai}, \binits{F.}}:
\batitle{Quantum {$f$}-divergences in von {Neumann} algebras {II}. {Maximal}
  {$f$}-divergences}.
\bjtitle{J. Math. Phys.}
\bvolume{60}(\bissue{1}),
\bfpage{012203}
(\byear{2019})
\doiurl{10.1063/1.5051427}
{\href{https://arxiv.org/abs/1807.03118v1}{{arXiv:1807.03118v1}}}
\end{barticle}
\endbibitem

%%% 17
\bibitem[\protect\citeauthoryear{Uhlmann}{1976}]{Uhlmann1976}
\begin{barticle}
\bauthor{\bsnm{Uhlmann}, \binits{A.}}:
\batitle{The ``transition probability'' in the state space of a {$*$}-algebra}.
\bjtitle{Rep. Math. Phys.}
\bvolume{9}(\bissue{2}),
\bfpage{273}--\blpage{279}
(\byear{1976})
\doiurl{10.1016/0034-4877(76)90060-4}
\end{barticle}
\endbibitem

%%% 18
\bibitem[\protect\citeauthoryear{Hayashi}{2006}]{Hayashi2006Resolvability}
\begin{barticle}
\bauthor{\bsnm{Hayashi}, \binits{M.}}:
\batitle{General nonasymptotic and asymptotic formulas in channel resolvability
  and identification capacity and their application to the wiretap channel}.
\bjtitle{IEEE Trans. Inf. Theory}
\bvolume{52}(\bissue{4}),
\bfpage{1562}--\blpage{1575}
(\byear{2006})
\doiurl{10.1109/TIT.2006.871040}
\end{barticle}
\endbibitem

%%% 19
\bibitem[\protect\citeauthoryear{Barnum et~al.}{2000}]{BarnumKnillNielsen2000}
\begin{barticle}
\bauthor{\bsnm{Barnum}, \binits{H.}},
\bauthor{\bsnm{Knill}, \binits{E.}},
\bauthor{\bsnm{Nielsen}, \binits{M.A.}}:
\batitle{On quantum fidelities and channel capacities}.
\bjtitle{IEEE Trans. Inf. Theory}
\bvolume{46}(\bissue{4}),
\bfpage{1317}--\blpage{1329}
(\byear{2000})
\doiurl{10.1109/18.850671}
{\href{https://arxiv.org/abs/quant-ph/9809010v1}{{arXiv:quant-ph/9809010v1}}}
\end{barticle}
\endbibitem

%%% 20
\bibitem[\protect\citeauthoryear{Nielsen}{2002}]{Nielsen2002}
\begin{barticle}
\bauthor{\bsnm{Nielsen}, \binits{M.A.}}:
\batitle{A simple formula for the average gate fidelity of a quantum dynamical
  operation}.
\bjtitle{Phys. Lett. A}
\bvolume{303}(\bissue{4}),
\bfpage{249}--\blpage{252}
(\byear{2002})
\doiurl{10.1016/S0375-9601(02)01272-0}
\end{barticle}
\endbibitem

%%% 21
\bibitem[\protect\citeauthoryear{Kretschmann and
  Werner}{2004}]{KretschmannWerner2004}
\begin{barticle}
\bauthor{\bsnm{Kretschmann}, \binits{D.}},
\bauthor{\bsnm{Werner}, \binits{R.F.}}:
\batitle{Tema con variazioni: quantum channel capacity}.
\bjtitle{New J. Phys.}
\bvolume{6},
\bfpage{26}
(\byear{2004})
\doiurl{10.1088/1367-2630/6/1/026}
\end{barticle}
\endbibitem

%%% 22
\bibitem[\protect\citeauthoryear{Bjelakovi{\'c}
  et~al.}{2008}]{BjelakovicBocheNotzel2008}
\begin{barticle}
\bauthor{\bsnm{Bjelakovi{\'c}}, \binits{I.}},
\bauthor{\bsnm{Boche}, \binits{H.}},
\bauthor{\bsnm{N{\"o}tzel}, \binits{J.}}:
\batitle{Quantum capacity of a class of compound channels}.
\bjtitle{Phys. Rev. A}
\bvolume{78}(\bissue{4}),
\bfpage{042331}
(\byear{2008})
\doiurl{10.1103/PhysRevA.78.042331}
\end{barticle}
\endbibitem

%%% 23
\bibitem[\protect\citeauthoryear{Tomamichel}{2016}]{Tomamichel2016FiniteResources}
\begin{bbook}
\bauthor{\bsnm{Tomamichel}, \binits{M.}}:
\bbtitle{Quantum Information Processing with Finite Resources: Mathematical
  Foundations}.
\bsertitle{SpringerBriefs in Mathematical Physics},
vol. \bseriesno{5}.
\bpublisher{Springer},
\blocation{Cham}
(\byear{2016}).
\doiurl{10.1007/978-3-319-21891-5} .
\bcomment{\href{https://arxiv.org/abs/1504.00233v5}{arXiv:1504.00233v5}}
\end{bbook}
\endbibitem

%%% 24
\bibitem[\protect\citeauthoryear{Hayden
  et~al.}{2008}]{HaydenHorodeckiWinterYard2008}
\begin{barticle}
\bauthor{\bsnm{Hayden}, \binits{P.}},
\bauthor{\bsnm{Horodecki}, \binits{M.}},
\bauthor{\bsnm{Winter}, \binits{A.}},
\bauthor{\bsnm{Yard}, \binits{J.}}:
\batitle{A decoupling approach to the quantum capacity}.
\bjtitle{Open Syst. Inf. Dyn.}
\bvolume{15},
\bfpage{7}--\blpage{19}
(\byear{2008})
\doiurl{10.1142/S1230161208000043}
{\href{https://arxiv.org/abs/quant-ph/0702005v2}{{arXiv:quant-ph/0702005v2}}}
\end{barticle}
\endbibitem

%%% 25
\bibitem[\protect\citeauthoryear{Can and Wilde}{2026}]{CanWilde2026}
\begin{botherref}
\oauthor{\bsnm{Can}, \binits{M.}},
\oauthor{\bsnm{Wilde}, \binits{M.M.}}:
One-shot entanglement generation and distillation via {Petz} recovery and
  binary hypothesis testing.
Preprint.
\href{https://arxiv.org/abs/2610.31501}{arXiv:2610.31501}
(2026)
\end{botherref}
\endbibitem

%%% 26
\bibitem[\protect\citeauthoryear{Cheng}{2026}]{Cheng2026}
\begin{botherref}
\oauthor{\bsnm{Cheng}, \binits{H.-C.}}:
Quantum communication: a discrimination approach.
Preprint.
\href{https://arxiv.org/abs/2610.40358v2}{arXiv:2610.40358v2}
(2026)
\end{botherref}
\endbibitem

%%% 27
\bibitem[\protect\citeauthoryear{Jiao et~al.}{2018}]{JiaoWakakuwaOgawa2017}
\begin{barticle}
\bauthor{\bsnm{Jiao}, \binits{Y.}},
\bauthor{\bsnm{Wakakuwa}, \binits{E.}},
\bauthor{\bsnm{Ogawa}, \binits{T.}}:
\batitle{Asymptotic convertibility of entanglement: An information-spectrum
  approach to entanglement concentration and dilution}.
\bjtitle{J. Math. Phys.}
\bvolume{59}(\bissue{2}),
\bfpage{022201}
(\byear{2018})
\doiurl{10.1063/1.5013183}
\end{barticle}
\endbibitem

%%% 28
\bibitem[\protect\citeauthoryear{Nagaoka and
  Hayashi}{2007}]{NagaokaHayashi2007}
\begin{barticle}
\bauthor{\bsnm{Nagaoka}, \binits{H.}},
\bauthor{\bsnm{Hayashi}, \binits{M.}}:
\batitle{An information-spectrum approach to classical and quantum hypothesis
  testing for simple hypotheses}.
\bjtitle{IEEE Trans. Inf. Theory}
\bvolume{53}(\bissue{2}),
\bfpage{534}--\blpage{549}
(\byear{2007})
\doiurl{10.1109/TIT.2006.889463}
\end{barticle}
\endbibitem

%%% 29
\bibitem[\protect\citeauthoryear{Winter}{2016}]{Winter2016Continuity}
\begin{barticle}
\bauthor{\bsnm{Winter}, \binits{A.}}:
\batitle{Tight uniform continuity bounds for quantum entropies: Conditional
  entropy, relative entropy distance and energy constraints}.
\bjtitle{Commun. Math. Phys.}
\bvolume{347}(\bissue{1}),
\bfpage{291}--\blpage{313}
(\byear{2016})
\doiurl{10.1007/s00220-016-2609-8}
\end{barticle}
\endbibitem

%%% 30
\bibitem[\protect\citeauthoryear{Hayashi and
  Tomamichel}{2016}]{HayashiTomamichel2016}
\begin{barticle}
\bauthor{\bsnm{Hayashi}, \binits{M.}},
\bauthor{\bsnm{Tomamichel}, \binits{M.}}:
\batitle{Correlation detection and an operational interpretation of the
  {R\'enyi} mutual information}.
\bjtitle{J. Math. Phys.}
\bvolume{57}(\bissue{10}),
\bfpage{102201}
(\byear{2016})
\doiurl{10.1063/1.4964755}
\end{barticle}
\endbibitem

%%% 31
\bibitem[\protect\citeauthoryear{Wolf}{2023}]{Wolf2023notes}
\begin{botherref}
\oauthor{\bsnm{Wolf}, \binits{M.M.}}:
Mathematical Introduction to Quantum Information Processing.
Lecture notes, Technical University of Munich
(2023).
\url{https://mediatum.ub.tum.de/doc/1706981/1706981.pdf}
\end{botherref}
\endbibitem

%%% 32
\bibitem[\protect\citeauthoryear{Shirokov}{2022}]{ShirokovKSW2019short}
\begin{barticle}
\bauthor{\bsnm{Shirokov}, \binits{M.E.}}:
\batitle{Optimal form of the {Kretschmann--Schlingemann--Werner} theorem for
  energy-constrained quantum channels and operations}.
\bjtitle{J. Math. Phys.}
\bvolume{63}(\bissue{11}),
\bfpage{112203}
(\byear{2022})
\doiurl{10.1063/5.0102141}
{\href{https://arxiv.org/abs/1912.01678v2}{{arXiv:1912.01678v2}}}
\end{barticle}
\endbibitem

\end{thebibliography}

\end{document}